\documentclass[11pt,a4paper]{article}
\usepackage[T1]{fontenc}
\usepackage{lmodern,microtype}
\usepackage[margin=28mm]{geometry}
\usepackage{amsmath,amssymb,amsthm}
\usepackage{mathtools}
\usepackage{soul}
\usepackage[titles]{tocloft}
\usepackage{xcolor}
\usepackage{authblk}
\usepackage[table]{xcolor}
\usepackage{tabularx,enumitem}

\usepackage{tikz}
\usetikzlibrary{arrows.meta}

\newcommand{\proofby}[2]{\overset{\mathclap{\text{#1}}}{#2}}
\newcommand{\smproofby}[2]{\overset{\smash[t]{\mathclap{\text{#1}}}}{#2}}

\usepackage[notrig]{physics}
\usepackage{needspace}
\usepackage{placeins}
\usepackage{float}
\usepackage{hyperref}

\definecolor{TealDark}{HTML}{008080}
\definecolor{SlateBlueDark}{HTML}{6A5ACD}
\definecolor{DistantError}{HTML}{B84A00}
\definecolor{WeakError}{HTML}{007A83}
\definecolor{StateError}{HTML}{7040A0}
\tikzset{
 paperfigure/.style={x=1cm,y=1cm,>=stealth,font=\small,line width=.55pt},
 figureheading/.style={anchor=west,font=\small\bfseries}
}
\AddToHook{env/figure/begin}{%
 \color{black}%
 \hypersetup{linkcolor=TealDark,citecolor=SlateBlueDark,urlcolor=SlateBlueDark}%
}

\hypersetup{colorlinks,linkcolor=TealDark,citecolor=SlateBlueDark,urlcolor=SlateBlueDark}
\hypersetup{pdftitle={Local ground-state stability under distant perturbations and weak errors in long-range quantum systems},pdfauthor={Ángela Capel, Tim Möbus, Kai Schmidt-Brauns}}
\newtheorem{theorem}{Theorem}[section]
\newtheorem{proposition}[theorem]{Proposition}
\newtheorem{lemma}[theorem]{Lemma}
\newtheorem{corollary}[theorem]{Corollary}
\theoremstyle{definition}
\newtheorem{example}[theorem]{Example}
\newtheorem{assumption}{Assumption}

\theoremstyle{remark}
\newtheorem{remark}[theorem]{Remark}
\DeclareMathOperator{\diam}{diam}
\DeclareMathOperator{\dist}{dist}
\newcommand{\id}{\operatorname{id}}
\newcommand{\Eex}{E_{\mathrm{ex}}}
\newcommand{\coloneqq}{\mathrel{:=}}

\numberwithin{equation}{section}
\allowdisplaybreaks[1]
\title{Local ground-state stability under distant perturbations\protect\\ and weak errors in long-range quantum systems}
\newsavebox{\authoremailbox}
\author[1,2]{\vspace*{-2ex}\'Angela Capel\textsuperscript{*}}
\author[1,2]{Tim M\"obus\textsuperscript{\textdagger}}
\author[1,2,3,4]{Kai Schmidt-Brauns\textsuperscript{\textdaggerdbl}}
\affil[1]{Department of Applied Mathematics and Theoretical Physics, University of Cambridge, Cambridge CB3 0WA, United Kingdom}
\affil[2]{Department of Mathematics, University of T\"ubingen, 72076 T\"ubingen, Germany}
\affil[3]{Department of Mathematics, Technical University of Munich, Garching, Germany}
\affil[4]{Munich Center for Quantum Science and Technology (MCQST), Munich, Germany}
\date{}
\begin{document}
\hypersetup{pageanchor=false}
\maketitle
\vspace*{-7ex}
\thispagestyle{empty}

\begin{abstract}
We study how local ground-state measurements respond to distant
perturbations and weak errors acting throughout a quantum spin system.
For frustration-free Hamiltonians with sufficiently fast power-law decay,
we prove polynomial stability under quantitative invertibility, local
energy control and boundary control. For positive interactions sharing a
product ground state with a uniform on-site excitation gap, we obtain
bounds independent of the strength and support size of strictly supported
distant perturbations. These bounds hold for decay exponent $\alpha>2D$
in dimension $D$, at arbitrary fixed background coupling, and extend to
finite-depth local unitary circuit images. If the
total pair coupling per site is uniformly smaller than the on-site gap in the product
representation, we obtain improved distance and error exponents, including
linear dependence on the weak-error strength. Matching examples show that
these exponents are optimal within this class. All bounds are uniform in
volume and also apply to states whose energy is close to the perturbed
ground-state energy. Neither a perturbed spectral gap nor a gapped
interpolation is required. Applications include polarized long-range
ferromagnets and entangled cluster ground states.
\end{abstract}

\vspace*{-1ex}
\setlength{\cftbeforesecskip}{1pt}
\setlength{\cftbeforesubsecskip}{1pt}
\makeatletter
\begingroup
\renewcommand\section{\@startsection{section}{1}{\z@}%
  {-1.5ex \@plus -1ex \@minus -.2ex}{1.5ex}%
  {\normalfont\Large\bfseries}}
\tableofcontents
\endgroup
\makeatother
\par\vfill
\begingroup
\centering\footnotesize
\sbox{\authoremailbox}{%
  \textsuperscript{*}ac2722@cam.ac.uk\qquad
  \textsuperscript{\textdagger}moebustim@gmail.com\qquad
  \textsuperscript{\textdaggerdbl}kai.schmidt-brauns@tum.de}
\rule{\dimexpr\wd\authoremailbox+2em\relax}{0.4pt}\par\nobreak
\usebox{\authoremailbox}\par
\endgroup

\thispagestyle{empty}
\newpage
\addtocounter{page}{-1}
\hypersetup{pageanchor=true}

\section{Introduction}

How much of a spin Hamiltonian must one know to predict the ground-state
magnetization at a single site? One might expect the influence of a defect
to decay with its distance from the observed spin. A ferromagnetic Ising
chain illustrates how this expectation can fail. Reversing a field at
one end can reverse the magnetization at the other, regardless of the
chain length \cite{BDRDF2022}. The accuracy of local predictions also
matters in analog quantum simulation, where two-site
correlations reveal antiferromagnetic order in trapped-ion chains
\cite{IslamEtAl2013} and checkerboard order in Rydberg atom arrays
\cite{EbadiEtAl2021}. When the implemented couplings differ slightly
from their target values throughout the sample, the norm of the total
perturbation can grow with the volume \cite{TFC2024}. We seek a
volume-independent bound on the change in a local ground-state expectation
in terms of the distance to a strong defect and the strength per site of
these distributed errors.

\begin{figure}[tb]
\centering
\begin{tikzpicture}[paperfigure]
 \node[anchor=west,font=\small\bfseries] at (0,4.05) {(a) Spatial perturbations};
 \fill[WeakError!5] (0,1.05) rectangle (9.5,3.05);
 \draw[WeakError!55] (0,3.2)--(0,3.35)--(9.5,3.35)--(9.5,3.2);
 \node[WeakError,fill=white,inner xsep=5pt] at (4.75,3.35)
 {weak errors $\varepsilon W$ may act anywhere};
 \fill[DistantError!15] (7.45,1.15) rectangle (9.05,2.95);
 \draw[black!75] (1.05,1.15) rectangle (2.55,2.95);
 \draw[DistantError] (7.45,1.15) rectangle (9.05,2.95);
 \foreach \x in {.6,1.4,2.2,3,3.8,4.6,5.4,6.2,7,7.8,8.6,9.4}{
   \foreach \y in {1.4,2.05,2.7}{\fill[black!45] (\x,\y) circle (1.1pt);}
 }
 \node[inner sep=2pt] at (1.8,2.05) {$A$};
 \node[DistantError,fill=DistantError!15,inner sep=2pt] at (8.25,2.05) {$X$};
 \draw[black!40,densely dotted] (2.2,1.15)--(2.2,.25);
 \draw[black!40,densely dotted] (7.8,1.15)--(7.8,.25);
 \node[anchor=north,fill=white,inner sep=2pt] at (1.8,1.0) {observation};
 \node[DistantError,anchor=north,fill=white,inner sep=2pt] at (8.25,1.0)
  {perturbation $V$};
 \draw[DistantError,<->] (2.2,.35)--(7.8,.35);
 \node[DistantError,fill=white,inner xsep=4pt] at (5,.35)
 {$R=\dist_1(A,X)$};
 \node[WeakError,anchor=west] at (0,-.3)
 {local error strength: $\varepsilon J_0(W)$};
 \draw[black!15] (10.05,-.45)--(10.05,4.2);
 \node[anchor=west,font=\small\bfseries] at (10.55,4.05) {(b) State energy};
 \draw[->,black!65] (10.8,1.05)--(10.8,3.45);
 \draw[black!65] (10.7,1.25)--(14.25,1.25);
 \node[anchor=north west] at (10.95,1.17) {$E_0(K)$};
 \draw[StateError!65,densely dashed] (10.8,3.05)--(14.25,3.05);
 \node[StateError,anchor=south west,font=\footnotesize]
  at (10.95,3.1) {$E_0(K)+\Eex$};
 \draw[black!70] (10.8,2.35)--(13.55,2.35);
 \fill[StateError] (11.25,2.35) circle (2pt);
 \node[anchor=south west] at (11.45,2.4) {$\Tr[K\sigma]$};
 \draw[StateError,<->] (14.05,1.25)--(14.05,3.05);
 \node[StateError,anchor=west,inner sep=2pt] at (14.05,2.15) {$\Eex$};
 \node[anchor=west,align=left,font=\footnotesize] at (10.55,.05)
 {The state energy lies within $\Eex$\\of the ground-state energy.};
\end{tikzpicture}
\caption{The three contributions to the local stability bound.
(a) The observation region $A$ is separated from the distant perturbation
$V$, while weak errors may also act inside $A$. While a strictly supported $V$ is shown,
the general result also allows inverse polynomially controlled tails outside $X$.
(b) The state $\sigma$ has energy at most $\Eex$ above the ground-state
energy $E_0(K)$. Colors match the Hamiltonian decomposition and
\eqref{eq:intro}.
\label{fig:three-errors}
}
\end{figure}
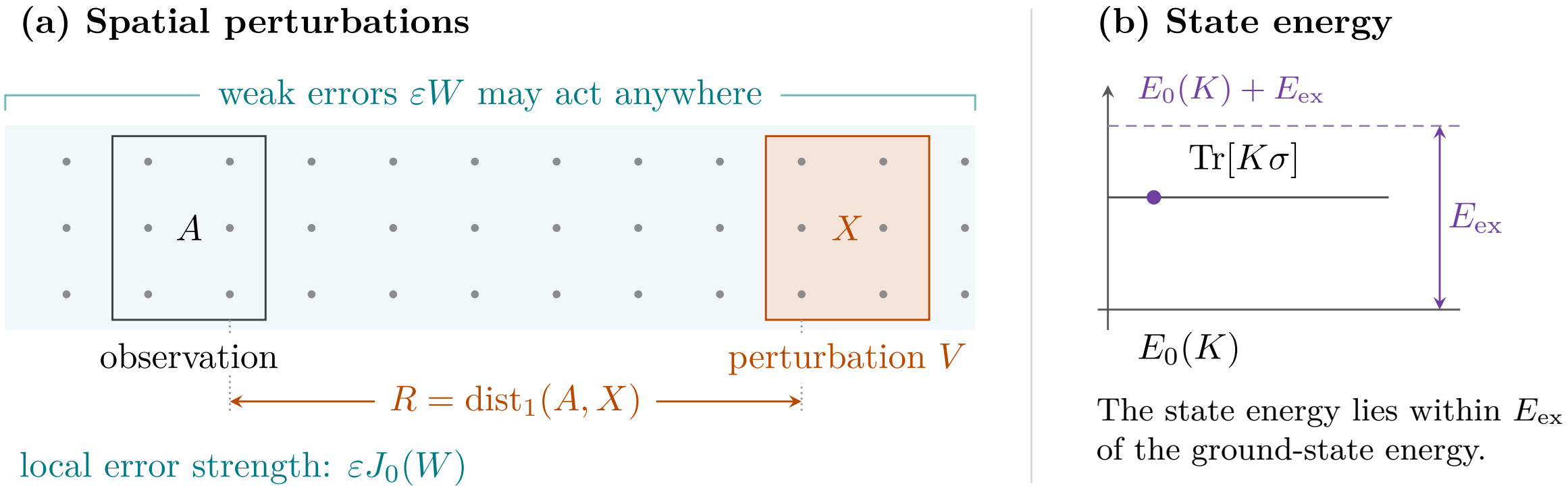

For power-law interactions, such a bound must account for direct couplings
between spins near the defect and spins in the observation region, even
at large separations. Introducing a strong defect may also close the
spectral gap or change the dimension of the ground space. We
therefore compare ground-state expectations directly, without assuming a
gapped interpolation. Let $H$ be the reference Hamiltonian on a finite
region of $\mathbb Z^D$, with ground state $\mu$. We consider
\begin{equation*}
 K\coloneqq H+\textcolor{DistantError}{V}
     +\textcolor{WeakError}{\varepsilon W},\qquad \varepsilon\ge0.
\end{equation*}
Here $\textcolor{DistantError}{V}$ is a possibly strong perturbation
anchored in a region $X$ far from the observation region $A$.
Every nonzero interaction term of $V$ has support intersecting $X$,
but may extend outside $X$ subject to the prescribed power-law decay bounds.
The weak errors $\textcolor{WeakError}{\varepsilon W}$ may act anywhere,
including inside $A$. Their local strength is $\varepsilon J_0(W)$, where
$J_0(W)$ is the maximum total strength of terms of $W$ involving any
site, as defined in \eqref{eq:interaction}.
We allow $\sigma$ to be any ground state of $K$, or a state whose expected
energy is at most $\Eex\ge0$ above the ground-state energy of $K$.
Figure~\ref{fig:three-errors} illustrates these three sources of error.

Our first theorem concerns frustration-free reference Hamiltonians:
their interaction terms are positive semidefinite, and the pure reference
state $\mu$ has zero energy for every term.
We assume that a state with sufficiently small energy in a region has
local expectations close to those of $\mu$ far from the boundary.
We also assume quantitative invertibility: after adding an auxiliary
system if needed, $\mu$ can be prepared from a product state by a unitary
evolution with power-law locality bounds. The precise conditions are
given in Section~\ref{sec:reference-assumptions}.

{For a simplified bound, suppose the local energy and boundary
prefactors in Assumption~\ref{ass:local} do not grow with the radius
($d_g=d_o=0$). The full theorem (Thm.~\ref{thm:main-general}) also
allows polynomial growth. Then, for every observable $O_A$ supported
in $A$, we obtain}
\begin{equation}\label{eq:intro}
 \bigl|\Tr[(\sigma-\mu)O_A]\bigr|
 \le C_A\|O_A\|\left(\textcolor{DistantError}{(1+R)^{-\chi}}
       +\textcolor{WeakError}{\bigl(\varepsilon J_0(W)\bigr)^{(\alpha-D(D+1))/(2\alpha)}}
       +\textcolor{StateError}{\sqrt{\Eex}}\right),
\end{equation}
where $R\coloneqq\dist_1(A,X)$ is the lattice distance between $A$ and $X$, and
$\alpha$ is the common decay exponent for the interactions and the
preparation dynamics.
The bound holds for $\alpha>D(D+1)$, any
$0<\chi<(\alpha-D(D+1))/(2(D+1))$, and sufficiently small
$\varepsilon J_0(W),\Eex$. The constant $C_A$ is independent of the system size.
The three terms describe the effects of distance, weak errors, and
energy above the perturbed ground-state energy.
We assume neither a uniform spectral gap nor a unique ground state for $K$.

For perturbations
with tails extending from $X$, the constant in \eqref{eq:intro} depends on
their prescribed strength and decay bounds. Our second theorem treats
positive interactions with a common product ground state and an on-site
excitation gap. Theorem~\ref{thm:product-circuit} gives a stronger
conclusion: the bound is
independent of the norm and support size of a strictly supported distant
perturbation. In this class, $\alpha>2D$ suffices at arbitrary fixed
background coupling. The result extends to finite-depth local unitary
circuit images, including entangled ground states. Frustration freeness is required of the reference
Hamiltonian, not of the perturbed Hamiltonian $K$.

Theorem~\ref{thm:weak-parent} improves the powers under an additional
weak-coupling condition in the product-state representation: the
total pair coupling at each site is uniformly smaller than the on-site gap.
The distant perturbation remains unrestricted in strength.
The distance exponent improves to $\alpha$ for fixed perturbation support
and to $\alpha-D$ uniformly in the support size when $\alpha>D$.
The bound becomes linear in the local weak-error strength, while the
excess-energy contribution scales as $\sqrt{\Eex}$.
Matching examples show that these powers are sharp within this class.
The optimal powers for the general reference class remain open.

{We first discuss earlier stability bounds that also avoid a
gapped interpolation.}
Bulk comparison estimates give stability and boundary
insensitivity for weak finite-range perturbations of gapped product
Hamiltonians \cite{Yarotsky2004,Yarotsky2005}. Building on this comparison,
Henheik, Teufel, and Wessel proved exponential local stability under
arbitrary strictly supported perturbations, with constants independent of
their norm \cite{HTW2022}. Their reference Hamiltonian need not be
frustration free, but its interaction must be sufficiently weak and of
finite range.

Bachmann et al.~used a variational state replacement
to prove stretched-exponential stability for invertible frustration-free
ground states with rapidly decaying interactions, local gaps, and
open-boundary regularity \cite[Thm.~1]{BDRDF2022}. The local error is
bounded by $Ce^{-cR^\beta}$ for some $0<\beta<1$.
The estimate applies to every
perturbed ground state. Perturbation terms may extend outside the
designated region, provided they intersect it. Quantitative control of
these tails must remain part of the fixed data, as discussed in
Example~\ref{rem:impurity-uniformity}. Our general theorem treats
power-law decay and simultaneously includes distributed errors and
positive excess energy.

A different approach follows states along a uniformly gapped path.
Quasi-adiabatic continuation and spectral flow provide quasi-local
transport along such paths \cite{HW2005,BMNS2012}, with infinite-volume
fermionic extensions under a uniform bulk-gap condition along the path
\cite{BTW2026}.
For isolated eigenstates, exponentially local transformations can be
constructed \cite{DRS2015}. For exponentially decaying interactions,
Gaussian-filter methods give exponential
local stability for normalized spectral projections along uniformly
gapped paths. The perturbation region may grow with the system,
provided the local interaction strengths and their rates of change remain
uniformly bounded \cite{BDFW2026}. For two-body power-law interactions
with $\alpha>2D$, Wang and Hazzard obtain local perturbation bounds with
distance decay $R^{-\alpha}$ under a uniformly gapped interpolation
\cite[Sec.~II.B and App.~B.1]{WH2023}. Polynomial locality and spectral-flow bounds are also
available for long-range fermion and spin systems \cite{TW2025}, while
commuting reference interactions allow improved estimates \cite{LW2025}.
These gapped-path results do not require frustration freeness. Their
spectral hypotheses, however, need not persist when a strong defect is
introduced.

Distributed errors are also relevant to analog quantum simulation.
In finite-range systems, a uniformly gapped interpolation yields
volume-independent error bounds for local ground-state observables,
linear in the local perturbation strength
\cite[Prop.~6]{TFC2024}. Truncating long-range interaction tails
leads to local-observable error bounds in terms of the discarded local
strength, weighted by support size, provided the truncation path remains
uniformly gapped \cite{Li2026}.

For gapped frustration-free Hamiltonians, local topological quantum order
and suitable local-gap conditions ensure that the spectral gap remains
open under sufficiently weak, rapidly decaying perturbations
\cite{BHM2010,MZ2013,NSY2022}. An infinite-volume version preserves the
bulk gap without requiring a uniform finite-volume gap \cite{NSY2024}.
Ising-type models also admit gap and degeneracy stability under
sufficiently weak, symmetry-preserving summable long-range perturbations
\cite{LL2023}.
Related local-indistinguishability conditions also control the robustness
of projected entangled pair states under suitable tensor perturbations
\cite{CMPS2013}. These results motivate local boundary control but do not
yield the strong-perturbation bounds of Theorem~\ref{thm:main}.

At positive temperature, decay of correlations implies locality and
stability of Gibbs states \cite{CMTW2025,MSAC2026}.
Correlation and local-indistinguishability estimates hold uniformly in
temperature for weak finite-range interactions preserving a gapped product
ground state \cite{AHLW2025}. However, the corresponding locality bound
for arbitrary perturbations depends on temperature and perturbation
strength, so it does not directly yield a uniform zero-temperature comparison.

The proof of Theorem~\ref{thm:main} follows the variational approach in
\cite{BDRDF2022}. We replace part of a perturbed state by the reference
state, estimate the energy cost, and iterate the resulting local bound.
The main work is to control long interaction terms across the boundary
while retaining enough decay to sum their contributions. The same
comparison includes weak errors throughout the system and positive excess
energy. For the product and circuit classes in
Theorem~\ref{thm:product-circuit}, the state replacement leaves the
expectation of a sufficiently distant perturbation supported entirely in
$X$ unchanged. Its contribution to the energy difference therefore vanishes.
Theorem~\ref{thm:weak-parent} instead uses a direct bound on excitation
amplitudes to obtain sharper distance and error exponents under weak coupling.

Applications include polarized long-range Heisenberg and easy-axis XXZ
ferromagnets, as well as noncommuting Hamiltonians with entangled cluster
ground states. A strong local field in the ferromagnetic examples can
produce a crossing of the lowest energy levels, showing that our bounds
can apply when a gapped interpolation is unavailable. The arbitrary-coupling
and weak-coupling results apply to both model families under their
respective assumptions. For both model families, the prefactor depends on
the number of observed sites, independently of the diameter of the
observation region. Thus, for two observed spins at a fixed distance from
the defect region, the bound on their joint state is uniform in their
separation.

Section~\ref{sec:setting} introduces the notation, perturbation classes
and energy convention. Section~\ref{sec:main} presents the perturbed
Hamiltonian and the results with their assumptions.
Section~\ref{core:section} proves Theorems~\ref{thm:main}
and~\ref{thm:product-circuit} by variational comparison.
Section~\ref{sec:weak-parent} proves Theorem~\ref{thm:weak-parent}
by excitation-amplitude estimates. Section~\ref{ex:section}
gives the applications and examples testing the assumptions.
Section~\ref{sec:scope} discusses limitations and further questions.
Appendix~\ref{sec:weak-sharpness} gives the sharpness examples and
Appendix~\ref{app:energy-comparison} proves the one-step energy comparison.
Appendix~\ref{app:spin-models} verifies the assumptions for the two spin models.
Appendix~\ref{app:preparation-lr} derives the Lieb--Robinson bound used in
Lemma~\ref{lem:preparation-locality} from Assumption~\ref{ass:inverse}.

\addtocontents{toc}{\protect\setcounter{tocdepth}{2}}
\section{Setting}\label{sec:setting}

Let $D\ge1$ be an integer and let $\Lambda$ be any finite nonempty subset
of $\mathbb Z^D$. Distances are measured in the $\ell^1$-metric $\dist_1$ of
$\mathbb Z^D$, restricted to $\Lambda$.
The region may have any shape and need not be connected.
A finite-dimensional Hilbert space
$\mathcal H_x$ is attached to each site $x$. For $A\subseteq\Lambda$, write
$A^{\mathrm c}\coloneqq\Lambda\setminus A$ and $\mathcal H_A\coloneqq\bigotimes_{x\in A}\mathcal H_x$.
Let $\mathcal A_A\coloneqq\mathcal B(\mathcal H_A)$ be the algebra of operators on $\mathcal H_A$.
We identify $O_A\in\mathcal A_A$
with $O_A\otimes I_{A^{\mathrm c}}$ on $\mathcal H_\Lambda$, where $I_B$
is the identity matrix on $\mathcal H_B$. We omit the subscript when the
space is clear. The identity map on matrices is given by
$\id(O)\coloneqq O$. We denote the operator norm by $\|\cdot\|$ and the trace norm
by $\|\cdot\|_1$. For a density matrix $\rho$ on $\mathcal H_\Lambda$
($\rho\ge0$, $\Tr[\rho]=1$), its reduced density matrix on $A$ is
$\rho_A\coloneqq\Tr_{A^{\mathrm c}}[\rho]$.

For $r\in\mathbb N_0$, define the $r$-neighbourhood of $A$ and the ball
of radius $r$ about $x\in\Lambda$ by
\begin{equation*}
 A_r\coloneqq\{y\in\Lambda:\dist_1(y,A)\le r\},
 \qquad B_r(x)\coloneqq\{x\}_r.
\end{equation*}
Lattice distances are integers, so for real $t\ge0$ we set
$A_t\coloneqq A_{\lfloor t\rfloor}$ and $B_t(x)\coloneqq B_{\lfloor t\rfloor}(x)$.
We set $\dist_1(A,\varnothing)\coloneqq\infty$.
For $n\in\mathbb N_0$, let $\mathsf S_n(x)\coloneqq\{y\in\Lambda:\dist_1(x,y)=n\}$
be the shell at distance $n$. Then
\begin{equation}\label{eq:lattice-counts}
 |B_r(x)|\le(2r+1)^D,\qquad
 |\mathsf S_n(x)|\le 2^D(1+n)^{D-1},\qquad
 |A_r|\le |A|(2r+1)^D.
\end{equation}
The ball lies in a cube with $2r+1$ sites along each axis. For $y\in\mathsf S_n(x)$,
the absolute coordinates of $y-x$ form a weak composition of $n$
\cite[Sec.~1.2]{Stanley2011}. Each of the first $D-1$ coordinates has at
most $n+1$ possible absolute values, and their sum determines the last
absolute value. There are at most $2^D$ choices of signs. The last bound
follows from $A_r=\bigcup_{x\in A}B_r(x)$.

Write $\mathcal P_f(\Lambda)\coloneqq\{S\subseteq\Lambda:|S|<\infty\}$ for the set of finite subsets of $\Lambda$.
Following \cite[Sec.~2.1]{BCPH2025}, an \emph{interaction} on $\Lambda$
is a family $H\coloneqq(h_S)_{S\in\mathcal P_f(\Lambda)}$ of self-adjoint
operators with $h_S\in\mathcal A_S$ for each $S$. Each term is
\emph{supported in $S$}, meaning that on the full lattice it has the
form $h_S\otimes I_{S^{\mathrm c}}$, with the identity on every site
outside $S$. The smallest such set is the support of the term. We set
$h_\varnothing\coloneqq 0$. The open-boundary Hamiltonian on $A\subseteq\Lambda$
is the sum of the terms labelled by subsets of $A$,
\begin{equation*}
 H_A\coloneqq\sum_{\varnothing\ne S\subseteq A}h_S.
\end{equation*}
We write $H\coloneqq H_\Lambda$ for the full Hamiltonian.
In sums over interaction terms, $S$ ranges over the nonempty subsets of
$\Lambda$ satisfying the indicated conditions. We measure the strength
at one site and the coupling between two sites by
\begin{equation}\label{eq:interaction}
 J_0(H)\coloneqq\sup_{x\in\Lambda}\sum_{S\ni x}\|h_S\|,
 \qquad
 J_{xy}(H)\coloneqq\sum_{S\supseteq\{x,y\}}\|h_S\|\quad(x\ne y).
\end{equation}
We call $J_0(H)$ the local interaction strength. The subscript $0$
indicates that the sum has no support-size weight.

We call $H$ a \emph{power-law interaction} if there are constants
$g_H\ge0$ and $\alpha>0$, independent of $\Lambda$, such that
\begin{equation*}
 J_{xy}(H)\le g_H(1+\dist_1(x,y))^{-\alpha}
 \qquad \text{for all distinct }x,y\in\Lambda.
\end{equation*}
Any $\alpha$ for which this bound holds is a \emph{decay exponent} of $H$.

An interaction $V\coloneqq\sum_S v_S$ is \emph{anchored on $X\subseteq\Lambda$}
if the label of every nonzero term intersects $X$. For example, a
two-site term coupling $x\in X$ to $y\in X^{\mathrm c}$ is anchored on
$X$. A perturbation \emph{strictly supported on $X$} is a self-adjoint
operator $V_X\in\mathcal A_X$ acting entirely within $X$.
This distinction determines which perturbation parameters enter
our bounds (Ex.~\ref{rem:impurity-uniformity}).

For a self-adjoint Hamiltonian $K$, write
$E_0(K)\coloneqq\min\operatorname{spec}K$. A density matrix $\sigma$ has
excess energy at most $\Eex\ge0$ if
\begin{equation}\label{eq:excess-energy}
 \Tr[K\sigma]\le E_0(K)+\Eex.
\end{equation}
For $\Eex=0$, this condition says precisely that $\sigma$ is
supported in the ground space of $K$. We use total excess energy
because our estimates concern local measurements. For example, in a
system of independent spins with unit excitation energy, flipping one
spin in the ground state gives an excess energy per site of $1/|\Lambda|$,
even though the flipped spin is orthogonal to its ground state
(Sec.~\ref{sec:scope}).

Unless stated otherwise, all constants in our assumptions are
independent of $\Lambda$. The constants $C,c>0$ may change between
estimates, with their dependencies specified in each statement.
We write $f(t)=O(g(t))$ if $|f(t)|\le C|g(t)|$ sufficiently near
the stated limit, for some constant $C$ independent of $t$.

\section{Main results}\label{sec:main}
Let $H\coloneqq\sum_Sh_S$ and $W\coloneqq\sum_Sw_S$ be Hamiltonians defined by
self-adjoint interactions on $\Lambda$, and let $V=V^*\in\mathcal A_\Lambda$.
Set
\begin{equation}\label{eq:perturbed}
 K\coloneqq H+V+\varepsilon W,\qquad\varepsilon\ge0.
\end{equation}
Here $H$ is the reference Hamiltonian. The perturbation $V$ is anchored
on a certain $X \subseteq \Lambda$ or strictly supported on $X$, as specified below.
For an observation region $A$, its separation from $X$ is
$R\coloneqq\dist_1(A,X)$. Theorem~\ref{thm:main-general} instead uses
$R\coloneqq\dist_1(x_0,X)$, measured from the centre of the observation ball
$B_\ell(x_0)$.
Anchored terms may extend outside $X$, even into $A$.
We assume $J_0(W)<\infty$ and allow $W$ to act anywhere, including in $A$.
We control its local strength $\varepsilon J_0(W)$. Note that the operator
norm of $\varepsilon W$ need not be small. The bounds apply to states
$\sigma$ of excess energy at most $\Eex$ for $K$.

Theorem~\ref{thm:main} gives a general stability bound under
Assumptions~\ref{ass:reference}--\ref{ass:inverse}.
Theorems~\ref{thm:product-circuit} and ~\ref{thm:weak-parent} treat product ground states and
circuit images, with separate conclusions in Theorem~\ref{thm:product-circuit} for arbitrary fixed coupling, and in Theorem~\ref{thm:weak-parent}
with sharper bounds at weak coupling. Table~\ref{tab:comparison} compares the three regimes.

\subsection{Theorem I: Local stability of invertible ground states}\label{sec:reference-assumptions}
{Let us begin by stating the required assumptions (Assump.~\ref{ass:reference}--\ref{ass:inverse}) for the general reference
Hamiltonians in our first main result. We discuss below their physical significance as well as their use in the validity of Theorem~\ref{thm:main}.} 
Theorem~\ref{thm:product-stability} uses concrete hypotheses on the
product-state representation, which are stated separately in Section~\ref{sec:product-regimes}.

\subsubsection{Assumptions for general reference Hamiltonians.}
\begin{figure}[h!]
\centering
\resizebox{\linewidth}{!}{%
\begin{tikzpicture}[
  x=1cm,y=1cm,>=Stealth,text=black,font=\fontsize{9}{11}\selectfont,
  heading/.style={anchor=west,font=\fontsize{10}{12}\selectfont\bfseries},
  note/.style={font=\fontsize{8}{9.5}\selectfont,inner sep=1.5pt}]

\node[heading] at (0,7.15) {I. Restricting a ground state};
\node[heading] at (7.40,7.15) {II. Local energy and interior agreement};
\draw[black!15] (7.07,3.25) -- (7.07,7.25);

\filldraw[fill=DistantError!15,draw=DistantError,rounded corners=3pt]
  (.18,4.63) rectangle (2.80,6.55);
\node[text=DistantError] at (.55,6.20) {$\Lambda$};
\foreach \x in {1.49,5.52}{
  \filldraw[fill=WeakError!17,draw=WeakError,line width=.85pt]
    (\x,5.48) ellipse (.76cm and .43cm);
  \node[text=WeakError] at (\x,5.48) {$\Omega$};
}
\draw[->,line width=.9pt] (3.02,5.48)--(4.52,5.48);
\node[note] at (3.77,5.86) {$\operatorname{Tr}_{\Lambda\setminus\Omega}$};
\node[font=\fontsize{12}{14}\selectfont,text=StateError] at (1.49,4.23) {$\mu$};
\node[font=\fontsize{12}{14}\selectfont,text=StateError] at (5.52,4.23) {$\mu_\Omega$};
\node[note] at (1.49,3.79) {ground state of $H_\Lambda$};
\node[note] at (5.52,3.79) {ground state of $H_\Omega$};

\begin{scope}[shift={(8.96,5.31)},x=.325cm,y=.325cm]
  \filldraw[draw=DistantError,fill=DistantError!15] (4,0)--(0,4)--(-4,0)--(0,-4)--cycle;
  \filldraw[draw=WeakError,fill=WeakError!17,line width=.9pt]
    (2,0)--(0,2)--(-2,0)--(0,-2)--cycle;
  \foreach \i in {-4,...,4}{
    \foreach \j in {-4,...,4}{
      \pgfmathtruncatemacro{\level}{abs(\i)+abs(\j)}
      \ifnum\level<5\relax
        \fill[black!45] (\i,\j) circle[radius=.85pt];
      \fi
    }
  }
  \fill[black] (0,0) circle[radius=1.65pt];
  \node[note,anchor=north] at (0,-.1) {$x$};
  \draw[DistantError!65,densely dotted,line width=.45pt] (2,0)--(2,1.75) (4,0)--(4,1.75);
  \draw[DistantError,|-|,line width=.55pt] (2,1.75)--(4,1.75)
    node[midway,above,note,text=DistantError] {$k$};
\end{scope}
\filldraw[draw=DistantError,fill=DistantError!15] (10.65,6.23) rectangle (11.01,6.43);
\node[anchor=west,note,text=DistantError] at (11.12,6.33) {outer ball $B_r(x)$};
\filldraw[draw=WeakError,fill=WeakError!17] (10.65,5.78) rectangle (11.01,5.98);
\node[anchor=west,note,text=WeakError] at (11.12,5.88) {interior $B_{r-k}(x)$};
\node[anchor=west,note,text=StateError] at (10.62,5.21) {Low energy bounds the};
\node[anchor=west,note,text=StateError] at (10.62,4.86) {weight outside $\operatorname{ran}P_{x,r}$.};
\node[anchor=west,note] at (10.62,4.32) {For $P_{x,r}\rho P_{x,r}=\rho$,};
\node[anchor=west,note] at (10.62,3.92)
  {$\rho_{B_{r-k}(x)}\approx\mu_{B_{r-k}(x)}$.};

\draw[black!15] (0,3.08)--(14.87,3.08);
\node[heading] at (0,2.64) {III. Preparation on physical and auxiliary spins};

\node[note] at (2.36,2.04) {product over sites};
\foreach \x/\lab in {.62/1,1.73/2,4.10/n}{
  \draw[draw=StateError,fill=StateError!6,rounded corners=2pt]
    (\x-.42,.52) rectangle (\x+.42,1.62);
  \node[note,text=WeakError] at (\x,1.31) {$\mathcal H_{\lab}$};
  \node[note,text=DistantError] at (\x,.85) {$\mathcal K_{\lab}$};
  \node[note,text=StateError] at (\x,.20) {$\Pi_{\lab}$};
}
\node at (2.89,1.06) {$\cdots$};
\draw[->,StateError,line width=.95pt] (5.07,1.09)--(9.25,1.09);
\node[text=StateError] at (7.16,1.52) {$U(1)$};
\node[note] at (7.16,.73) {power-law local preparation};
\node[note] at (11.98,2.04) {product between layers};
\filldraw[draw=WeakError,fill=WeakError!17,rounded corners=2pt]
  (9.82,1.16) rectangle (14.14,1.64);
\filldraw[draw=DistantError,fill=DistantError!15,rounded corners=2pt] (9.82,.48) rectangle (14.14,.96);
\node[note,text=WeakError] at (11.98,1.40) {physical spins \(\ \mu\)};
\node[note,text=DistantError] at (11.98,.72) {auxiliary spins \(\ \mu'\)};
 \path ([xshift=-3pt,yshift=-3pt]current bounding box.south west)
   rectangle ([xshift=3pt,yshift=3pt]current bounding box.north east);
\end{tikzpicture}%
}
\caption{Assumptions on the reference state.
I. Restricting a ground state $\mu$ on $\Lambda$ to $\Omega$ gives a
ground state $\mu_\Omega$ of the open-boundary Hamiltonian $H_\Omega$.
Indeed, each term retained in $H_\Omega$ already has zero energy in $\mu$,
so $\Tr[H_\Omega\mu_\Omega]=0$.
II. Local energy controls the weight outside $\operatorname{im}P_{x,r}$.
Within this subspace, the buffer $k$ controls the error in the reduced
state on $B_{r-k}(x)$ through \eqref{eq:obc}.
III. The preparation starts from a product over sites, with each site
containing a physical spin and an auxiliary spin. The final state
$\mu\otimes\mu'$ factorizes between the two layers, each of which may
have correlations across sites.}
\label{fig:reference-assumptions}
\end{figure}
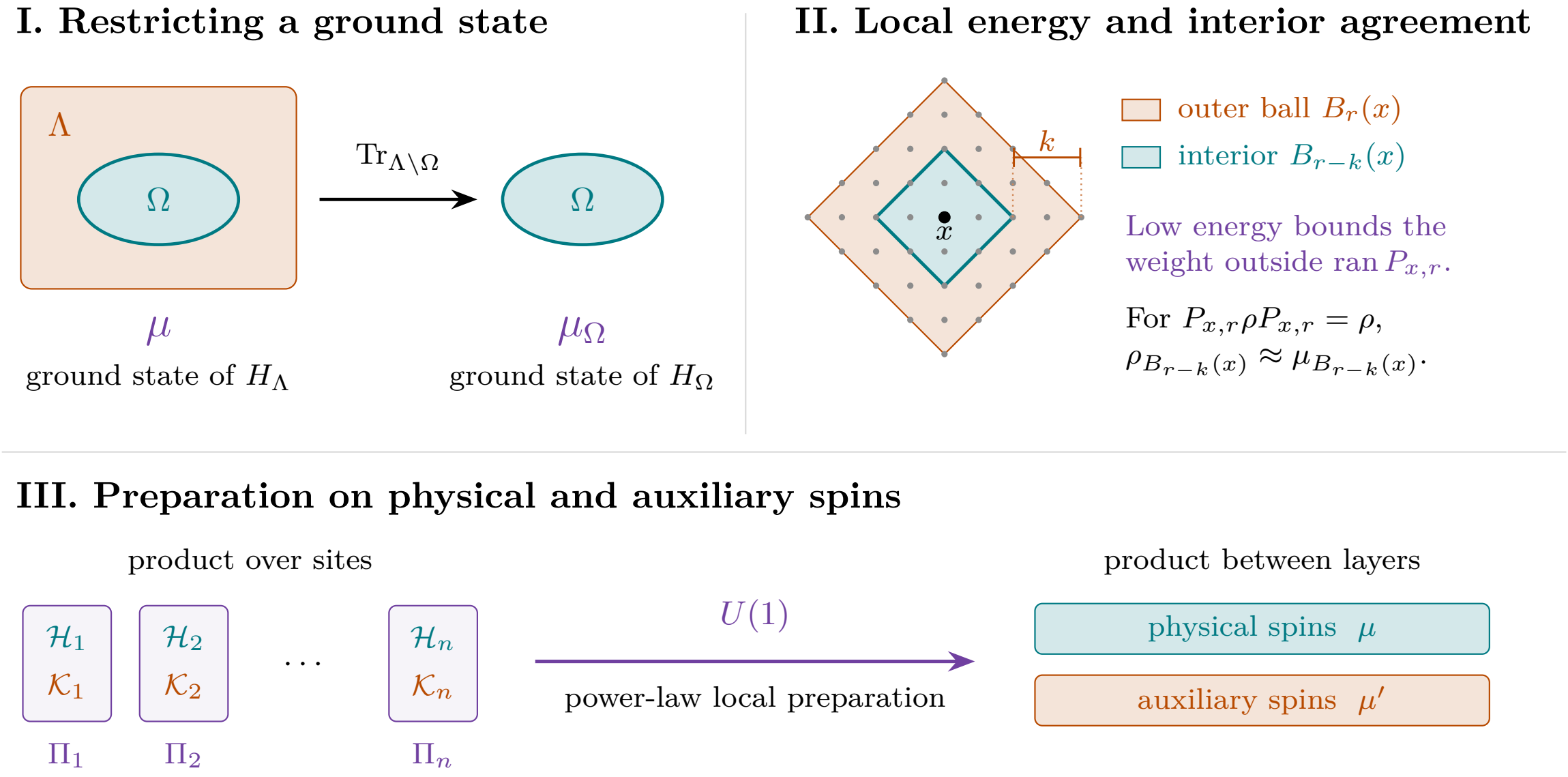

Fix $\alpha>D$ and exponents $d_g,d_o\geq0$. In Assumption~\ref{ass:local},
the subscript $g$ refers to the local gap and $o$ to open-boundary regularity.
The corresponding factors are $C_g(1+r)^{d_g}$ and $C_o(1+r)^{d_o}$,
where $r$ is the ball radius and $C_g,C_o$ are independent of $r$.
Let $H\coloneqq\sum_S h_S$ have finite $J_0(H)$ \eqref{eq:interaction}
and decay exponent $\alpha$. Let $\mu$ be a pure reference state.
Figure~\ref{fig:reference-assumptions} illustrates the local energy constraints,
interior agreement and preparation condition imposed on the reference state.

\begin{assumption}[Positivity and frustration freeness]
\label{ass:reference}
Every interaction term $h_S$ is positive semidefinite.
The reference state $\mu$ minimizes all terms simultaneously, with
$\Tr[h_S\mu]=\min\operatorname{spec}(h_S)=0$ for every $S$.

\textit{Physical meaning: Even where interactions share spins, $\mu$
puts each interaction in its ground space. Cutting the interactions
across the boundary of a region therefore leaves the spins inside in
a ground state of the open-boundary Hamiltonian.}
\end{assumption}

{
To check frustration freeness, one can find the ground space of each term
separately and ask whether these spaces share a vector. In the ferromagnets of
Proposition~\ref{prop:xxz}, the fully polarized state minimizes both the
field energy at each site and the exchange energy of each interacting pair.
The entangled valence-bond ground state of the spin-one AKLT chain likewise
minimizes each nearest-neighbour interaction, which penalizes total spin two.
No neighbouring pair has a component in that sector \cite[Sec.~2]{AKLT1988}.
Whenever the terms have a common minimizing state, subtracting the lowest
eigenvalue from each term gives the normalization in
Assumption~\ref{ass:reference} without changing any ground state or spectral
gap. For any nonempty region $\Omega\subseteq\Lambda$, the open-boundary
Hamiltonian $H_\Omega$ retains only terms supported entirely in $\Omega$,
so the reduced state $\mu_\Omega$ is itself a ground state of $H_\Omega$
(Fig.~\ref{fig:reference-assumptions}(I)). This lets us compare the energy removed
from the interior of a region with the cost of restoring the reference state
across its boundary, as in the local stability proof of  \cite[Assump.~1 and Sec.~3]{BDRDF2022}. Frustration freeness of the
reference Hamiltonian also underlies the spectral-gap stability result of \cite{MZ2013}. Here the perturbations may introduce
frustration.
}

The next assumption quantifies local agreement with the reference state in a ball’s interior.
\begin{assumption}[Local energy and boundary control]
\label{ass:local}
There are constants $C_g,C_o>0$, independent of the volume and the choice
of ball, such that for every $x\in\Lambda$ and $r\ge1$ one can choose an
orthogonal projection $P_{x,r}\in\mathcal A_{B_r(x)}$ satisfying both
conditions below. The weight outside its range is controlled by the local
energy through the operator inequality
\makeatletter
\begingroup
\edef\firstconditionnumber{\number\numexpr\value{equation}+1\relax}
\renewcommand{\tagform@}[1]{\maketag@@@{(\ifnum\value{equation}=\firstconditionnumber\relax
  Low energy control\else Boundary control\fi, \ignorespaces#1\unskip)}}
\begin{align}
 I-P_{x,r}&\le C_g(1+r)^{d_g}H_{B_r(x)}.\label{eq:coercivity}\\
\intertext{For this same projection, we require that every density matrix
$\rho$ on $B_r(x)$ supported in its range
($P_{x,r}\rho P_{x,r}=\rho$) satisfy, for every $0\le k\le r$,}
 \|\rho_{B_{r-k}(x)}-\mu_{B_{r-k}(x)}\|_1
       &\le C_o(1+r)^{d_o}(1+k)^{-\alpha}.\label{eq:obc}
\end{align}
\endgroup
\makeatother
Both conditions include radii for which $B_r(x)=\Lambda$.

\textit{Physical meaning: The local energy bounds the weight of a state
outside the chosen subspace. Within that subspace, states may differ
near the boundary, but measurements deep in the interior must give
approximately the same expectation values as in $\mu$
(Fig.~\ref{fig:reference-assumptions}(II)). The subspace
may therefore include excited states whose effects are confined to the
boundary region within the accuracy of \eqref{eq:obc}.}
\end{assumption}

{Any two density matrices have trace-norm distance at most $2$. If
$d_o\ge\alpha$, this alone gives \eqref{eq:obc} with $C_o\coloneqq 2$ for all
$k\le r$. In the regime $\alpha>d_o$ of Theorem~\ref{thm:main}, taking
$k=r$ shows that every state in the chosen subspace must agree with $\mu$ at the center
$x$ up to $C_o(1+r)^{d_o-\alpha}$, which tends to zero as $r$ grows.}

When $P_{x,r}$ projects onto $\ker H_{B_r(x)}$, \eqref{eq:coercivity}
bounds the inverse local gap and \eqref{eq:obc} controls the influence of
the open boundary. {\cite{BDRDF2022} uses these two properties to prove local
stability against distant perturbations.
In spectral-gap stability, the interior agreement of local ground states is
called \emph{local topological quantum order} (LTQO). \cite[Defs.~4--5 and Cor.~3]{MZ2013} combine it with a local-gap bound and give its trace-norm formulation. \cite[Thm.~3.11]{MN2018} uses a uniform
interval gap and polynomial LTQO for open spin chains. Subsequently,
\cite{NSY2024} allows polynomially closing local gaps and
compares interior expectations with an infinite-volume reference state
in their bulk-gap stability theorem.}

{The boundary estimate can also be verified in concrete models. Interior
expectations become exponentially insensitive to the boundary for parent
Hamiltonians of translation-invariant injective matrix product states
\cite[App.~A, Thm.~11]{CMPS2013} and along growing regions of the
hexagonal and Lieb-lattice AKLT models \cite[Thm.~1.1]{JNY2026}.}
Assumption~\ref{ass:local} also permits $P_{x,r}$ to include low-energy
boundary excitations that obey the same interior bound. {\cite{MZ2013} discusses imposing LTQO on low-energy spectral subspaces.} Example~\ref{ex:soft} gives
an example with a nonuniform local gap.

To see how boundary control can fail even with a local gap, consider the qubit
chain $\{1,\ldots,L\}$, let $Z_i$ be the Pauli $Z$ matrix at site $i$, and take
\begin{equation*}
 H\coloneqq\frac12\sum_{i=1}^{L-1}(I-Z_iZ_{i+1})+\frac12(I-Z_1).
\end{equation*}
Its unique ground state is the all-up product state
$\ket{\uparrow\cdots\uparrow}\coloneqq\bigotimes_{i=1}^L\ket{\uparrow}_i$,
where $Z_i\ket{\uparrow}_i=\ket{\uparrow}_i$ at each site. The boundary field
at the first site fixes the global orientation to up \cite[Sec.~1.1.3]{BDRDF2022}. Removing the last term is a
bounded perturbation at the first site, but then the all-down state is also a
ground state and differs locally at every site. {On any ball excluding site~$1$,
both orientations have zero local energy, so \eqref{eq:coercivity} forces
both into the range of $P_{x,r}$. The all-down state has trace-norm
distance exactly $2$ from $\mu$ at the center. Since such balls can have
arbitrarily large radius as the chain grows, this family violates
\eqref{eq:obc} for $\alpha>d_o$.}

For a Hamiltonian satisfying Assumptions~\ref{ass:reference}
and~\ref{ass:local}, the inclusion of arbitrarily large radii implies
that $\mu$ is the unique ground state of $H$ in each finite
volume whenever $\alpha>d_o$, as required below.
Indeed, every ground state is supported in $P_{x,r}$ by
\eqref{eq:coercivity}. For sufficiently large $r$, both $B_r(x)$ and
$B_{r/2}(x)$ equal $\Lambda$. Choose $k=r/2$ in \eqref{eq:obc}
and let $r\to\infty$.
The resulting trace-norm distance from $\mu$ on the whole volume tends to zero.
This does not impose uniqueness on the perturbed Hamiltonian.

For the variational comparison, we also need to replace part of a state
by the reference state with controlled effects elsewhere. The following
preparation assumption will provide this construction.

\begin{assumption}[Quantitative invertibility]\label{ass:inverse}

For each site $x\in\Lambda$, let $\mathcal K_x$ be a finite-dimensional
auxiliary space. This auxiliary layer uses the same lattice sites and
metric, but its local spaces need not equal $\mathcal H_x$.
Write $\mathcal K\coloneqq\bigotimes_x\mathcal K_x$.

On the enlarged
site spaces $\mathcal H_x\otimes\mathcal K_x$, there are a product state
$\Pi\coloneqq\bigotimes_x\Pi_x$, a state $\mu'$ on the auxiliary system, and
an absolutely continuous unitary path $U(t)$ on $[0,1]$, with $U\coloneqq U(1)$,
such that
\begin{equation}\label{eq:inverse}
 U\Pi U^*=\mu\otimes\mu',\qquad
 U'(t)=-\mathrm iQ(t)U(t),\quad U(0)=I.
\end{equation}
The evolution equation is understood almost everywhere on $[0,1]$.
The terms $q_S(t)$ of $Q(t)\coloneqq\sum_S q_S(t)$ are supported on the enlarged
sites in $S$, self-adjoint, and norm integrable
on $[0,1]$. For a nonnegative integrable function $g$,
\begin{equation}\label{eq:generator}
 \sum_{S\supset\{x,y\}}\|q_S(t)\|
 \le g(t)(1+\dist_1(x,y))^{-\alpha}\quad(x\ne y),
 \qquad \int_0^1g(t)\,dt\le G.
\end{equation}
The constant $G$ is uniform in the volume. The on-site terms need no
uniform norm bound.

\textit{Physical meaning: After adjoining a suitable auxiliary state, the
combined reference state can be disentangled into a product state by a
unitary evolution with controlled spatial spread. Reversing this evolution
allows local state replacement with controlled effects elsewhere
\cite[Secs.~2.3.1 and~3.1]{BDRDF2022}.}
\end{assumption}

The parameter $t$ in $U(t)$ and $Q(t)$ describes preparation, not a
perturbation path for $H$ and no gap is assumed for $Q(t)$.
The assumption holds for circuits whose depth and the diameter of each
gate's support are bounded independently of the system size.
{For example, two layers of controlled-$Z$ gates on pairs $(i,i+1)$,
one for even $i$ and one for odd $i$, prepare the cluster state
of Section~\ref{ex:cluster-section} from $\ket{+}^{\otimes|\Lambda|}$,
where $\ket{+}\coloneqq(\ket{0}+\ket{1})/\sqrt{2}$
\cite{RBB2003}. To see how the auxiliary spins in
Figure~\ref{fig:reference-assumptions}(III) can participate, consider an even
chain with a physical and an auxiliary spin-$\tfrac12$ at each site.
Start with one singlet per site, pairing its physical and auxiliary spins.
On each pair $(1,2),(3,4),\ldots$, swap the auxiliary spin on the left
with the physical spin on the right. This single layer of swaps produces
one singlet on each selected pair in the physical chain and a separate
copy of the same dimer state in the auxiliary chain.}

{A weighted graph state illustrates the power law in
\eqref{eq:generator}. Let $n_x\coloneqq\ketbra{1}{1}_x$ and take
$Q\coloneqq\sum_{x<y} J_{xy}n_xn_y$, summing once over each pair, with real couplings
$|J_{xy}|\le J(1+\dist_1(x,y))^{-\alpha}$.
Starting from $\ket{+}^{\otimes|\Lambda|}$, the evolution
$U(t)\coloneqq e^{-\mathrm{i}tQ}$ applies a phase to the $\ket{11}$ component of
each pair \cite[Eqs.~(1)--(2)]{DHHBL2005}. Each distinct pair contributes
one term of norm $|J_{xy}|$, so \eqref{eq:generator} holds with
$g(t)\coloneqq J$ in every volume.}

{The open spin-one AKLT chain also provides an example.
\cite{BN2014} constructs a uniformly gapped path from a
nearest-neighbour model with a product ground state to the AKLT chain. The unitary that transports the ground space
along this path carries the product state to a particular pure AKLT
ground state on each finite interval. Its generator decays faster than
any power, so this choice of reference state satisfies
\eqref{eq:generator} for every fixed $\alpha$ with a one-dimensional
auxiliary space \cite[Prop.~2.4 and Thm.~4.8]{BMNS2012}.}

The proof uses invertibility only to construct local state replacements
with controlled locality and energy cost. The toric-code example in
\cite[Sec.~1.1.2]{BDRDF2022} shows that strong perturbations can force
a compensating charge arbitrarily far away. This motivates structural
restrictions, but does not establish that quantitative invertibility
is necessary.

\subsubsection{Statement and consequences.}

\begin{figure}[!htbp]
\centering
\begin{tikzpicture}[paperfigure,
  reference link/.style={draw=black!70,line width=.9pt},
  anchored link/.style={draw=DistantError,densely dashed,line width=1pt},
  weak link/.style={draw=WeakError,line width=1.3pt}]
 \begin{scope}[x=.54cm,y=.49cm]
  \node[font=\small\bfseries] at (4,6.93) {Observation ball $A=B_\ell(x_0)$};
  \node[text=DistantError,font=\small\bfseries] at (14,6.93) {Anchor $X$};
  \filldraw[fill=WeakError!5,draw=black!32] (-.48,-.44) rectangle (16.48,6.44);
  \filldraw[fill=black!6,draw=black!75,line width=.8pt]
    (4,5.18)--(6.18,3)--(4,.82)--(1.82,3)--cycle;
  \filldraw[fill=DistantError!15,draw=DistantError,line width=.8pt]
    (12.65,1.65) rectangle (15.35,4.35);
  \foreach \x in {0,...,16}{
    \foreach \y in {0,...,6}{\fill[black!35] (\x,\y) circle[radius=.85pt];}
  }
  \node[anchor=north west,fill=WeakError!5,inner sep=2pt] at (-.42,6.40) {$\Lambda$};
  \foreach \x in {4,13}{\draw[black!45,densely dotted] (\x,3)--(\x,-1.13);}
  \draw[DistantError,<->] (4,-1.08)--(13,-1.08)
    node[midway,fill=white,inner xsep=4pt,text=DistantError] {$R=\dist_1(x_0,X)$};
  \draw[black!70,->] (4,3)--(4,5)
    node[pos=.55,right,inner sep=1.7pt] {$\ell$};
  \fill (4,3) circle[radius=2pt];
  \node[below right,inner sep=1pt] at (4,3) {$x_0$};
  \draw[reference link] (0,4) to[bend left=18] (2,5);
  \draw[reference link] (7,1) to[bend left=15] (11,2);
  \foreach \x/\y in {0/4,2/5,7/1,11/2}{\fill[black!70] (\x,\y) circle[radius=1.5pt];}
  \draw[anchored link] (5,3) .. controls (7,6.25) and (11,6.25) .. (13,3);
  \foreach \x in {5,13}{\fill[DistantError] (\x,3) circle[radius=2.15pt];}
  \draw[weak link] (3,2)--(3,3) (8,6)--(9,6) (14,2)--(15,2);
  \foreach \x/\y in {3/2,3/3,8/6,9/6,14/2,15/2}{
    \filldraw[fill=white,draw=WeakError,line width=.85pt] (\x,\y) circle[radius=1.7pt];
  }
 \end{scope}
 \node[anchor=west] at (9.25,3.40)
   {$K=H+\textcolor{DistantError}{V}+\textcolor{WeakError}{\varepsilon W}$};
 \draw[reference link] (9.35,2.71)--(9.97,2.71);
 \foreach \x in {9.35,9.97}{\fill[black!70] (\x,2.71) circle[radius=1.5pt];}
 \node[anchor=west] at (10.15,2.71) {Reference term $h_S$};
 \node[anchor=west,font=\footnotesize] at (10.15,2.32) {$S$ may lie anywhere in $\Lambda$};
 \draw[anchored link] (9.35,1.66)--(9.97,1.66);
 \foreach \x in {9.35,9.97}{\fill[DistantError] (\x,1.66) circle[radius=2.15pt];}
 \node[anchor=west,text=DistantError] at (10.15,1.66) {Anchored term $v_S$};
 \node[anchor=west,font=\footnotesize] at (10.15,1.27) {$S$ must intersect $X$};
 \draw[weak link] (9.35,.61)--(9.97,.61);
 \foreach \x in {9.35,9.97}{
   \filldraw[fill=white,draw=WeakError,line width=.85pt] (\x,.61) circle[radius=1.7pt];}
 \node[anchor=west,text=WeakError] at (10.15,.61) {Weak term $\varepsilon w_S$};
 \node[anchor=west,font=\footnotesize] at (10.15,.22) {$S$ may meet $A$, $X$, or both};
 \draw[black!18] (-.25,-.98)--(14.95,-.98);
 \node[anchor=west] at (-.25,-1.39)
   {On the ball $A$\quad $\|\sigma_A-\mu_A\|_1$};
 \node[anchor=east,text=StateError] at (14.95,-1.39)
   {On the full lattice $\Lambda$\quad $\Tr[K\sigma]-E_0(K)\le\Eex$};
\end{tikzpicture}
\caption{Geometry of Theorem~\ref{thm:main} in two dimensions.
Each link joins the two sites on which an example interaction term acts.
The orange term reaches into the observation ball from $X$. The distance
in \eqref{eq:main} is measured from $x_0$ to the nearest site in $X$.}
\label{fig:theorem-I-geometry}
\end{figure}
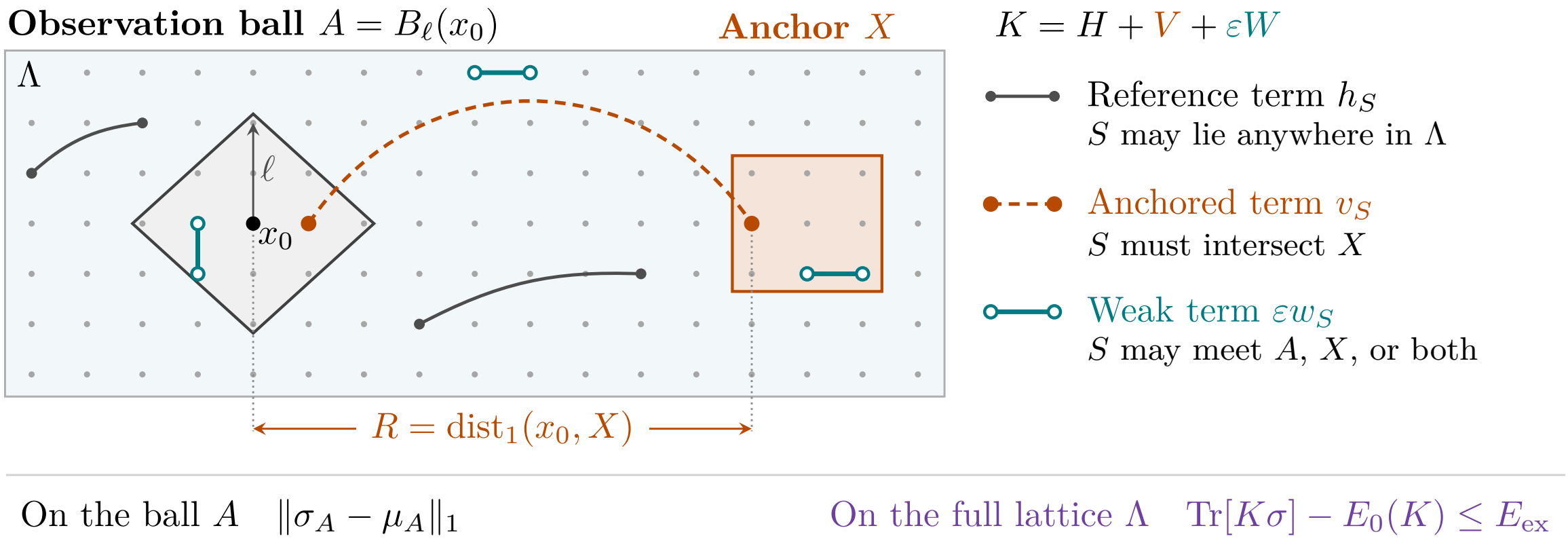

Theorem~\ref{thm:main} bounds how well measurements in a fixed ball can
distinguish a low-energy state $\sigma$ of the perturbed Hamiltonian
from the reference ground state $\mu$.
In the bound below, the contribution from $V$ decreases as the distance
from the centre of the ball to its anchor $X$ grows, even when a term
of $V$ reaches into the ball (Fig.~\ref{fig:theorem-I-geometry}).
The other two terms account for
the local strength $\varepsilon J_0(W)$ of the weak errors and the excess
energy $\Eex$ allowed for $\sigma$.

The decay threshold in Theorem~\ref{thm:main} depends on the dimension
$D$ and on how the two estimates in Assumption~\ref{ass:local} scale
with the radius of a ball. The exponent $d_g$ describes this dependence
for the local energy bound \eqref{eq:coercivity}, and $d_o$ for the
effect of the boundary on the interior \eqref{eq:obc}. We write
$\vartheta$ for the amount by which $\alpha$ exceeds this threshold
and $B$ for the combination that enters the weak-error term,
\begin{equation}\label{eq:main-exponents}
 \vartheta\coloneqq\alpha-D(D+d_g)-\max\{D,d_o\},\qquad
 B\coloneqq(D+1)(D+d_g).
\end{equation}

\begingroup
\renewcommand{\thetheorem}{I}
\begin{theorem}[Local ground-state stability]\label{thm:main}
\label{thm:main-general}
Let $\mu$ be the pure ground-state density matrix of Assumption~\ref{ass:reference},
which minimizes every interaction term of the unperturbed Hamiltonian $H$.
Suppose that $H$ and $\mu$ also satisfy Assumptions~\ref{ass:local}
and~\ref{ass:inverse}, with $\vartheta>0$
in \eqref{eq:main-exponents}. Consider the perturbed Hamiltonian
$K=H+V+\varepsilon W$ of \eqref{eq:perturbed}. Assume that $V$ is anchored
on $X$ and has decay exponent $\alpha$, with local strength $J_0(V)$
and decay constant $g_V$ bounded uniformly in $\Lambda$.

Fix an observation ball $A\coloneqq B_\ell(x_0)$, with $x_0\in\Lambda$ and
$\ell\ge0$, and write $R\coloneqq\dist_1(x_0,X)$. If $0\le\varepsilon J_0(W),\Eex\le1$,
then for every state $\sigma$ with $\Tr[K\sigma]\le E_0(K)+\Eex$,
the reduced states $\sigma_A$ and $\mu_A$ on $A$ satisfy
\begin{equation}\label{eq:main}
 \|\sigma_A-\mu_A\|_1
 \le C_{\ell,\chi}\left((1+R)^{-\chi}
      +\bigl(\varepsilon J_0(W)\bigr)^{\vartheta/(2(B+\vartheta))}
      +\Eex^{\vartheta/(2(\vartheta+d_g))}\right)
\end{equation}
for every $0<\chi<\vartheta/(2(D+d_g+1))$.
The constant $C_{\ell,\chi}$ depends only on $\ell,\chi,D,\alpha,d_g,d_o$,
the reference and preparation bounds, and the bounds on $J_0(V)$ and $g_V$.
If $V=0$, the distance term drops out and the constant can be chosen
independently of $\chi$ and the bounds on $V$.
\end{theorem}
\endgroup

For any nonempty observation region $A$, the bound in \eqref{eq:main}
holds with $R\coloneqq\dist_1(A,X)$ and prefactor $C_{\diam(A),\chi}$.
Indeed, for any $x_0\in A$, we can apply Theorem~\ref{thm:main} on the ball
$B_{\diam(A)}(x_0)$ containing $A$ and then take the partial trace down to $A$.

\begin{remark}[Decay threshold]\label{rem:decay-threshold}
The condition $\vartheta>0$ enters when we choose the comparison radius
$r$ in the proof. The error term $(1+r)^{-\vartheta/2}$ in
\eqref{eq:balance} tends to zero as $r$ grows precisely when $\vartheta>0$.
If the prefactors in Assumption~\ref{ass:local} are independent of $r$
($d_g=d_o=0$), the condition becomes $\alpha>D(D+1)$ and the bound has
the powers stated in \eqref{eq:intro}. In one dimension this requires
$\alpha>2$, so inverse-cube decay suffices. In two dimensions it requires
$\alpha>6$. Whether this threshold is optimal under the general
hypotheses of Theorem~\ref{thm:main} remains open. For the product and
circuit models of Theorem~\ref{thm:product-circuit}, $\alpha>2D$ already
suffices for strictly supported distant perturbations.
\end{remark}

Section~\ref{core:section} proves the theorem by comparing the energy
of $\sigma$ with that of a locally modified trial state.
Section~\ref{sec:polynomial} derives the stated decay powers.
No gap, uniqueness or frustration freeness is assumed for $K$.

For anchored perturbations, \emph{arbitrarily strong} allows
$J_0(V)$ and $g_V$ to be large, but the stability constant depends
on these bounds and may grow with them. For product ground states and
their finite-depth circuit images, Theorem~\ref{thm:product-circuit}
gives a bound independent of both $\|V_X\|$ and $|X|$ whenever the
perturbation $V_X$ is confined to a distant region $X$
(see Ex.~\ref{rem:impurity-uniformity}).

For the general reference Hamiltonians of Theorem~\ref{thm:main}, we
can also allow any perturbation confined to $X$ if we keep its norm
and the number of sites in $X$ explicit in the bound.

\begin{corollary}[A perturbation confined to a distant region]
\label{cor:strict}
Let $H$, its pure reference ground state $\mu$, and the weak error
$\varepsilon W$ be as in Theorem~\ref{thm:main}, with $\vartheta>0$ in
\eqref{eq:main-exponents}. Consider $K\coloneqq H+V_X+\varepsilon W$, where
$V_X\in\mathcal A_X$ is any self-adjoint operator supported in a
nonempty region $X\subseteq\Lambda$.

Fix a nonempty observation region $A\subseteq\Lambda$ and write
$R\coloneqq\dist_1(A,X)$. If $0\le\varepsilon J_0(W),\Eex\le1$, then every state
$\sigma$ with $\Tr[K\sigma]\le E_0(K)+\Eex$ satisfies
\begin{equation}\label{eq:strict}
\begin{aligned}[b]
 \|\sigma_A-\mu_A\|_1
 \le C_{\diam(A),p}\bigl(&(1+R)^{-p\vartheta/2}
       +\sqrt{\|V_X\|\,|X|}(1+R)^{-(\alpha-D-pd_g)/2}\\
       &+\bigl(\varepsilon J_0(W)\bigr)^{\vartheta/(2(B+\vartheta))}
       +\Eex^{\vartheta/(2(\vartheta+d_g))}\bigr)
\end{aligned}
\end{equation}
for every $0<p<1/(D+d_g+1)$. The constant $C_{\diam(A),p}$ depends only
on $\diam(A)$, $p$, $D,\alpha,d_g,d_o$, and the reference and preparation bounds.
\end{corollary}

The norm factor arises because the state replacement only approximately
preserves the expectation of $V_X$. For the product-state and circuit
classes, the replacement in Theorem~\ref{thm:product-circuit} preserves
this expectation exactly at sufficient separation, removing this contribution.
\subsection{Theorems II and III: Product ground states and local circuit transforms}\label{sec:product-regimes}

Can the stability bound be made independent of both the strength and the
support size of a distant perturbation $V_X$? The factor
$\sqrt{\|V_X\|\,|X|}$ in Corollary~\ref{cor:strict} comes from bounding
the change in the expectation of $V_X$ when constructing the trial state.
For a product reference state, such as the fully polarized ground state
of the ferromagnet in Section~\ref{ex:xxz}, we can reset the spins in a
region to their reference state while preserving the reduced state on
its complement. If the reset region is disjoint from $X$, the defect
therefore contributes exactly zero to the change in energy.

The same argument extends to entangled ground states when the reference
Hamiltonian is obtained from a product-state Hamiltonian by conjugation
with a finite-depth circuit $U$ of bounded-range gates.
This circuit preparation satisfies Assumption~\ref{ass:inverse} with
one-dimensional auxiliary spaces (see the proof of Prop.~\ref{prop:circuit-parents}).
The cluster chain
of Section~\ref{ex:cluster-section} is one such example. Undoing the
circuit sends $V_X$ to $U^*V_XU$, whose support lies within $a$ lattice
spacings of $X$, where $a$ depends only on the circuit depth and gate
range. Resetting spins farther than $a$ from $X$ therefore leaves the
expectation of $U^*V_XU$ unchanged.

Choose a unit vector $\ket{0_i}$ at each site of the finite spin system
$\Lambda$ and write $\Pi_S\coloneqq\bigotimes_{i\in S}\ketbra{0_i}{0_i}$ for
the product projector on $S$. Both results start from the Hamiltonian
\begin{equation}\label{eq:product-reference}
 H_0\coloneqq\Delta\sum_{i\in\Lambda}\bigl(I-\ketbra{0_i}{0_i}\bigr)+\sum_S k_S,
\end{equation}
where $\Delta>0$ and each $k_S\in\mathcal A_S$ is positive and satisfies
$k_S\Pi_S=0$. Every term annihilates the product state, and
$H_0\ge\Delta\sum_{i\in\Lambda}\bigl(I-\ketbra{0_i}{0_i}\bigr)\ge\Delta(I-\Pi_\Lambda)$.
Thus $\Pi_\Lambda$ is the unique ground state and the gap is at least
$\Delta$ at any strength of the interactions $k_S$.

Fix a nonempty observation region $A$ and a self-adjoint perturbation
$V_X$ supported on a nonempty region $X$ disjoint from $A$. The weak
error $\varepsilon W$ may act anywhere, with $\varepsilon\ge0$ and $W$
self-adjoint of finite local strength $J_0(W)$. Both results apply
without a gap assumption on the perturbed Hamiltonian $K$. When $V_X=0$, we take
$X\coloneqq\varnothing$ and omit the distance term. Either bound can be capped at $2$.

\begingroup
\renewcommand{\thetheorem}{II}
\begin{theorem}[Stability at arbitrary fixed coupling]\label{thm:product-circuit}\label{thm:product-stability}
Let $\Lambda\subset\mathbb Z^D$ have the lattice distance $\dist_1$.
Suppose that $H_0$ in \eqref{eq:product-reference} has decay exponent
$\alpha>2D$, and let $U$ be a finite-depth local circuit, possibly the
identity. The local strength $J_0(H_0)$, the decay constant $g_{H_0}$,
$\Delta^{-1}$, the circuit depth and the gate range are bounded
independently of the volume. Set
\[
 H\coloneqq UH_0U^*,\qquad \mu\coloneqq U\Pi_\Lambda U^*,\qquad K\coloneqq H+V_X+\varepsilon W.
\]
Write $R\coloneqq\dist_1(A,X)$ and assume $0\le\varepsilon J_0(W),\Eex\le1$.
For each $0<\chi<(\alpha-2D)/2$, every state $\sigma$ of excess energy
at most $\Eex$ for $K$ satisfies
\begin{equation}\label{ex:circuit-size}
 \|\sigma_A-\mu_A\|_1
 \le C_\chi\sqrt{|A|}\left((1+R)^{-\chi}
       +\bigl(\varepsilon J_0(W)\bigr)^{(\alpha-2D)/(2(\alpha-D))}\right)
       +2\sqrt{\Eex/\Delta}.
\end{equation}
The constant $C_\chi$ depends only on $D,\alpha,\chi$ and the uniform
bounds above. The interactions $k_S$ may be large compared with
$\Delta$, and the bound is independent of both $\|V_X\|$ and $|X|$.
\end{theorem}
\endgroup

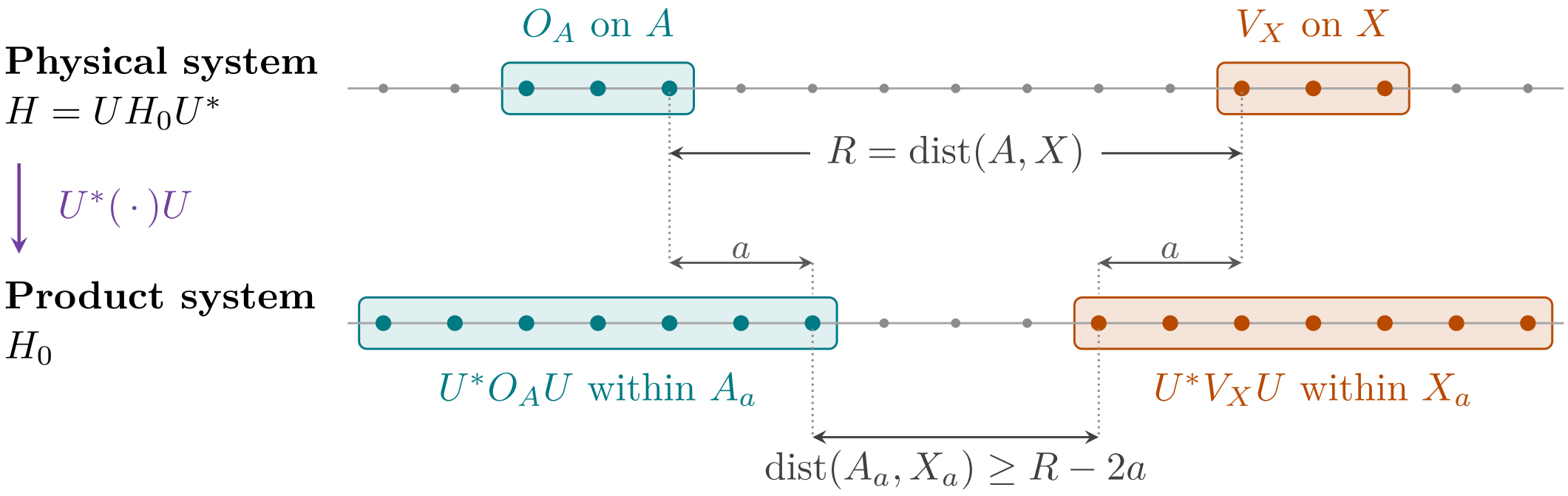
\begin{figure}[!htbp]
\centering
\begin{tikzpicture}[paperfigure,
  observation/.style={draw=WeakError,fill=WeakError!12,rounded corners=2pt},
  impurity/.style={draw=DistantError,fill=DistantError!15,rounded corners=2pt}]
 \node[anchor=west,font=\small\bfseries] at (0,2.92) {Physical system};
 \node[anchor=west] at (0,2.48) {$H=UH_0U^*$};
 \draw[StateError,->,line width=.85pt] (.27,2.03)--(.27,1.22);
 \node[anchor=west,text=StateError] at (.48,1.63) {$U^*(\,\cdot\,)U$};
 \node[anchor=west,font=\small\bfseries] at (0,.82) {Product system};
 \node[anchor=west] at (0,.38) {$H_0$};
 \begin{scope}[shift={(3.53,0)},x=.64cm]
  \filldraw[observation] (1.66,2.47) rectangle (4.34,2.93);
  \filldraw[impurity] (11.66,2.47) rectangle (14.34,2.93);
  \filldraw[observation] (-.34,.37) rectangle (6.34,.83);
  \filldraw[impurity] (9.66,.37) rectangle (16.34,.83);
  \foreach \y in {2.70,.60}{
    \draw[black!35] (-.5,\y)--(16.5,\y);
    \foreach \i in {0,...,16}{\fill[black!45] (\i,\y) circle[radius=1.2pt];}
  }
  \foreach \i in {2,...,4}{\fill[WeakError] (\i,2.70) circle[radius=2pt];}
  \foreach \i in {12,...,14}{\fill[DistantError] (\i,2.70) circle[radius=2pt];}
  \foreach \i in {0,...,6}{\fill[WeakError] (\i,.60) circle[radius=2pt];}
  \foreach \i in {10,...,16}{\fill[DistantError] (\i,.60) circle[radius=2pt];}
  \node[text=WeakError] at (3,3.26) {$O_A$ on $A$};
  \node[text=DistantError] at (13,3.26) {$V_X$ on $X$};
  \foreach \i in {4,12}{\draw[black!45,densely dotted] (\i,2.67)--(\i,1.14);}
  \draw[<->,black!75] (4,2.12)--(12,2.12)
    node[midway,fill=white,inner xsep=4pt] {$R=\dist(A,X)$};
  \foreach \i in {6,10}{\draw[black!45,densely dotted] (\i,1.14)--(\i,.86);}
  \foreach \i/\j in {4/6,10/12}{
    \draw[<->,black!65] (\i,1.14)--(\j,1.14)
      node[midway,above,inner sep=1pt,font=\footnotesize] {$a$};
  }
  \node[anchor=north,text=WeakError] at (3,.29) {$U^*O_AU$ within $A_a$};
  \node[anchor=north,text=DistantError] at (13,.29) {$U^*V_XU$ within $X_a$};
  \foreach \i in {6,10}{\draw[black!45,densely dotted] (\i,.55)--(\i,-.42);}
  \draw[<->,black!75] (6,-.42)--(10,-.42)
    node[midway,below,inner ysep=3pt] {$\dist(A_a,X_a)\ge R-2a$};
 \end{scope}
\end{tikzpicture}
\caption{Pulling a measurement and a perturbation back through a circuit
of causal radius $a$ enlarges their possible supports to $A_a$ and $X_a$.
The rows show the same sites. When the enlarged regions are disjoint, a
reset on $A_a$ in the product system preserves the expectation of the
transformed perturbation.}
\label{fig:product-circuit-geometry}
\end{figure}

Assumption~\ref{ass:inverse} specifies how to prepare the ground state
and allows auxiliary spins. In Theorem~\ref{thm:product-circuit} the
circuit acts on the physical spins alone and conjugates the full
reference Hamiltonian. We can therefore undo $U$ and apply the
product-state reset to $H_0$. With the same bound $a$, conjugation by
$U$ or $U^*$ takes any observable supported on $S$ to one supported
in $S_a$. Thus a measurement on $A$ pulls back to an
observable supported in $A_a$, and $V_X$ to a perturbation supported in $X_a$
(Fig.~\ref{fig:product-circuit-geometry}).

A stronger estimate is available when the total coupling of each spin
to the others is smaller than its on-site excitation energy $\Delta$.
To measure this coupling, define the matrix $\mathbf{C}=(C_{ij})_{i,j\in\Lambda}$
by $C_{ii}\coloneqq 0$ and
$C_{ij}\coloneqq\sum_{S\supseteq\{i,j\}}\|k_S\|$ for $i\ne j$. Each $k_S$
contributes $(|S|-1)\|k_S\|$ to the row sum at $i\in S$. An on-site
term contributes zero, so the weak-coupling estimate allows positive
on-site terms of arbitrary norm.

\Needspace{11\baselineskip}
\begingroup
\renewcommand{\thetheorem}{III}
\begin{theorem}[Stability at weak background coupling]\label{thm:weak-parent}
Let $\Lambda$ be any finite metric space with distance $\dist$, and take
$K\coloneqq H_0+V_X+\varepsilon W$ with $H_0$ as in \eqref{eq:product-reference}.
Assume that, for some $\alpha>0$, $g\ge0$ and $0\le\kappa<1$ uniform in
the volume,
\begin{equation}\label{eq:weak-parent-inputs}
 \sup_i\sum_j C_{ij}\le\kappa\Delta,\qquad
 C_{ij}\le g(1+\dist(i,j))^{-\alpha}\quad(i\ne j).
\end{equation}
Let $R\coloneqq\dist(A,X)$. For all $\varepsilon,\Eex\ge0$, every state $\sigma$
of excess energy at most $\Eex$ for $K$ satisfies
\begin{equation}\label{eq:weak-parent-fixed}
 \|\sigma_A-\Pi_A\|_1
 \le C\sqrt{|A|}\left(|X|(1+R)^{-\alpha}
                         +\frac{\varepsilon J_0(W)}{\Delta}
                         +\sqrt{\frac{\Eex}{\Delta}}\right),
\end{equation}
where $C$ depends only on $\alpha$, $g/\Delta$ and $\kappa$.
Over this class, the distance exponent $\alpha$ is optimal even for
$|X|=1$. The weak-error exponent $1$ and the excess-energy exponent
$1/2$ are each optimal as well.
\end{theorem}
\endgroup

Under weak coupling the response to $\varepsilon W$ is linear in its local
strength, and for fixed $|X|$ the distance term decays with the full
interaction exponent $\alpha$. On a lattice with $\alpha>D$, one can
also bound that term by $C(1+R)^{-(\alpha-D)}$ uniformly in $|X|$
(Cor.~\ref{cor:weak-lattice}). Corollary~\ref{cor:weak-circuit} gives
the corresponding bounds for a circuit of fixed causal radius $a$
when $A_a$ and $X_a$ are disjoint and every ball of radius $a$ contains
a uniformly bounded number of sites. The optimal distance
and weak-error powers at arbitrary coupling remain open.

\subsection{Informal comparison and proof strategy}

In all three theorems the weak error $\varepsilon W$ may act inside the
observation region $A$. What changes is how the reference Hamiltonian
controls the effect of the distant perturbation $V$.
The weak-coupling condition in Theorem~\ref{thm:weak-parent} concerns
the reference interactions $k_S$. The perturbation $V_X$ can have
arbitrary strength in both Theorems~\ref{thm:product-circuit}
and~\ref{thm:weak-parent}.

\begin{table}[!htbp]
\centering
\small
\setlength{\tabcolsep}{6pt}
\setlength{\arrayrulewidth}{.55pt}
\renewcommand{\arraystretch}{1.28}
\arrayrulecolor{WeakError!40}
\hypersetup{linkcolor=WeakError}
\setlist[itemize,1]{nosep,leftmargin=1em,labelsep=.4em,
  label=\textcolor{black!65}{\textbullet},itemsep=1.5pt}
\begin{tabularx}{\linewidth}{|>{\columncolor{WeakError!9}\raggedright\arraybackslash}p{.145\linewidth}
  |>{\begin{minipage}[t]{\linewidth}\raggedright\arraybackslash}p{.393\linewidth}<{\end{minipage}}|>{\raggedright\arraybackslash}X|}
\hline
\rowcolor{WeakError}
\textcolor{white}{\bfseries Result} & \textcolor{white}{\bfseries Conditions}
  & \textcolor{white}{\bfseries Main strength} \\ \hline
\textbf{Theorem~\ref{thm:main-general}}
& \begin{itemize}
    \item Pure frustration-free reference state, local energy and boundary control,
          and quantitative invertibility (Assump.~\ref{ass:reference}--\ref{ass:inverse}).
    \item Lattice decay with $\vartheta>0$ in \eqref{eq:main-exponents}.
    \item[\textcolor{DistantError}{\textbullet}]
          \textcolor{DistantError}{$V$ anchored on $X$}, with uniform bounds on $J_0(V)$ and $g_V$.
  \end{itemize}
& Allows \textcolor{DistantError}{perturbations whose tails reach $A$ from $X$}. The reference
  state can be entangled and prepared by a unitary evolution with
  power-law locality bounds. \\ \hline
\rowcolor{WeakError!5}
\cellcolor{WeakError!9}\textbf{Theorem~\ref{thm:product-circuit}}
& \begin{itemize}
    \item Product Hamiltonian \eqref{eq:product-reference} with on-site gap
          $\Delta$, or its finite-depth local circuit image.
    \item Lattice decay with $\alpha>2D$.
    \item[\textcolor{DistantError}{\textbullet}] \textcolor{DistantError}{$V_X$ supported on $X$}.
  \end{itemize}
& The bound is independent of both \textcolor{DistantError}{$\|V_X\|$ and $|X|$} at arbitrary fixed
  background coupling. The \textcolor{StateError}{excess-energy term $2\sqrt{\Eex/\Delta}$} is
  also independent of $|A|$. \\ \hline
\textbf{Theorem~\ref{thm:weak-parent}}\par
Lattice bound (Cor.~\ref{cor:weak-lattice})\par
Circuit images (Cor.~\ref{cor:weak-circuit})
& \begin{itemize}
    \item Product Hamiltonian \eqref{eq:product-reference} on any finite metric space.
    \item Pair couplings decay with $\alpha>0$ and have row sums at most
          $\kappa\Delta$ for $\kappa<1$.
    \item[\textcolor{DistantError}{\textbullet}] \textcolor{DistantError}{$V_X$ supported on $X$}.
  \end{itemize}
& The \textcolor{WeakError}{weak error enters linearly}. The \textcolor{DistantError}{distance exponent} is $\alpha$ for
  fixed $|X|$, and $\alpha-D$ uniformly in $|X|$ on a lattice with
  $\alpha>D$. These powers are sharp, and $\|V_X\|$ is not in the bound.
  \\ \hline
\end{tabularx}
\caption{Conditions and main strengths of the three local stability theorems.}
\label{tab:comparison}
\end{table}

\Needspace{9\baselineskip}
\paragraph{Proof strategy.}
For Theorem~\ref{thm:main-general}, we compare $\sigma$ with a trial
state that agrees approximately with $\mu$ well inside a region around
$A$ and with $\sigma$ far outside it. Replacing $\sigma$ can lower
its total energy by at most $\Eex$. Thus the reference energy removed from
the interior is bounded by the cost at the boundary, the change in
perturbation energy and $\Eex$. We repeat the comparison on larger
regions, stopping before we reach $X$. Assumption~\ref{ass:local} converts
the resulting local energy bound into a trace-norm estimate on $A$. The same argument
gives Corollary~\ref{cor:strict} for a perturbation confined to $X$
(Secs.~\ref{core:section} and~\ref{sec:polynomial}).

For Theorem~\ref{thm:product-circuit}, resetting the spins in a region to
their product ground state preserves the entire exterior marginal.
As long as the reset region misses $X$, the expectation of $V_X$
is unchanged, whatever its norm or support size. For short interactions
crossing the boundary, the on-site gap bounds the cost by the energy in
a boundary layer with a radius-independent coefficient. The power-law
decay controls longer crossings. Undoing the circuit reduces the entangled case to
this product-state comparison on enlarged supports
(Fig.~\ref{fig:product-circuit-geometry} and Sec.~\ref{ex:circuit-criterion}).

The proof of Theorem~\ref{thm:weak-parent} follows the excitation
amplitude $a_i$ at each site $i$, the square root of the probability that the spin
lies outside its reference state. A one-site energy comparison relates
this amplitude to those at sites coupled to it. The row-sum bound makes
the sum over interaction paths converge. A path of $n$ steps joining
sites at distance $R$ has a step of length at least $R/n$, which gives
the decay exponent $\alpha$. The weak error enters the amplitude bound
linearly. Finally, $\|\sigma_A-\Pi_A\|_1\le 2(\sum_{i\in A}a_i^2)^{1/2}$
turns the site estimates into the bound on $A$ (Sec.~\ref{sec:weak-parent}).
\FloatBarrier

\addtocontents{toc}{\protect\setcounter{tocdepth}{1}}
\section{Proof by variational comparison \texorpdfstring{(Thms.~\ref{thm:main} and~\ref{thm:product-circuit})}{(Thms. I and II)}}\label{core:section}

\begin{figure}[!htbp]
\begin{minipage}[t]{0.35\textwidth}
 the errors, proves Theorem~\ref{thm:main}
(Sec.~\ref{sec:polynomial}). For product ground states, the replacement
leaves the distant perturbation's energy unchanged and bounds the
boundary cost with a coefficient independent of $r$.
These improvements prove Theorem~\ref{thm:product-circuit}, first for
product states and then for their local circuit transforms
(Sec.~\ref{ex:circuit-criterion}). With this strategy in place,
we now turn to the detailed proof.
\end{minipage}\hfill
\begin{minipage}[t]{0.6\textwidth}
\vspace{0pt}
\centering
\resizebox{\linewidth}{!}{%
\begin{tikzpicture}[paperfigure]
 \fill[black!9,even odd rule]
  (3.4,.45)--(5.85,2.9)--(3.4,5.35)--(.95,2.9)--cycle
  (3.4,.85)--(5.45,2.9)--(3.4,4.95)--(1.35,2.9)--cycle;
 \fill[black!9,even odd rule]
  (3.4,1.45)--(4.85,2.9)--(3.4,4.35)--(1.95,2.9)--cycle
  (3.4,1.85)--(4.45,2.9)--(3.4,3.95)--(2.35,2.9)--cycle;
 \draw[black!70] (3.4,.15)--(6.15,2.9)--(3.4,5.65)--(.65,2.9)--cycle;
 \draw[black!70] (3.4,1.15)--(5.15,2.9)--(3.4,4.65)--(1.65,2.9)--cycle;
 \draw[black!75] (3.4,2.15)--(4.15,2.9)--(3.4,3.65)--(2.65,2.9)--cycle;
 \draw[black!70,densely dashed] (3.4,.65)--(5.65,2.9)--(3.4,5.15)--(1.15,2.9)--cycle;
 \draw[black!70,densely dashed] (3.4,1.65)--(4.65,2.9)--(3.4,4.15)--(2.15,2.9)--cycle;
 \draw[black!75] (3.4,2.55)--(3.75,2.9)--(3.4,3.25)--(3.05,2.9)--cycle;
 \fill[black!65] (3.4,2.9) circle (1.5pt);
 \node at (3.4,3.45) {$A$};
 \node at (3.4,2.35) {$x_0$};
 \foreach \x/\y/\name in {3.5/5.55/{\Omega_2\, (E_2)},3.55/5/Z_1,4.1/4.45/F_1,4.15/3.9/{\Omega_1\, (E_1)},4.2/3.35/Z_0,4.55/2.8/F_0,3.5/2.25/{\Omega_0\, (E_0)}}{
  \draw[black!50] (\x,\y)--(7,\y);
  \node[anchor=west] at (7.05,\y) {$\name$};
 }
 \fill[black!55] (4.1,4.45) circle (1pt);
 \fill[black!55] (4.55,2.8) circle (1pt);
 \draw[black!70] (8.7,5.5)--(9.4,5.5);
 \node[anchor=west,font=\footnotesize] at (9.55,5.5) {energy regions};
 \draw[black!70,densely dashed] (8.7,5.05)--(9.4,5.05);
 \node[anchor=west,font=\footnotesize] at (9.55,5.05) {replacement regions};
 \fill[black!9] (8.7,4.45) rectangle (9.4,4.75);
 \node[anchor=west,font=\footnotesize] at (9.55,4.6) {layer energy $E(F_i,\sigma)$};
 \filldraw[draw=DistantError,fill=DistantError!15]
  (8.7,1.9) rectangle (11.9,3.8);
  \foreach \x in {9.1,9.9,10.7,11.5}{
  \foreach \y in {2.25,2.85,3.45}{\fill[black!45] (\x,\y) circle (1.1pt);}
 }
 \node[DistantError,fill=DistantError!15,inner sep=2pt] at (10.3,2.75) {$X$};
 \draw[black!40,densely dotted] (3.4,.15)--(3.4,-.2);
 \draw[black!40,densely dotted] (10.3,1.9)--(10.3,-.2);
 \node[DistantError,fill=white,anchor=north] at (10.3,1.75) {perturbation region};
 \draw[DistantError,<->] (3.4,-.1)--(10.3,-.1);
 \node[DistantError,fill=white,inner xsep=4pt] at (8.2,-.1)
  {$R=\dist_1(x_0,X)$};
\end{tikzpicture}%
}
\caption{Schematic of the nested regions $\Omega_i$ (solid outlines) with
energies $E_i$. Each shaded layer $F_i$ straddles the dashed boundary of
the replacement region $Z_i$.}
\label{fig:geometry}
\end{minipage}
\end{figure}
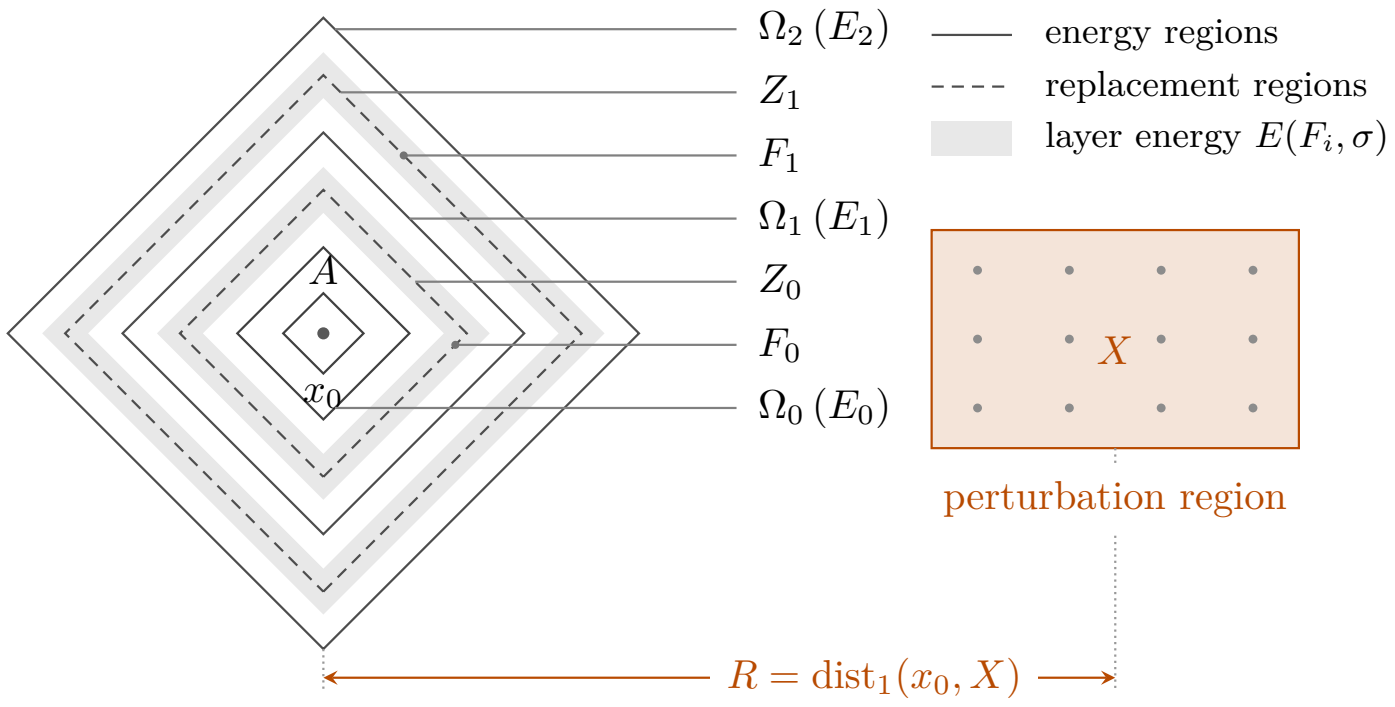

We first outline the proof strategy, following the variational approach
in \cite[Secs.~3.1--3.3]{BDRDF2022}. Write
$E(\Omega,\rho)\coloneqq\Tr[H_\Omega\rho]$ for the local reference energy.
Let $\Omega_0$ be a neighbourhood obtained by enlarging the observation
region $A$ by a distance of order $r$.
Lemma~\ref{lem:energy-response} converts local energy and boundary control into
\begin{equation*}
 \|\sigma_A-\mu_A\|_1
 \le 2\sqrt{G_o(r)E(\Omega_0,\sigma)}+\omega_o(r).
\end{equation*}
Here $G_o(r)$ is the local energy coefficient and $\omega_o(r)$ is the
interior-agreement error, as specified in that lemma.
The bound therefore reduces the problem to estimating the local reference
energy $E(\Omega_0,\sigma)$, which is then iteratively upper bounded through a sequence of enlarged regions $\Omega_i$.
To upper bound the energy $E_i\coloneqq E(\Omega_i,\sigma)$, we choose a larger replacement region $Z_i$ and a boundary layer $F_i$ of width
of order $r$ around its boundary (Fig.~\ref{fig:geometry}).
We call $Z$ the replacement region.
Next, the stitching map (Sec.~\ref{sec:stitching-construction}) constructs a
trial state $\Sigma_{Z_i}\sigma$ whose reduced states are close to
those of $\mu$ well inside $Z_i$ and to those of $\sigma$ far outside
$Z_i$. Its locality estimates control these errors in terms of the
distance from the boundary.

Choose the next region $\Omega_{i+1}$ to contain $Z_i$ and its boundary layer,
so that $\Omega_i\subseteq Z_i\subseteq\Omega_{i+1}$ and
$F_i\subset\Omega_{i+1}\setminus\Omega_i$.
Since $\sigma$ has energy at most $\Eex$ above the ground-state
energy of $K$, replacing it cannot lower its energy by more than $\Eex$.
Proposition~\ref{core:comparison} shows that the replacement removes
the interior energy $E_i$, up to a boundary contribution
$A(r)E(F_i,\sigma)$, with $A(r)\ge1$, and an error $\eta_i$ from
locality tails and perturbations. Positivity of the reference
interactions gives $E(F_i,\sigma)\le E_{i+1}-E_i$, hence
\begin{equation*}
 E_i\le A(r)(E_{i+1}-E_i)+\eta_i+\Eex.
\end{equation*}
Repeat this comparison on the enlarged regions, keeping $\sigma$ and
$r$ fixed and constructing each trial state from the same $\sigma$.
With $\theta\coloneqq A(r)/(1+A(r))<1$, iteration over $N$ cuts yields
\begin{equation*}
 E_0\le\theta^N E_N
       +(1-\theta)\sum_{i=0}^{N-1}\theta^i\eta_i+\Eex.
\end{equation*}
We stop before reaching $X$, or continue after filling the volume
if $V=0$. Iteration reduces the contribution of the outermost energy
and controls the accumulated errors (Sec.~\ref{sec:iteration}).
Substituting this bound for $E_0$ into the local-state estimate above, and choosing $r$ to balance\linebreak\vspace*{-4ex}

\Needspace{8\baselineskip}
\subsection{Methods: Local energy and state replacement}\label{sec:comparison-tools}

We first relate the local state error to local energy, then construct the mentioned
trial states via the stitching map with controlled effects on either side of a cut.

\subsubsection{From local energy to local state estimates}\label{sec:energy-response}

The following projection estimate gives the first bound in the proof sketch above.

\begin{lemma}[Projection weight and local states]\label{lem:energy-response}
Let $A\subset\Omega\subset\Lambda$, let $P$ be a projection on
$\mathcal H_\Omega$, and let $\omega\ge0$. Suppose
$\|\tau_A-\mu_A\|_1\le\omega$ for every density matrix $\tau$
on $\Omega$ with $P\tau P=\tau$. Then every state $\rho$ on
$\Lambda$ satisfies
\begin{equation}\label{eq:projection-response}
 \|\rho_A-\mu_A\|_1
 \le\min\{2,\,2\sqrt{\Tr[(I-P)\rho_\Omega]}+\omega\}.
\end{equation}
In particular, if $I-P\le G H_\Omega$ for $G\ge0$, then
\begin{equation}\label{core:good-response}
 \|\rho_A-\mu_A\|_1
 \le\min\{2,\,2\sqrt{G E(\Omega,\rho)}+\omega\}.
\end{equation}
If the regions and projection depend on an enlargement radius $r$,
write $G_o(r)\coloneqq G$ and $\omega_o(r)\coloneqq\omega$ for the corresponding
local energy coefficient and interior-agreement error.
\end{lemma}
\begin{proof}
Put $p\coloneqq\Tr[(I-P)\rho_\Omega]$. For $p<1$, set
$\tau\coloneqq P\rho_\Omega P/(1-p)$, so that $P\tau P=\tau$.
Starting with the triangle inequality, we obtain
\begin{equation*}
 \begin{aligned}
 \|\rho_A-\mu_A\|_1\le \|\rho_A-\tau_A\|_1+\|\tau_A-\mu_A\|_1
 \le\|\rho_\Omega-\tau\|_1+\omega.
 \end{aligned}
\end{equation*}
The second inequality uses the contractivity
of the partial trace
\cite[Cor.~9.1.2 (DPI for trace distance)]{Wilde2017} and the assumed bound by $\omega$, respectively.
Since $\Tr[P\rho_\Omega]=1-p$, the normalized gentle measurement
lemma \cite[Lem.~9.4.1]{Wilde2017} gives
$\|\rho_\Omega-\tau\|_1\le2\sqrt p$.
Together with the universal bound $\|\rho_A-\mu_A\|_1\le2$, which
covers $p=1$, this proves \eqref{eq:projection-response}.
Finally, $I-P\le G H_\Omega$ implies
\begin{equation*}
 p=\Tr[(I-P)\rho_\Omega]
 \le G\Tr[H_\Omega\rho_\Omega]=G E(\Omega,\rho),
\end{equation*}
which gives \eqref{core:good-response}.
\end{proof}

\subsubsection{Locality of the preparation}\label{sec:channels}

Lieb--Robinson bounds control the propagation of information in quantum
many-body systems \cite{LR1972}, including those with power-law
interactions \cite{HK2006,NSY2019}.
We use the time-dependent bound of \cite[Thm.~3.3]{RWW2026}, whose
constants exclude on-site terms, and then localize by conditional
expectation to control the stitching map.

The preparation Hamiltonian $Q(t)$ is defined in
Assumption~\ref{ass:inverse}. It generates a unitary propagator,
describing evolution from time $s$ to time $t$
(see \cite[Sec.~VI.9(a)]{EN2000} for background on evolution families).
Since $Q(t)$ is norm integrable in finite volume, for
$0\le s\le t\le1$ the propagator $U_{t,s}$ is the unique absolutely continuous
solution of
\begin{equation*}
 \partial_t U_{t,s}=-iQ(t)U_{t,s},\qquad U_{s,s}=I,
\end{equation*}
where the differential equation holds almost everywhere
\cite[App.~A, Prop.~2 and Cor.~5]{BFGY2022}.
By differentiating $U(t)U(s)^*$, the operator family satisfies the same equation and initial
condition, hence $U_{t,s}=U(t)U(s)^*$ by uniqueness.
In particular, $U_{t,0}=U(t)$ and $U_{1,0}=U$.

To quantify the spatial spread of observables, we use the decay
function $F(n)\coloneqq(1+n)^{-\alpha}$ with $\alpha>D$ and set
$S_F\coloneqq\sup_{x\in\mathbb Z^D}\sum_{y\in\mathbb Z^D}F(\dist_1(x,y))$
and $c_F\coloneqq 2^{\alpha+1}S_F$.
For the trial-state construction, we also need to approximate evolved
observables by operators supported in a prescribed region. We obtain
these approximations using conditional expectations.
For $O\in\mathcal A_\Lambda$, the conditional expectation onto
$\mathcal A_B$, with $B\subset\Lambda$, has the Haar representation
\cite[Sec.~1]{NSW2013}
\begin{equation}\label{eq:haar-representation}
 \mathbb E_B(O)\coloneqq\frac{\Tr_{B^{\mathrm c}}[O]}{\dim\mathcal H_{B^{\mathrm c}}}\otimes I_{B^{\mathrm c}}
   =\int_{\mathcal U(\mathcal H_{B^{\mathrm c}})}V^*OV\,\mathrm dV.
\end{equation}
Here $\mathrm dV$ is normalized Haar measure on the unitary group of
$\mathcal H_{B^{\mathrm c}}$, and $V$ acts trivially on $B$.
On the enlarged system, the same definition applies with each
site space $\mathcal H_x$ replaced by
$\mathcal H_x\otimes\mathcal K_x$.

\begin{lemma}[Locality and local approximation of prepared observables]\label{lem:preparation-locality}
Suppose the generator satisfies \eqref{eq:generator} with $\alpha>D$.
For $0\le s\le t\le1$ and observables $O_A\in\mathcal A_A$,
$O_B\in\mathcal A_B$,
\begin{equation}\label{eq:LR}
 \|[U_{t,s}^*O_AU_{t,s},O_B]\|\le C\|O_A\|\|O_B\|
                  \sum_{x\in A,y\in B}F(\dist_1(x,y)).
\end{equation}
For $A\subset B\subset\Lambda$ and $U=U_{1,0}$,
\begin{equation}\label{eq:observable-approximation}
 \|U^*O_AU-\mathbb E_B(U^*O_AU)\|
 \le C\|O_A\|\sum_{x\in A,y\notin B}F(\dist_1(x,y)).
\end{equation}
Both estimates also hold with each propagator replaced by its adjoint.
The local approximant has norm at most $\|O_A\|$. For $B=A_r$ with
$r\ge0$, its error is at most $C\|O_A\||A|(1+r)^{D-\alpha}$.
The constants depend only on $D,\alpha,G$, independently of the
volume, on-site dimensions, and on-site strengths.
\end{lemma}
\begin{proof}
For disjoint $A,B$, the time-dependent Lieb--Robinson estimate
\cite[Thm.~3.3]{RWW2026} under Assumption~\ref{ass:inverse} reads
\begin{equation}\label{eq:preparation-lr-explicit}
 \|[U_{t,s}^*O_AU_{t,s},O_B]\|
 \le\frac{2\|O_A\|\|O_B\|}{c_F}
 \left(e^{2c_FS_F\int_s^t g(u)\,du}-1\right)
 \sum_{x\in A,y\in B}F(\dist_1(x,y)).
\end{equation}
Appendix~\ref{app:preparation-lr} proves \eqref{eq:preparation-lr-explicit}
under \eqref{eq:generator}, including for norm-integrable generators.
Bounding the time integral in \eqref{eq:preparation-lr-explicit}
by $G$ gives \eqref{eq:LR} for disjoint $A,B$. For overlapping
supports, use the trivial commutator bound and $F(0)=1$.
The reversed conjugation follows by exchanging $A,B$ in
\eqref{eq:LR} and using
\begin{equation*}
 \|[U_{t,s}O_AU_{t,s}^*,O_B]\|
 =\|[O_A,U_{t,s}^*O_BU_{t,s}]\|
 \smproofby{\eqref{eq:LR}}{\le} C\|O_A\|\|O_B\|\sum_{x\in A,y\in B}F(\dist_1(x,y)).
\end{equation*}
To prove \eqref{eq:observable-approximation}, set $T\coloneqq U^*O_AU$.
The Haar representation \eqref{eq:haar-representation} gives
\begin{equation*}
 \|T-\mathbb E_B(T)\|
 \smproofby{\eqref{eq:haar-representation}}{\le}\int_{\mathcal U(\mathcal H_{B^{\mathrm c}})}\|[T,V]\|\,\mathrm dV
 \smproofby{\eqref{eq:LR}}{\le} C\|O_A\|\sum_{x\in A,y\notin B}F(\dist_1(x,y)),
\end{equation*}
where \eqref{eq:LR} applies because $V$ is supported in $B^{\mathrm c}$ and
has norm one. The same argument applies to the reversed conjugation.
Finally, \eqref{eq:haar-representation} also gives
$\|\mathbb E_B(T)\|\le\|T\|=\|O_A\|$.
For the input states $\rho,\tau$ of Proposition~\ref{prop:repair},
this ensures that the local approximant contributes at most
$\|\rho_{A_r}-\tau_{A_r}\|_1$ in \eqref{eq:repair-continuity}, with
coefficient one.
For $B=A_r$, every
$y\notin B$ has distance greater than $r$ from each $x\in A$, so
the shell count \eqref{eq:lattice-counts} gives the stated error after summing
\begin{equation}\label{eq:F}
 \sum_{y:\,\dist_1(x,y)\ge r}F(\dist_1(x,y))
 \le C(1+r)^{D-\alpha}
\end{equation}
over $x\in A$.
The Lieb--Robinson bound and Haar averaging give the asserted
independence from volume, on-site dimensions, and on-site strengths.
\end{proof}

\subsubsection{Stitching a comparison state}\label{sec:stitching-construction}

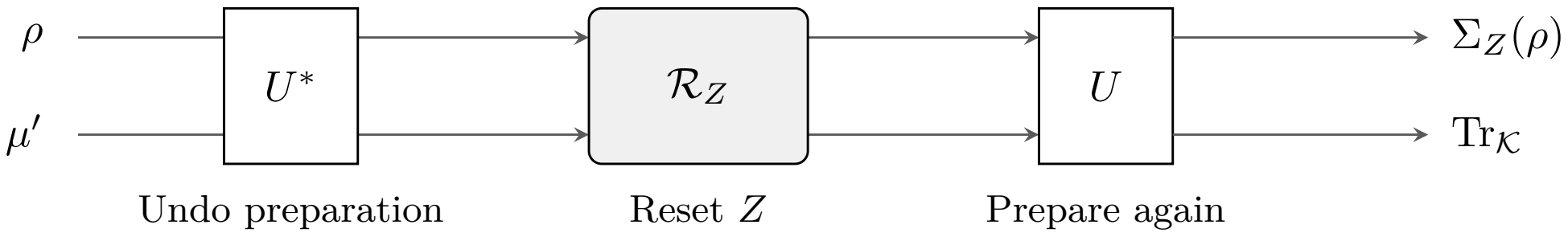
\begin{figure}[!htbp]
\centering
\begin{tikzpicture}[paperfigure,y=.8cm]
 \node[anchor=east] at (0,.5) {$\rho$};
 \node[anchor=east] at (0,-.5) {$\mu'$};
 \foreach \y in {-.5,.5}{
  \draw[black!65] (.15,\y)--(1.35,\y);
  \draw[black!65,->] (2.45,\y)--(4.35,\y);
  \draw[black!65,->] (6.15,\y)--(8.05,\y);
 }
 \draw[fill=white] (1.35,-.8) rectangle (2.45,.8);
 \node at (1.9,0) {$U^*$};
 \draw[fill=black!6,rounded corners=3pt] (4.35,-.8) rectangle (6.15,.8);
 \node at (5.25,0) {$\mathcal R_Z$};
 \draw[fill=white] (8.05,-.8) rectangle (9.15,.8);
 \node at (8.6,0) {$U$};
 \draw[black!65,->] (9.15,.5)--(11.25,.5);
 \node[anchor=west] at (11.3,.5) {$\Sigma_Z(\rho)$};
 \draw[black!65,->] (9.15,-.5)--(11.25,-.5);
 \node[anchor=west] at (11.3,-.5) {$\Tr_{\mathcal K}$};
 \node[font=\footnotesize,anchor=north] at (1.9,-.95) {Undo preparation};
 \node[font=\footnotesize,anchor=north] at (5.25,-.95) {Reset $Z$};
 \node[font=\footnotesize,anchor=north] at (8.6,-.95) {Prepare again};
\end{tikzpicture}
\vspace*{-2ex}
\caption{The stitching map \eqref{eq:repair}, with reset on $Z$ and auxiliary trace.}
\label{fig:stitching-map}
\end{figure}

\begin{figure}[H]
\centering
\begin{tikzpicture}[paperfigure]
 \node[figureheading] at (0,3.65) {(a) Interior agreement};
 \node[figureheading] at (5,3.65) {(b) Exterior preservation};
 \node[figureheading] at (10,3.65) {(c) Local dependence};
 \fill[black!6] (0,1.55) rectangle (2.7,2.95);
 \fill[black!6] (5,1.55) rectangle (6.4,2.95);
 \draw[black!25] (0,1.55) rectangle (4.2,2.95);
 \draw[black!25] (5,1.55) rectangle (9.2,2.95);
 \draw[black!65,densely dashed] (2.7,1.4)--(2.7,3.1);
 \draw[black!65,densely dashed] (6.4,1.4)--(6.4,3.1);
 \foreach \x in {.25,.75,1.25,1.75,2.25,2.75,3.25,3.75}{
  \foreach \y in {1.9,2.6}{
   \fill[black!45] (\x,\y) circle (1pt);
   \fill[black!45] ({5+\x},\y) circle (1pt);
  }
 }
 \draw[black!75] (.55,1.75) rectangle (1.45,2.75);
 \draw[black!75] (7.85,1.75) rectangle (8.75,2.75);
 \node at (1,2.25) {$A$};
 \node at (8.3,2.25) {$A$};
 \node at (1.35,3.15) {$Z$};
 \node at (3.45,3.15) {$Z^{\mathrm c}$};
 \node at (5.7,3.15) {$Z$};
 \node at (7.8,3.15) {$Z^{\mathrm c}$};
 \draw[black!55,<->] (1.45,1.15)--(2.7,1.15);
 \draw[black!55,<->] (6.4,1.15)--(7.85,1.15);
 \node[font=\footnotesize,anchor=north] at (2.075,1.05)
  {$\dist_1(A,Z^{\mathrm c})$};
 \node[font=\footnotesize,anchor=north] at (7.125,1.05)
  {$\dist_1(A,Z)$};
 \node at (2.1,.25) {$(\Sigma_Z\rho)_A\approx\mu_A$};
 \node at (7.1,.25) {$(\Sigma_Z\rho)_A\approx\rho_A$};
 \foreach \y in {2.55,1.75}{
  \fill[black!6] (11.15,{\y-.23}) rectangle (13.55,{\y+.23});
  \draw[black!30] (10.5,{\y-.23}) rectangle (14.2,{\y+.23});
  \draw[black!65,densely dashed] (11.15,{\y-.3}) rectangle (13.55,{\y+.3});
  \draw[black!75] (12.05,{\y-.23}) rectangle (12.65,{\y+.23});
  \node at (12.35,\y) {$A$};
 }
 \node at (10.15,2.55) {$\rho$};
 \node at (10.15,1.75) {$\tau$};
 \node at (12.35,3.15) {$\rho_{A_r}=\tau_{A_r}$};
 \draw[black!50] (13.55,2.55)--(13.85,2.15);
 \node[font=\footnotesize,anchor=west] at (13.9,2.15) {$A_r$};
 \draw[->,black!65] (12.35,1.25)--(12.35,.65);
 \node[anchor=west,font=\footnotesize] at (12.5,.95) {same $\Sigma_Z$};
 \node at (12.35,.25) {$(\Sigma_Z\rho)_A\approx(\Sigma_Z\tau)_A$};
\end{tikzpicture}
\vspace*{-2ex}
\caption{The three locality estimates for stitching (Prop.~\ref{prop:repair}).}
\label{fig:stitching-locality}
\end{figure}
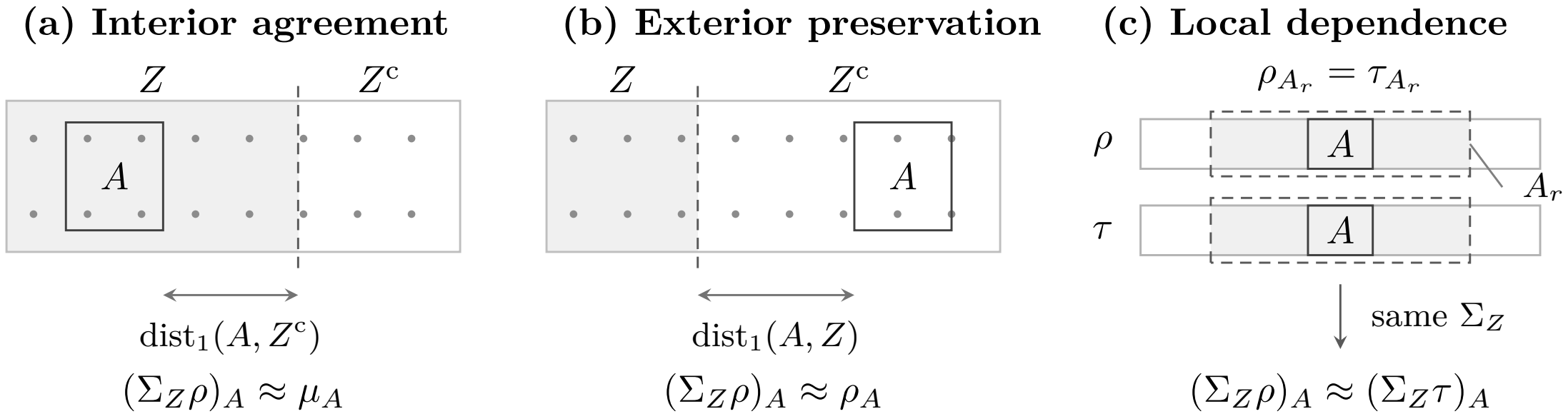

To obtain a state close to $\mu$ deep inside $Z$ while approximately
preserving the original state far outside, we undo the preparation,
reset $Z$ to $\Pi_Z$, and prepare again. Here $\Pi_Z$ is the marginal
of the product state obtained by disentangling $\mu\otimes\mu'$
under Assumption~\ref{ass:inverse}. On the enlarged system, define the reset
$\mathcal R_Z(\eta)\coloneqq\Pi_Z\otimes\Tr_Z[\eta]$ and put
\begin{equation}\label{eq:repair}
 \Sigma_Z(\rho)\coloneqq\Tr_{\mathcal K}
       \left[U\mathcal R_Z\bigl(U^*(\rho\otimes\mu')U\bigr)U^*\right].
\end{equation}
The reset acts on the physical and auxiliary factors in $Z$, preserving
their tensor order (Fig.~\ref{fig:stitching-map}). We next prove the
locality and continuity estimates illustrated in Figure~\ref{fig:stitching-locality}.

\begin{proposition}[Locality of stitching maps]\label{prop:repair}
The maps \eqref{eq:repair} are quantum channels, that is, completely
positive trace-preserving (CPTP) maps.
They satisfy $\Sigma_Z\mu=\mu$, $\Sigma_\Lambda\rho=\mu$, and
$\Sigma_\varnothing\rho=\rho$. Uniformly in $Z$, for all states
$\rho,\tau$,
\begin{equation}
 \|(\Sigma_Z\rho)_A-\mu_A\|_1
 \le C\sum_{x\in A,y\in Z^{\mathrm c}}F(\dist_1(x,y)),\qquad A\subset Z,
 \label{eq:side-in}
\end{equation}
\begin{equation}
 \|(\Sigma_Z\rho)_A-\rho_A\|_1
 \le C\sum_{x\in A,y\in Z}F(\dist_1(x,y)),\qquad A\subset Z^{\mathrm c},
 \label{eq:side-out}
\end{equation}
\begin{equation}
 \|(\Sigma_Z\rho)_A-(\Sigma_Z\tau)_A\|_1
 \le\|\rho_{A_r}-\tau_{A_r}\|_1+C|A|(1+r)^{D-\alpha},\qquad r\ge0.
 \label{eq:repair-continuity}
\end{equation}
The constants depend only on the preparation and geometric bounds.
\end{proposition}

\begin{proof}
All maps in \eqref{eq:repair} are completely positive and trace
preserving. The three exact identities, i.e., $\Sigma_Z\mu=\mu$, $\Sigma_\Lambda\rho=\mu$, and
$\Sigma_\varnothing\rho=\rho$, follow from
$U\Pi U^*=\mu\otimes\mu'$ (Assump.~\ref{ass:inverse}) and the
definition of the reset.

For any state $\nu$, trace-norm duality and the adjoint channel give,
with both suprema over self-adjoint $O_A\in\mathcal A_A$ of norm at most one,
\begin{equation*}
 \|(\Sigma_Z\rho)_A-\nu_A\|_1
 =\sup_{\|O_A\|\le1}|\Tr[(\Sigma_Z\rho-\nu)O_A]|
 =\sup_{\|O_A\|\le1}|\Tr[\rho\Sigma_Z^*(O_A)]-\Tr[\nu O_A]|.
\end{equation*}
For operators on the enlarged system, write
$\mathcal E_{\mu'}(O)\coloneqq\Tr_{\mathcal K}[(I\otimes\mu')O]$.
Set $T\coloneqq U^*(O_A\otimes I_{\mathcal K})U$, so $\|T\|=\|O_A\|\le1$.
The adjoint of the stitching map \eqref{eq:repair} is
\begin{equation}\label{eq:stiching-adjoint}
 \Sigma_Z^*(O_A)=\mathcal E_{\mu'}
 \left(U\mathcal R_Z^*(T)U^*\right).
\end{equation}
The reset adjoint is
$\mathcal R_Z^*(T)=I_Z\otimes\Tr_Z[(\Pi_Z\otimes I_{Z^{\mathrm c}})T]$,
with all factors taken on the enlarged system.
The maps $\mathcal E_{\mu'}$ and $\mathcal R_Z^*$ are unital
and completely positive, hence contractive in operator norm.
\begin{itemize}
\item \emph{Interior agreement \eqref{eq:side-in}.}
For $A\subset Z$, set $T_Z\coloneqq\mathbb E_Z(T)$.
Since $T_Z$ is supported in $Z$,
the reset adjoint gives $\mathcal R_Z^*(T_Z)=\Tr[\Pi T_Z]I$. Then, we also replace $\Tr[\Pi T_Z]$ by
$\Tr[\Pi T]=\Tr[\mu O_A]$ and bound both terms by $\|T-T_Z\|$. Thus
\begin{equation*}
 \begin{aligned}
 \|\Sigma_Z^*(O_A)-\Tr[\mu O_A]I\|
 &\le\|\Sigma_Z^*(O_A)-\Tr[\Pi T_Z]I\|+|\Tr[\Pi T_Z]-\Tr[\mu O_A]|\\
 &\le2\|T-T_Z\|\\
 &\proofby{Lem.~\ref{lem:preparation-locality}, \eqref{eq:observable-approximation}}{\le} C\sum_{x\in A,y\in Z^{\mathrm c}}F(\dist_1(x,y)).
 \end{aligned}
\end{equation*}
Taking the expectation in $\rho$ and the supremum over $O_A$
proves \eqref{eq:side-in}.

\item \emph{Exterior preservation \eqref{eq:side-out}.}
For $A\subset Z^{\mathrm c}$, put $T_{Z^{\mathrm c}}\coloneqq\mathbb E_{Z^{\mathrm c}}(T)$.
Since $\mathcal R_Z^*(T_{Z^{\mathrm c}})=T_{Z^{\mathrm c}}$ and
$\mathcal E_{\mu'}(UTU^*)=O_A$, the same argument gives
\begin{equation*}
 \|\Sigma_Z^*(O_A)-O_A\|
 \le2\|T-T_{Z^{\mathrm c}}\|
 \smproofby{\eqref{eq:observable-approximation}}{\le} C\sum_{x\in A,y\in Z}F(\dist_1(x,y)).
\end{equation*}
Taking the expectation in $\rho$ and the supremum proves
\eqref{eq:side-out}.
\end{itemize}

To prove \eqref{eq:repair-continuity}, introduce an independent copy
$\mathcal C$ of the enlarged system in the product state $\Pi$.
Let $S_x$ swap the two site spaces at $x$ and put
$S_Z\coloneqq\prod_{x\in Z}S_x$. For every state $\eta$ of the enlarged
system, the reset has the swap representation
\cite[Sec.~2.1, Ex.~1]{RW2014}
\begin{equation*}
 \Tr_{\mathcal C}\!\left[S_Z(\eta\otimes\Pi)S_Z^*\right]
 =\Pi_Z\otimes\Tr_Z[\eta]=\mathcal R_Z(\eta),
\end{equation*}
 which is a unitary operation up to the final partial trace on $\mathcal{C}$.
Let $W_Z\coloneqq(U\otimes I_{\mathcal C})S_Z(U^*\otimes I_{\mathcal C})$
and let $\mathcal E_{\mu'\otimes\Pi}$ denote expectation over
$\mathcal K\otimes\mathcal C$ in the state $\mu'\otimes\Pi$.
Inserting the reset representation into \eqref{eq:stiching-adjoint} gives
\begin{equation*}
 \Sigma_Z^*(O_A)=\mathcal E_{\mu'\otimes\Pi}
 \left(W_Z^*(O_A\otimes I_{\mathcal K\otimes\mathcal C})W_Z\right).
\end{equation*}
We now use the second estimate of Lemma~\ref{lem:preparation-locality},
\eqref{eq:observable-approximation}, to approximate the observable
inside this expectation by one supported in $A_r$.
To apply it to $W_Z$, group all physical and auxiliary factors at
each lattice site into one site space. On the time interval $[0,3]$,
consider the generator
\begin{equation*}
 \widetilde Q(s)\coloneqq
 \begin{cases}
  -Q(1-s)\otimes I_{\mathcal C},&0\le s<1,\\[1mm]
  \displaystyle\frac\pi2\sum_{x\in Z}(I-S_x),&1\le s<2,\\[1mm]
  Q(s-2)\otimes I_{\mathcal C},&2\le s\le3.
 \end{cases}
\end{equation*}
Let $\widetilde U(s)$ be its propagator starting from
$\widetilde U(0)=I$. The three segments produce $U^*\otimes I_{\mathcal C}$,
$S_Z$, and $U\otimes I_{\mathcal C}$, respectively, since
$e^{-i\pi(I-S_x)/2}=S_x$. Thus $\widetilde U(3)=W_Z$.
Rescaling time gives the path $\widetilde U(3t)$ on $[0,1]$,
with generator $3\widetilde Q(3t)$ and the same final unitary $W_Z$.
This leaves the integrated off-site strength unchanged: each preparation
segment contributes at most $G$, while the swaps act on-site.
Lemma~\ref{lem:preparation-locality} therefore applies with $G$
replaced by $2G$.

Specifically, apply \eqref{eq:observable-approximation} with
$U=W_Z$, observable $O_A\otimes I_{\mathcal K\otimes\mathcal C}$,
and $B=A_r$. On the combined site spaces, the conditional expectation
gives the self-adjoint approximant
\begin{equation*}
 \widetilde O_{A,r}
 \coloneqq\mathbb E_{A_r}\!\left(W_Z^*(O_A\otimes I_{\mathcal K\otimes\mathcal C})W_Z\right),
 \qquad \|\widetilde O_{A,r}\|\le1,
\end{equation*}
and the lemma's neighbourhood estimate gives
\begin{equation*}
 \|W_Z^*(O_A\otimes I_{\mathcal K\otimes\mathcal C})W_Z
       -\widetilde O_{A,r}\|
 \le C|A|(1+r)^{D-\alpha}.
\end{equation*}
Set $O_{A,r}\coloneqq\mathcal E_{\mu'\otimes\Pi}(\widetilde O_{A,r})$.
Taking this expectation does not enlarge support and contracts operator
norm, irrespective of correlations in $\mu'$. Hence
$O_{A,r}\in\mathcal A_{A_r}$ and
\begin{equation*}
 \|O_{A,r}\|\le1,\qquad
 \|\Sigma_Z^*(O_A)-O_{A,r}\|
 \le C|A|(1+r)^{D-\alpha}.
\end{equation*}
Since $\|\rho-\tau\|_1\le2$, separating this local observable
from the remainder yields
\begin{equation*}
 \left|\Tr[(\rho-\tau)\Sigma_Z^*(O_A)]\right|
 \le \|\rho_{A_r}-\tau_{A_r}\|_1
       +2\|\Sigma_Z^*(O_A)-O_{A,r}\|.
\end{equation*}
Taking the supremum over $O_A$ proves \eqref{eq:repair-continuity},
after absorbing the factor two into $C$.
\end{proof}

\FloatBarrier

\subsection{Energy comparison at one cut (iteration step)}\label{sec:cut-comparison}
\label{sec:core-framework}

We estimate the energy change under one local state replacement.
This is the step that Section~\ref{sec:iteration} iterates to control
the local reference energy. The first two subsubsections specify the
geometry and estimates used for Theorems~\ref{thm:main-general}
and~\ref{thm:product-circuit}, allowing general spatial decay functions.
We then bound the individual interaction contributions and combine
them in Proposition~\ref{core:comparison}: the energy change is bounded
by the negative interior energy, a boundary energy cost, and controlled
errors. This holds for any state $\rho$. The low-energy assumption on
$\sigma$ enters only in the iteration.

\subsubsection{Regions and local estimates}

\medskip\noindent\emph{Reference energy.}
For a reference state $\mu$, assume
\begin{equation}
 H=\sum_S h_S,\qquad h_S\ge0,\qquad \Tr[h_S\mu]=0,\qquad
 H_U=\sum_{S\subset U}h_S.
 \label{core:energy}
\end{equation}
Require $J_0(H)<\infty$ and a nonnegative function $f_H$ on the positive
integers such that
\begin{equation}
 \sum_{S\supset\{x,y\}}\|h_S\|\le f_H( \dist_1(x,y)),\qquad x\ne y.
 \label{core:pair}
\end{equation}
For Theorem~\ref{thm:main-general}, take $f_H(n)\coloneqq g_H(1+n)^{-\alpha}$.
All constants and bounding functions below are uniform in the volume.

\medskip\noindent\emph{Regions and trial states.}
Fix a nonempty set $Y\subset\Lambda$ around which the comparison
regions will grow. Choose $Y\coloneqq\{x_0\}$ for
Theorem~\ref{thm:main-general} and $Y\coloneqq A$ for the product-state comparison.
Define its lattice neighbourhoods and boundary layers by
\begin{equation}\label{core:cube-collar}
 \begin{aligned}
 Z_L(Y)&\coloneqq\{x\in\Lambda:\dist_1(x,Y)\le L\},\\
 F_{L,t}(Y)&\coloneqq\{x\in\Lambda:L-t<\dist_1(x,Y)\le L+t\},
 \qquad L\in\mathbb N_0,\quad t\ge0.
 \end{aligned}
\end{equation}
Suppress $Y$ in this notation. During iteration the radius $L$ of the replacement region
grows, while $Y$ and the width $r\in8\mathbb N$, $r\ge8$, stay fixed.
For $L\ge r$, write $Z\coloneqq Z_L$ and $F_t\coloneqq F_{L,t}$.
The two-sided boundary layer is $F_r=Z_{L+r}\setminus Z_{L-r}$,
with interior $Z\setminus F_r$ (Fig.~\ref{fig:geometry}).
These definitions also allow missing sites and disconnected seeds.

\medskip\noindent\emph{Locality of the replacement.}
For each replacement region $Z$, assume a CPTP map $\Sigma_Z$ satisfying
\begin{equation*}
 \Sigma_Z\mu=\mu,\qquad \Sigma_\Lambda\rho=\mu.
\end{equation*}
To control energy changes away from the cut, assume that a nonnegative
function $f_q$ on the positive integers gives, for all states $\rho$
and observables $O_S$,
\begin{equation}
 \begin{aligned}
 \left|\Tr[O_S(\Sigma_Z\rho-\mu)]\right|
 &\le C\|O_S\|\sum_{x\in S,y\in Z^{\mathrm c}}f_q( \dist_1(x,y)),
 &&S\subset Z,\\
\left|\Tr[O_S(\Sigma_Z\rho-\rho)]\right|
 &\le C\|O_S\|\sum_{x\in S,y\in Z}f_q( \dist_1(x,y)),
 &&S\subset Z^{\mathrm c},
 \end{aligned}
 \label{core:channels}
\end{equation}
which is exactly the condition already verified in Proposition~\ref{prop:repair} with $f_q(n)\coloneqq C(1+n)^{-\alpha}$ for
the preparation in Assumption~\ref{ass:inverse}.

\medskip\noindent\emph{Local energy at the cut.}
For short terms near the cut, assume the following local energy
bounds, with finite nonnegative functions $G_{\mathrm{cut}},a_{\mathrm{cut}},b_{\mathrm{cut}}$ of $r$.
To control the energy cost near the boundary, assume that for every
$x\in\Lambda$ there is an orthogonal projection $P^{\mathrm{cut}}_{x,r}$,
supported in $B_{r/2}(x)$, satisfying
\begin{equation}
 \begin{aligned}
 I-P^{\mathrm{cut}}_{x,r}&\le G_{\mathrm{cut}}(r)H_{B_{r/2}(x)},\\
 P^{\mathrm{cut}}_{x,r}\Sigma_Z^*(h_S)P^{\mathrm{cut}}_{x,r}
 &\le\|h_S\|\bigl(|S|a_{\mathrm{cut}}(r)+b_{\mathrm{cut}}(r)\bigr)P^{\mathrm{cut}}_{x,r}
 \end{aligned}
 \label{core:seam}
\end{equation}
for every replacement region $Z$, every $S\ni x$ with $\diam S<r/4$,
and every allowed $r$, including radii beyond the volume diameter.
Lemma~\ref{lem:short-term} gives the corresponding energy bound for
arbitrary states. For Theorem~\ref{thm:main-general}, take
$P^{\mathrm{cut}}_{x,r}\coloneqq P_{x,r/2}$ from Assumption~\ref{ass:local}.
Section~\ref{sec:polynomial} verifies the bounds using
Proposition~\ref{prop:repair}.

\subsubsection{Tail and perturbation bounds}
The tail $T_f(u)$ bounds the sum from one fixed site to other sites at
distance at least $u$. The function $\Phi_f(r)$ collects these tail bounds
over successive layers inside $Z$.
Using the factor $2^D$ in the lattice-shell bound
\eqref{eq:lattice-counts}, for
$f:\mathbb N_{\ge1}\to[0,\infty)$ and a distance $u\ge0$, define
\begin{equation}
 \begin{aligned}
 T_f(u)&\coloneqq 2^D\sum_{n\ge\max\{1,\lceil u\rceil\}}
                         (1+n)^{D-1}f(n),\\
 \Phi_f(r)&\coloneqq(1+r)T_f(r/16)
       +\sum_{k\ge\max\{1,\lfloor r/16\rfloor\}}T_f(k).
 \end{aligned}
 \label{core:tails}
\end{equation}
Assume $\Phi_{f_H}(r),\Phi_{f_q}(r)<\infty$. 
Lemma~\ref{lem:cut-geometry} gives a sufficient condition for
$\Phi_f(r)<\infty$ and explicit bounds for power-law decay with
$\alpha>D+1$.

\medskip\noindent\emph{Perturbation data.}\label{sec:cut-perturbations}
Let $W\coloneqq\sum_Sw_S$ be a self-adjoint interaction with $J_0(W)<\infty$,
and set $K\coloneqq H+V+\varepsilon W$ with $\varepsilon\ge0$.
For a nonempty perturbation region $X$, put $R\coloneqq\dist_1(Y,X)$.
For $V\coloneqq\sum_Sv_S$ anchored in $X$, assume uniformly bounded local
strength $J_0(V)$ and a spatial decay bound
$f_V:\mathbb N_{\ge1}\to[0,\infty)$ satisfying
\begin{equation}
 \sum_{S\supset\{x,y\}}\|v_S\|\le f_V( \dist_1(x,y))\quad(x\ne y),
 \qquad \Phi_{f_V}(r)<\infty.
 \label{core:anchored}
\end{equation}
Alternatively, take $V\coloneqq V_X\in\mathcal A_X$ self-adjoint, with no
interaction decomposition or decay assumption.
For $V=0$, no region $X$ or separation is needed.
Local energies refer to $H$, while trial-state energy changes are
evaluated with $K$.

\subsubsection{Estimates for interaction terms}

We need two estimates before summing the energy change.
Lemma~\ref{lem:cut-geometry} bounds the size of the replacement region
and its boundary layer, and gives the power-law decay of the tails.
Short terms near the cut require a different bound, since separation
alone does not control their contribution.
Lemma~\ref{lem:short-term} bounds their energy after replacement by
the input's local energy and the errors in \eqref{core:seam}.
Keeping this dependence on the local energy allows the subsequent
iteration to control the boundary cost.

\begin{lemma}[Region sizes and interaction tails]\label{lem:cut-geometry}
For a nonnegative function $f$, the tail $\Phi_f(r)$ is finite whenever
$\sum_{n\ge1}(1+n)^D f(n)<\infty$.
For $f(n)=g(1+n)^{-\alpha}$ with $\alpha>D+1$,
\begin{equation}\label{eq:power-law-tails}
 T_f(u)\le Cg(1+u)^{D-\alpha},\qquad
 \Phi_f(r)\le Cg(1+r)^{D+1-\alpha},
\end{equation}
for $u\ge0$ and the allowed scales $r$, with $C$ depending only on
$D,\alpha$. Let $Y\subset\Lambda$ be nonempty, $r\in8\mathbb N$, and
$L\in\mathbb N$ with $L\ge r\ge8$. Write $Z\coloneqq Z_L(Y)\ne\Lambda$
and $F_t\coloneqq F_{L,t}(Y)$. Then
\begin{equation}\label{core:collar}
 |Z|\le C_D|Y|(1+L)^D,\qquad
 |F_r|\le C_D|Y|(1+L)^{D-1}(1+r).
\end{equation}
The volume bound also holds for $Z=\Lambda$.
The geometric constants depend only on $D$, for every finite
$\Lambda\subset\mathbb Z^D$ and every seed $Y$.
\end{lemma}
Appendix~\ref{app:cut-geometry} proves this lemma and the two pair-sum
estimates in Lemma~\ref{lem:cut-pair-sums} used in the one-step energy comparison.

The next lemma uses the projection-splitting argument of
\cite[Prop.~2]{BDRDF2022} in operator form.

\begin{lemma}[Local energy at the cut]\label{lem:short-term}
Suppose \eqref{core:seam} holds. For every state $\rho$, replacement region
$Z$, site $x\in\Lambda$, and interaction support $S\ni x$ with $\diam S<r/4$,
\begin{equation}\label{core:term}
 \Tr[h_S\Sigma_Z\rho]
 \le2\|h_S\|\bigl(G_{\mathrm{cut}}(r)E(B_{r/2}(x),\rho)
       +|S|a_{\mathrm{cut}}(r)+b_{\mathrm{cut}}(r)\bigr)\,.
\end{equation}
To verify the second inequality in \eqref{core:seam}, let
$\ell_{\rm loc},\omega_{\mathrm{cut}}$ be nonnegative functions and assume
the locality estimate
\begin{equation}\label{core:continuity}
 \|(\Sigma_Z\rho)_S-(\Sigma_Z\tau)_S\|_1
 \le\|\rho_{S_u}-\tau_{S_u}\|_1+C|S|\ell_{\rm loc}(u),
\end{equation}
for all states $\rho,\tau$, supports $S$, and $u\ge0$.
Suppose also that, for every $x,r$, each state $\tau$ satisfying
$P^{\mathrm{cut}}_{x,r}\tau P^{\mathrm{cut}}_{x,r}=\tau$ obeys
$\|\tau_{B_{3r/8}(x)}-\mu_{B_{3r/8}(x)}\|_1\le\omega_{\mathrm{cut}}(r)$.
Then the second inequality in \eqref{core:seam} holds with
$a_{\mathrm{cut}}(r)\coloneqq C\ell_{\rm loc}(r/8)$ and
$b_{\mathrm{cut}}(r)\coloneqq\omega_{\mathrm{cut}}(r)$.
\end{lemma}
\begin{proof}
\emph{Energy bound.}
Put $P\coloneqq P^{\mathrm{cut}}_{x,r}$, $Q\coloneqq I-P$, and $T\coloneqq\Sigma_Z^*(h_S)$.
Positivity and unitality give $0\le T\le\|h_S\|I$.
The two-block pinching inequality $T\le2(PTP+QTQ)$ follows directly
from $2(PTP+QTQ)-T=(P-Q)T(P-Q)\ge0$.
The second inequality in \eqref{core:seam} bounds $PTP$, while
$T\le\|h_S\|I$ and the first inequality bound $QTQ$:
\begin{equation*}
 \begin{aligned}
 PTP&\smproofby{\eqref{core:seam}}{\le}\|h_S\|\bigl(|S|a_{\mathrm{cut}}(r)+b_{\mathrm{cut}}(r)\bigr)P,\\
 QTQ&\le\|h_S\|Q\proofby{\eqref{core:seam}}{\le}\|h_S\|G_{\mathrm{cut}}(r)H_{B_{r/2}(x)}.
 \end{aligned}
\end{equation*}
Combining these bounds, using $P\le I$, and taking the expectation
in $\rho$ proves \eqref{core:term}, since
$\Tr[T\rho]=\Tr[h_S\Sigma_Z\rho]$.

\emph{Sufficient criterion.}
Since $x\in S$ and $\diam S<r/4$, the triangle inequality gives
$S_{r/8}\subset B_{3r/8}(x)$.
For a state $\tau$ with $P\tau P=\tau$, contractivity under partial
trace and the assumption on $\tau_{B_{3r/8}(x)}$ give
\begin{equation*}
 \|\tau_{S_{r/8}}-\mu_{S_{r/8}}\|_1
 \le\|\tau_{B_{3r/8}(x)}-\mu_{B_{3r/8}(x)}\|_1
 \le\omega_{\mathrm{cut}}(r).
\end{equation*}
Apply \eqref{core:continuity} to $\tau,\mu$ at $u=r/8$ and use
$\Sigma_Z\mu=\mu$ to obtain
\begin{equation*}
 \begin{aligned}
 \|(\Sigma_Z\tau)_S-\mu_S\|_1
 &\smproofby{\eqref{core:continuity}}{\le}\|\tau_{S_{r/8}}-\mu_{S_{r/8}}\|_1+C|S|\ell_{\rm loc}(r/8)\le\omega_{\mathrm{cut}}(r)+C|S|\ell_{\rm loc}(r/8).
 \end{aligned}
\end{equation*}
Since $\Tr[h_S\mu_S]=0$, Hölder's inequality for the trace gives
\[
 \begin{aligned}
 \Tr[h_S\Sigma_Z\tau]\ 
 &\smproofby{\eqref{core:energy}}{=}\ \Tr\!\bigl[h_S((\Sigma_Z\tau)_S-\mu_S)\bigr]\\
 &\le\|h_S\|\,\|(\Sigma_Z\tau)_S-\mu_S\|_1
 \le\|h_S\|\bigl(|S|a_{\mathrm{cut}}(r)+b_{\mathrm{cut}}(r)\bigr),
 \end{aligned}
\]
where $a_{\mathrm{cut}}(r)=C\ell_{\rm loc}(r/8)$ and $b_{\mathrm{cut}}(r)=\omega_{\mathrm{cut}}(r)$.
Taking $\tau=|v\rangle\langle v|$ for every unit vector $v$ in the
range of $P$ bounds all quadratic forms of $PTP$, proving the second
inequality in \eqref{core:seam}.
\end{proof}

\subsubsection{Energy change at one cut}

We combine the preceding estimates to control the change in total
energy under $\rho\mapsto\Sigma_Z\rho$. The boundary energy coefficient
and reference-error function are
\begin{equation}\label{core:profiles}
 \begin{aligned}
 A(r)&\coloneqq\max\{1,C(1+r)^DG_{\mathrm{cut}}(r)\},\\
 q_H(r)&\coloneqq\Phi_{f_H}(r)+\Phi_{f_q}(r)+(1+r)(a_{\mathrm{cut}}(r)+b_{\mathrm{cut}}(r)).
 \end{aligned}
\end{equation}
For anchored $V$, set $q\coloneqq q_H+\Phi_{f_V}+J_0(V)\Phi_{f_q}$ and $d_R\coloneqq 0$.
For strictly supported $V_X$, set
\begin{equation}\label{core:strict}
 q\coloneqq q_H,\qquad d_R\coloneqq C\|V_X\|\,|X|\,T_{f_q}(R/2).
\end{equation}
For $V=0$, set $q\coloneqq q_H$ and $d_R\coloneqq 0$.
The constants may depend on $D$, the channel bounds, $T_{f_q}(0)$,
and $J_0(H)$. The next proposition proves the comparison with these
choices. Section~\ref{ex:circuit-criterion} improves the boundary
estimate directly for Theorem~\ref{thm:product-circuit}, obtaining
$A(r)=A_0$ independent of $r$ in place of the default coefficient above.

Recall that $Z=Z_L(Y)$ is obtained by enlarging $Y$ by lattice distance $L$.
Its boundary layers are
\begin{equation*}
 F_t=F_{L,t}(Y)=\{x\in\Lambda:L-t<\dist_1(x,Y)\le L+t\},\qquad t\ge0.
\end{equation*}
For nonempty $X$, $R=\dist_1(Y,X)$ is the separation from the perturbation
region. Below we use the boundary-layer parameters $t=r/2$ and $t=r$.

\begin{proposition}[Stitching cost at a cut]\label{core:comparison}
Assume the reference, stitching and cut conditions
\eqref{core:energy}--\eqref{core:seam}, with the default coefficient
$A(r)$ in \eqref{core:profiles}. Let $Y$ be the chosen nonempty set,
$r\in8\mathbb N$, $L\in\mathbb N$, $L\ge r\ge8$, and
$Z\coloneqq Z_L(Y)\ne\Lambda$.
In the anchored case assume $\dist_1(X,Z)\ge r$, and in the strictly
supported case assume $\dist_1(X,Z)\ge R/2>0$.
Use the perturbation assumptions \eqref{core:anchored} or the strict-support
alternative, with $q,d_R$ as specified after \eqref{core:profiles}.
Every state $\rho$ satisfies
\begin{equation}\label{core:total-cut}
 \begin{split}
 \Tr[K(\Sigma_Z\rho-\rho)]\le{}&-E(Z\setminus F_r,\rho)
                +A(r)E(F_r,\rho)\\
                &+C|Y|(1+L)^{D-1}q(r)+C\varepsilon J_0(W)|Z|+d_R.
 \end{split}
\end{equation}
For $V=0$, no separation condition is needed. If also $Z=\Lambda$,
the replacement returns $\mu$ exactly. The reference-energy change is
therefore $-E(\Lambda,\rho)$, while the weak-error contribution is at most
$2\varepsilon J_0(W)|\Lambda|$.
\end{proposition}
The replacement removes the interior energy $E(Z\setminus F_r,\rho)$.
Short interaction terms intersecting $F_{r/2}$ produce the boundary cost
$A(r)E(F_r,\rho)$. Locality and decay estimates control the remaining
reference terms and the perturbation costs. The proof in
Appendix~\ref{app:cut-comparison} follows the decomposition of the reference
interaction and the anchored perturbation by Bachmann et al.\
\cite[Sec.~3.2, Lems.~3--4]{BDRDF2022}, keeping the power-law tails explicit
and estimating the additional perturbation $\varepsilon W$.

\subsection{Iteration and the shared energy bound}\label{sec:iteration}

To bound the local reference energy $E(Y_{r+1},\sigma)$, we apply
Proposition~\ref{core:comparison} on successively larger regions to
eliminate the unknown boundary-layer energy. Here $Y_{r+1}$ consists of
the sites within lattice distance $r+1$ of $Y$ (Sec.~\ref{sec:setting}).
We keep $\sigma$, $Y$ and
the boundary-layer width $r$ fixed. The tail and weak-error coefficients are
\begin{equation}\label{core:accumulated}
 U_q(r)\coloneqq Cq(r)(1+r)^{D-1}(1+A(r))^{D-1},\qquad
 V_0(r)\coloneqq C(1+r)^D(1+A(r))^D.
\end{equation}
Here $A(r)$ is the boundary coefficient in the one-step estimate
\eqref{core:total-cut}. Section~\ref{ex:circuit-criterion} obtains a
radius-independent coefficient for product states.

\begin{theorem}[Local energy estimate from stitching]\label{core:theorem}
Work in the setting of Section~\ref{sec:cut-comparison}.
Let $Y\subseteq\Lambda$ be nonempty.
Let the reference Hamiltonian $H$ and state $\mu$ satisfy \eqref{core:energy},
with interaction decay as in \eqref{core:pair}. Assume that the stitching
maps $\Sigma_Z$ satisfy \eqref{core:channels} and the projections
$P^{\mathrm{cut}}_{x,r}$ satisfy the local energy bounds \eqref{core:seam}.
For $K=H+V+\varepsilon W$ in \eqref{eq:perturbed}, assume $J_0(W)<\infty$
and let $\sigma$ have total excess energy at most $\Eex\ge0$ as in
\eqref{eq:excess-energy}. Use the coefficients $U_q(r),V_0(r)$ from
\eqref{core:accumulated} with $A(r)$ from \eqref{core:profiles}, or with
any $A(r)\ge1$ for which \eqref{core:total-cut} holds at every iteration step.

For $V\ne0$, let $X$ be the perturbation region and set $R\coloneqq\dist_1(Y,X)$.
Assume either that $V$ is anchored on $X$, with bounded $J_0(V)$ and
tail bound \eqref{core:anchored}, or that $V=V_X\in\mathcal A_X$.
In the anchored case, take $q$ as specified after \eqref{core:profiles}
and $d_R=0$. In the strictly supported case, use $q,d_R$ from \eqref{core:strict}.
For every $r\in8\mathbb N$ with $r\ge8$ and $R\ge8D(1+r)$, we have
\begin{equation}\label{core:bound}
 \begin{aligned}
 E(Y_{r+1},\sigma)&\le\mathcal E_r,\\
 \mathcal E_r&\coloneqq
 |Y|\left(C(1+R)^D e^{-\frac{cR}{(1+r)(1+A(r))}}
          +U_q(r)+\varepsilon J_0(W)V_0(r)\right)
 +\Eex+d_R.
 \end{aligned}
\end{equation}
If $V=0$, the bound holds for every $r\in8\mathbb N$, $r\ge8$,
with $q=q_H$, $d_R=0$,
and the exponential term omitted. The constants are uniform in $\Lambda$,
$Y$ and $X$. For anchored $V$ they may depend on $J_0(V)$ and its tail
bound. For strictly supported $V_X$, only $d_R$ depends on
$\|V_X\|$ and $|X|$.
\end{theorem}

\begin{proof}[Proof of Theorem~\ref{core:theorem}]
\emph{Recursive bound.}
Fix $r$ and write $s\coloneqq 1+r$. Using the neighbourhoods and boundary
layers from \eqref{core:cube-collar}, define, for $i\ge0$
(see Fig.~\ref{fig:geometry}),
\begin{equation*}
 \Omega_i\coloneqq Z_{(2i+1)s}(Y),\qquad
 Z_i\coloneqq Z_{(2i+2)s}(Y),\qquad F_i\coloneqq F_{(2i+2)s,r}(Y).
\end{equation*}
Here $\Omega_i$ is the region whose reference energy
$E_i\coloneqq E(\Omega_i,\sigma)=\Tr[H_{\Omega_i}\sigma]$ we want to bound,
$Z_i$ is the replacement region, and $F_i$ its boundary layer.
These regions satisfy
\begin{equation*}
 \Omega_i\subset Z_i\setminus F_i,\qquad
 F_i\subset\Omega_{i+1}\setminus\Omega_i.
\end{equation*}
Indeed, the inner and outer radii of $F_i$ are
$(2i+2)s-r=(2i+1)s+1$ and
$(2i+2)s+r=(2i+3)s-1$, respectively.
Thus $F_i$ lies outside $\Omega_i$ and inside $\Omega_{i+1}$.
Positivity of the interaction terms in \eqref{core:energy} now gives
\begin{equation*}
 E_i\le E(Z_i\setminus F_i,\sigma),\qquad
 E(F_i,\sigma)\le E_{i+1}-E_i.
\end{equation*}
For the second inequality, every term of $H_{F_i}$ occurs in
$H_{\Omega_{i+1}}-H_{\Omega_i}$, and all remaining terms are positive. As long as $Z_i\ne\Lambda$ and has the required separation from $X$,
apply Proposition~\ref{core:comparison} with $\rho=\sigma$ and
$L=(2i+2)s$. The preceding inequalities bound the negative
interior-energy term by $-E_i$ and the boundary-energy term by
$A(r)(E_{i+1}-E_i)$. Moreover, the trial state has energy at least $E_0(K)$, so
\eqref{eq:excess-energy} supplies the lower bound
\begin{equation*}
 \begin{aligned}
 -\Eex\smproofby{\eqref{eq:excess-energy}}{\le}\Tr\bigl[K(\Sigma_{Z_i}\sigma-\sigma)\bigr]
 &\smproofby{\eqref{core:total-cut}}{\le} -E_i+A(r)(E_{i+1}-E_i)\\
 &\quad+C|Y|\bigl(1+(2i+2)s\bigr)^{D-1}q(r)
       +C\varepsilon J_0(W)|Z_i|+d_R.
 \end{aligned}
\end{equation*}
Finally, \eqref{core:collar} gives
$|Z_i|\le C|Y|(i+1)^Ds^D$ and $1+(2i+2)s\le5(i+1)s$ yields
\begin{equation}
 E_i\le A(r)(E_{i+1}-E_i)+\delta_i,
 \label{core:recursion}
\end{equation}
where $\delta_i\coloneqq C|Y|(i+1)^{D-1}s^{D-1}q(r)
+C|Y|\varepsilon J_0(W)(i+1)^Ds^D+\Eex+d_R$
collects the tail, weak-error, excess-energy and distant-perturbation errors.

\emph{Summing the iteration.}
For $V\ne0$, keep the replacement regions away from $X$ by stopping
at $N\coloneqq\lfloor R/(4Ds)\rfloor$.
For $0\le i<N$, every site of $Z_i$ is within lattice distance
$2Ns\le R/2$ of a site in $Y$. Its distance from $X$ is therefore
at least $R/2\ge r$, also when $Y$ is disconnected. Moreover,
$N\ge R/(8Ds)$ and
$E_N\le J_0(H)|\Omega_N|\le C|Y|(1+R)^D$.
With $\theta\coloneqq A(r)/(1+A(r))<1$, rearranging \eqref{core:recursion} gives
\begin{equation*}
 E_i\le\theta E_{i+1}+(1-\theta)\delta_i.
\end{equation*}
Repeated substitution bounds the innermost energy by
\begin{equation}\label{core:iterated-energy}
 E_0\le\theta^N E_N+(1-\theta)\sum_{i=0}^{N-1}\theta^i\delta_i.
\end{equation}
For $m\in\{D-1,D\}$ and $i\ge0$, we have
$(i+1)^m\le\prod_{j=1}^m(i+j)=m!\binom{i+m}{m}$.
For $0<\theta<1$, differentiating the geometric series
$\sum_{j\ge0}\theta^j=(1-\theta)^{-1}$ termwise $m$ times and dividing by $m!$
gives $\sum_{i\ge0}\binom{i+m}{m}\theta^i=(1-\theta)^{-(m+1)}$. Thus
\[
 (1-\theta)\sum_{i\ge0}\theta^i(i+1)^m
 \le m!(1-\theta)^{-m}=m!(1+A(r))^m.
\]
Taking $m=D-1$ and $m=D$ gives $U_q(r)$ and $V_0(r)$ in
\eqref{core:accumulated}, respectively. The weights
of $\Eex+d_R$ sum to $1-\theta^N\le1$.
The energy $E_N$ contributes only through $\theta^NE_N$.
Combining the bound on $E_N$ with
$\theta^N\le e^{-N(1-\theta)}\le e^{-cR/(s(1+A(r)))}$
gives \eqref{core:bound}.

\emph{No distant perturbation.}
If $V=0$, the replacement regions can grow to cover all of $\Lambda$.
Once $Z_i=\Lambda$, the full reset in Proposition~\ref{core:comparison}
and \eqref{eq:excess-energy} give
\begin{equation*}
 E_i\le E(\Lambda,\sigma)\quad\smproofby{Prop.~\ref{core:comparison}, \eqref{eq:excess-energy}}{\le}\quad
 2\varepsilon J_0(W)|\Lambda|+\Eex\smproofby{\eqref{eq:lattice-counts}}{\le}\delta_i,
\end{equation*}
where the last inequality uses
$|\Lambda|=|Z_i|\le C|Y|(i+1)^Ds^D$ by the neighbourhood bound in \eqref{eq:lattice-counts}.
Since $E_{i+1}\ge E_i$, \eqref{core:recursion} holds for every $i$,
even after $\Omega_i=Z_i=\Lambda$. Thus \eqref{core:iterated-energy}
holds for arbitrarily large $N$ at fixed $\Lambda$, $r$ and $\sigma$.
Since $\theta<1$ is independent of $N$ and $E_N\le E(\Lambda,\sigma)<\infty$,
its first term vanishes as $N\to\infty$. The preceding binomial-series
estimate bounds the second term uniformly in $N$.
Finally, $\Omega_0=Y_{r+1}$ gives
$E(Y_{r+1},\sigma)=E_0$, proving \eqref{core:bound}
without the exponential term.
\end{proof}

\subsection{Proof of Theorem I}\label{sec:polynomial}

We first verify the local estimates needed for the shared energy bound.
We then combine it with Lemma~\ref{lem:energy-response} and choose the
enlargement radius to prove Theorem~\ref{thm:main-general}.
Keeping the strictly supported perturbation's norm explicit gives
Corollary~\ref{cor:strict}.

\begin{proof}[Proof of Theorem~\ref{thm:main-general}]
\emph{Verification of the local estimates.}
For a fixed admissible radius $r$ and $Y\coloneqq\{x_0\}$, we verify the inputs to
Theorem~\ref{core:theorem}, then combine its energy bound with
Lemma~\ref{lem:energy-response} to control the local trace distance.
We use the projections $P^{\mathrm{cut}}_{x,r}\coloneqq P_{x,r/2}$ from
Assumption~\ref{ass:local} and the stitching maps of
Proposition~\ref{prop:repair}, which satisfy \eqref{core:channels}
with $f_q(n)\coloneqq C(1+n)^{-\alpha}$.
The local energy bound \eqref{eq:coercivity} at radius $r/2$,
the stitching continuity estimate \eqref{eq:repair-continuity} at distance
$r/8$, and the boundary bound \eqref{eq:obc} with radius $r/2$ and
buffer $k=r/8$ provide, respectively, coefficients satisfying
\begin{equation}\label{eq:physical-profiles}
 G_{\mathrm{cut}}(r)\smproofby{\eqref{eq:coercivity}}{\le} C(1+r)^{d_g},\qquad
 a_{\mathrm{cut}}(r)\smproofby{\eqref{eq:repair-continuity}}{\le} C(1+r)^{D-\alpha},\qquad
 b_{\mathrm{cut}}(r)\smproofby{\eqref{eq:obc}}{\le} C(1+r)^{d_o-\alpha}.
\end{equation}
Local energy control and the sufficient criterion in
Lemma~\ref{lem:short-term} now verify the cut condition \eqref{core:seam}.
Next, apply Lemma~\ref{lem:energy-response} with the projection
$P_{x_0,r+1}$ from Assumption~\ref{ass:local} and observation region
$B_{\lfloor r/2\rfloor}(x_0)$ to obtain
\begin{equation}\label{eq:physical-response}
 \|\sigma_{B_{\lfloor r/2\rfloor}(x_0)}
       -\mu_{B_{\lfloor r/2\rfloor}(x_0)}\|_1
 \smproofby{\eqref{core:good-response}}{\le} C\left((1+r)^{d_g/2}\sqrt{E(B_{r+1}(x_0),\sigma)}
              +(1+r)^{d_o-\alpha}\right).
\end{equation}

The power-law bounds of Lemma~\ref{lem:cut-geometry}, inserted in
\eqref{core:profiles} and \eqref{core:accumulated}, give, for $s\coloneqq 1+r$,
$b\coloneqq D+d_g+1$ and
$\eta\coloneqq\alpha-1-\max\{D,d_o\}$,
\begin{equation*}
 A(r)\le Cs^{b-1},\qquad q(r)\le Cs^{-\eta},\qquad
 U_q(r)\le Cs^{-\vartheta-d_g},\qquad V_0(r)\le Cs^{Db}.
\end{equation*}
The preceding estimates verify the hypotheses of
Theorem~\ref{core:theorem}, which gives \eqref{core:bound} with
$Y=\{x_0\}$ at every admissible radius.
For $V\ne0$, inserting this energy bound into \eqref{eq:physical-response},
using the coefficient bounds above, gives
\begin{equation}\label{eq:balance}
 \begin{aligned}
 \|\sigma_{B_{\lfloor r/2\rfloor}(x_0)}
       -\mu_{B_{\lfloor r/2\rfloor}(x_0)}\|_1
 \quad\smproofby{(\ref{eq:physical-response}, \ref{core:bound})}{\le}{}&\quad C\left(s^{-\vartheta/2}
       +\sqrt{\varepsilon J_0(W)}\,s^{B/2}+\sqrt{\Eex}\,s^{d_g/2}\right)\\
 &+Cs^{d_g/2}(1+R)^{D/2}e^{-cR/s^b}.
 \end{aligned}
\end{equation}
For $V=0$, Theorem~\ref{core:theorem} gives \eqref{eq:balance}
without the exponential term for every $r\in8\mathbb N$, $r\ge8$.
Since $s=1+r$ and $\alpha-d_o>\vartheta/2$, the term
$C(1+r)^{d_o-\alpha}$ in \eqref{eq:physical-response} is bounded by
$Cs^{-\vartheta/2}$.

\emph{Choice of enlargement radius.}
We choose $r$ to reduce the error from the finite enlargement without
making the other contributions too large. To balance the terms in
\eqref{eq:balance}, set
\begin{equation}\label{eq:balance-radius}
 t_*\coloneqq\min\{(1+R)^{2\chi/\vartheta},
        \bigl(\varepsilon J_0(W)\bigr)^{-1/(B+\vartheta)},\Eex^{-1/(d_g+\vartheta)}\},
\end{equation}
with the convention $0^{-a}\coloneqq\infty$ for $a>0$.

First suppose $t_*\ge16+4\ell$ and choose $r\coloneqq 8\lfloor t_*/8\rfloor$.
Then $t_*/2\le s\le2t_*$ and
$B_\ell(x_0)\subset B_{\lfloor r/2\rfloor}(x_0)$.
The assumed range of $\chi$ (Thm.~\ref{thm:main-general}) gives
$2b\chi/\vartheta<1$, while $d_g\ge0$ gives $b\ge D+1$. Together with \eqref{eq:balance-radius}
and $t_*\ge16$, this yields the following bound so that \eqref{eq:balance} applies:
\begin{equation*}
 R\ \smproofby{\eqref{eq:balance-radius}}{\ge}\  t_*^b-1\ge t_*^{D+1}-1\ge8D(1+t_*)\ge8D(1+r).
\end{equation*}
By definition of $t_*$ in \eqref{eq:balance-radius}, we have additionally 
$\varepsilon J_0(W)t_*^{B+\vartheta}\le1$ and
$\Eex t_*^{d_g+\vartheta}\le1$.
Hence the first three terms in \eqref{eq:balance} sum to at most
$Ct_*^{-\vartheta/2}$, where $t_*^{-\vartheta/2}$ is the largest of
the three error terms in \eqref{eq:main}.
Finally, $R/s^b\ge cR^{1-2b\chi/\vartheta}$ and
$2b\chi/\vartheta<1$ bound the exponential term in
\eqref{eq:balance} by $C(1+R)^{-\chi}$.
Combining this with the preceding estimates and contractivity
of the trace distance under partial trace to $B_\ell(x_0)$
proves \eqref{eq:main}.

If $t_*<16+4\ell$, the largest of the three terms in \eqref{eq:main}
is $t_*^{-\vartheta/2}>(16+4\ell)^{-\vartheta/2}$.
Increasing $C_{\ell,\chi}$ therefore makes its right-hand side at least
$2$, so the trivial trace-norm bound proves \eqref{eq:main} in this case.

For $V=0$, omit the distance constraint $(1+R)^{2\chi/\vartheta}$
from the minimum in \eqref{eq:balance-radius}.
For finite $t_*$, the same two-case argument gives the bound
with a constant independent of $\chi$.
If $\varepsilon J_0(W)=\Eex=0$, letting $r\to\infty$
in \eqref{eq:balance} at fixed $\Lambda$ makes the bound vanish.
\end{proof}

\begin{remark}[Choice of observation radius]\label{rem:observation-radius}
Before taking the partial trace to $B_\ell(x_0)$, \eqref{eq:balance}
controls the whole ball $B_{\lfloor r/2\rfloor}(x_0)$ with constants
independent of $r$. For example, if $\varepsilon J_0(W)=\Eex=0$,
the choice $r\coloneqq 8\lfloor(1+R)^{2\chi/\vartheta}/8\rfloor$ in
\eqref{eq:balance-radius} gives, for sufficiently large $R$,
\begin{equation*}
 \|\sigma_{B_{\lfloor r/2\rfloor}(x_0)}
       -\mu_{B_{\lfloor r/2\rfloor}(x_0)}\|_1
 \le C_\chi(1+R)^{-\chi}.
\end{equation*}
Thus the observation radius grows with $R$ while the error bound
tends to zero. Nonzero weak errors or excess energy further limit
the radius through \eqref{eq:balance-radius}.
\end{remark}

\begin{proof}[Proof of Corollary~\ref{cor:strict}]
Here $V_X$ is an arbitrary operator supported in $X$, with no
interaction decay assumption, so we keep its norm explicit.
First consider an observation ball $B_\ell(x_0)$ and set
$R\coloneqq\dist_1(x_0,X)$. The verification of the local estimates in the
preceding proof through \eqref{eq:physical-response} is unchanged,
since these estimates depend only on the reference assumptions.

Apply Theorem~\ref{core:theorem} with $Y=\{x_0\}$, $q=q_H$ and
$d_R$ from \eqref{core:strict}, which satisfies
$d_R\le C\|V_X\||X|(1+R)^{D-\alpha}$.
Inserting \eqref{core:bound} into \eqref{eq:physical-response} and
using $\sqrt{a+d_R}\le\sqrt a+\sqrt{d_R}$ for $a\ge0$
gives \eqref{eq:balance} with the additional term
\begin{equation*}
 C(1+r)^{d_g/2}\sqrt{d_R}
 \ \quad\smproofby{(\ref{core:strict}, \ref{eq:power-law-tails})}{\le}\ \quad C\sqrt{\|V_X\||X|}
       (1+r)^{d_g/2}(1+R)^{-(\alpha-D)/2}.
\end{equation*}

For the given $0<p<1/b$, choose $t_*$ as in
\eqref{eq:balance-radius} with $\chi\coloneqq p\vartheta/2$.
If $t_*\ge16+4\ell$, take $r\coloneqq 8\lfloor t_*/8\rfloor$ as before.
Then $1+r\le C(1+R)^p$, so the additional term is at most
$C\sqrt{\|V_X\||X|}(1+R)^{-(\alpha-D-pd_g)/2}$.
All other terms are bounded as in the preceding proof, which also
covers $t_*<16+4\ell$ by the trace-norm bound $2$.
This proves \eqref{eq:strict} for the observation ball.
For general $A$, choose $x_0\in A$ and $\ell\coloneqq\diam(A)$, then use
trace-norm contraction from $B_\ell(x_0)$ to $A$ and
$\dist_1(x_0,X)\ge\dist_1(A,X)$.
Both distance exponents are positive under \eqref{eq:main-exponents}.
\end{proof}

\subsection{General observation regions}\label{sec:extended-regions}

Next, we obtain stability bounds with explicit dependence on the size of
an arbitrary observation region $Y$, including bounds on its growing
neighbourhoods, and then consider local limits.
The general setup of Sections~\ref{sec:cut-comparison}--\ref{sec:iteration}
already provides the reference-energy bound \eqref{core:bound} for any
nonempty $Y$. To convert this into a bound on the joint reduced state,
we assume local energy control and interior agreement with $\mu$ as
specified in \eqref{eq:region-response}, and apply
Lemma~\ref{lem:energy-response}. For single-site $Y$, these additional
estimates follow from Assumption~\ref{ass:local}.

\begin{corollary}[Stability on general observation regions]\label{cor:region-polynomial}
Under the assumptions of Theorem~\ref{thm:main-general}, let
$Y\subseteq\Lambda$ be a nonempty observation region.
Suppose additionally that nonnegative functions $G_Y,\omega_Y$
and, for each $r\in8\mathbb N$, $r\ge8$,
an orthogonal projection $P_{Y,r}$ on $Y_{r+1}$ satisfy
\begin{equation}\label{eq:region-response}
 \begin{aligned}
 I-P_{Y,r}&\le G_Y(r)H_{Y_{r+1}},\\
 \|\tau_{Y_{\lfloor r/2\rfloor}}-\mu_{Y_{\lfloor r/2\rfloor}}\|_1
 &\le\omega_Y(r)\qquad(P_{Y,r}\tau P_{Y,r}=\tau).
 \end{aligned}
\end{equation}
Here the second inequality holds for every density matrix $\tau$ on
$Y_{r+1}$ satisfying the displayed projection condition. Assume also
\begin{equation}\label{eq:region-powers}
 G_Y(r)\le C_g h_g(Y)(1+r)^{d_g},\qquad
 \omega_Y(r)\le C_o h_o(Y)(1+r)^{d_o-\alpha},
\end{equation}
where $h_g(Y),h_o(Y)\ge1$ and $C_g,C_o$ are uniform in $Y$ and the volume.
For $R\coloneqq\dist_1(Y,X)$, $0\le\varepsilon J_0(W),\Eex\le1$, and
$0<\chi<\vartheta/(2b)$, one has
\begin{equation}\label{eq:region-polynomial}
 \begin{aligned}
 \|\sigma_Y-\mu_Y\|_1
 \le{}& C_\chi\bigl(\sqrt{|Y|h_g(Y)}+h_o(Y)\bigr)\\
 &\times\left((1+R)^{-\chi}
       +\bigl(\varepsilon J_0(W)\bigr)^{\vartheta/(2(B+\vartheta))}
       +\Eex^{\vartheta/(2(\vartheta+d_g))}\right).
 \end{aligned}
\end{equation}
Here $b=D+d_g+1$, $B,\vartheta$ are defined in \eqref{eq:main-exponents}, and
$C_\chi$ is independent of $Y$ and the volume.
The same right-hand side also bounds $\|\sigma_{Y_t}-\mu_{Y_t}\|_1$
for $0\le t\le4\lfloor t_*/8\rfloor$ and $16\le t_*<\infty$,
with $t_*$ from \eqref{eq:balance-radius}.
If $V=0$, omit $(1+R)^{-\chi}$ from \eqref{eq:region-polynomial}
and the distance-dependent entry $(1+R)^{2\chi/\vartheta}$ from
\eqref{eq:balance-radius}.
\end{corollary}
\begin{proof}
As in the proof of Theorem~\ref{thm:main-general}, we bound the trace
distance between the reduced states in terms of the local reference energy.
Apply Lemma~\ref{lem:energy-response} to $\sigma$ with
\begin{equation*}
 \Omega=Y_{r+1},\qquad A=Y_{\lfloor r/2\rfloor},\qquad P=P_{Y,r}.
\end{equation*}
The inequalities in \eqref{eq:region-response} verify the assumptions
of Lemma~\ref{lem:energy-response}.
Inserting the energy bound
\eqref{core:bound} of Theorem~\ref{core:theorem} and taking the partial
trace to $Y_t\subseteq Y_{\lfloor r/2\rfloor}$ gives
\begin{equation}\label{eq:region-profile}
 \begin{aligned}
 \|\sigma_{Y_t}-\mu_{Y_t}\|_1
 &\smproofby{\eqref{core:good-response}}{\le}
   \min\{2,\,2\sqrt{G_Y(r)E(Y_{r+1},\sigma)}+\omega_Y(r)\}\\
 &\smproofby{\eqref{core:bound}}{\le}
   \min\{2,\,2\sqrt{G_Y(r)\mathcal E_r}+\omega_Y(r)\},
   \qquad 0\le t\le\lfloor r/2\rfloor,
 \end{aligned}
\end{equation}
for every admissible $r$. We insert the assumed coefficient bounds
\eqref{eq:region-powers} into \eqref{eq:region-profile}.
Using the expression for $\mathcal E_r$ in \eqref{core:bound} and
subadditivity of the square root, we obtain a factor $\sqrt{|Y|h_g(Y)}$
for the three contributions multiplied by $|Y|$ (the exponential term,
$U_q(r)$ and $\varepsilon J_0(W)V_0(r)$), and only $\sqrt{h_g(Y)}$
for the excess-energy term. Moreover,
\begin{equation*}
 \omega_Y(r)\smproofby{\eqref{eq:region-powers}}{\le} C h_o(Y)(1+r)^{d_o-\alpha}
             \le C h_o(Y)(1+r)^{-\vartheta/2},
\end{equation*}
where the second inequality follows from $\alpha-d_o>\vartheta/2$.
Using the same coefficient bounds as in the derivation of
\eqref{eq:balance}, we therefore obtain its right-hand side multiplied
by $\sqrt{|Y|h_g(Y)}+h_o(Y)$, after adjusting the uniform constant.

We now choose $r\coloneqq 8\lfloor t_*/8\rfloor$, with $t_*$ from
\eqref{eq:balance-radius}. For $16\le t_*<\infty$, the verification of
$R\ge8D(1+r)$ when $V\ne0$ and the radius optimization in the proof of
Theorem~\ref{thm:main-general} apply unchanged. No condition involving
$\diam(Y)$ is needed, because the estimate already holds on
$Y_{\lfloor r/2\rfloor}$. This proves \eqref{eq:region-polynomial}
and its stated extension to $Y_t$.

If $t_*<16$, at least one of the error powers in
\eqref{eq:region-polynomial} exceeds $16^{-\vartheta/2}$, so increasing
$C_\chi$ allows the universal trace-distance bound $2$ to conclude.
If $V=0$ and both error parameters vanish, let $r\to\infty$
in \eqref{eq:region-profile} at fixed volume.
\end{proof}

We next pass from finite lattices to limits of local measurements.
In the standard infinite-lattice framework, an interaction is a family
of operators $h_S$ indexed by finite sets $S\subset\mathbb Z^D$.
Its restrictions give the Hamiltonians
$H_{\Lambda_n}\coloneqq\sum_{\varnothing\ne S\subseteq\Lambda_n}h_S$
\cite[Sec.~3.1.1]{NSY2019}.
The result also allows the interaction terms to depend on $n$,
provided the bounds in Theorem~\ref{thm:main-general} are uniform.

With the on-site Hilbert spaces fixed, local convergence of states
$\rho^{(n)}$ means
$\|\rho^{(n)}_A-\rho^\infty_A\|_1\to0$ for every fixed finite $A\subseteq\Lambda_n$. In finite dimension, this is equivalent
to convergence of all expectations on $A$.
Since each fixed $A$ fits in a ball, Theorem~\ref{thm:main-general}
passes to these limits without the additional assumptions of
Corollary~\ref{cor:region-polynomial}.

\begin{corollary}[Local limits]\label{cor:local-limits}
Assign a finite-dimensional Hilbert space $\mathcal H_x$ to each site
$x\in\mathbb Z^D$, independently of $n$. Let $\Lambda_n\subseteq\mathbb Z^D$ be a family of finite regions with
$\Lambda_n\subseteq\Lambda_{n+1}$ for all $n$ and $\bigcup_n\Lambda_n=\mathbb Z^D$.
On $\Lambda_n$, let $K_n\coloneqq H_n+V_n+\varepsilon_nW_n$ and the reference
state $\mu^{(n)}$ satisfy the hypotheses of
Theorem~\ref{thm:main-general}, with common exponents and bounds entering
Theorem~\ref{thm:main-general} uniform in $n$.
Let $X_n$ anchor $V_n$, and let $\sigma^{(n)}$ be a density matrix satisfying
\begin{equation*}
 \Tr[K_n\sigma^{(n)}]\le E_0(K_n)+E_{\mathrm{ex},n},
 \qquad E_{\mathrm{ex},n}\ge0.
\end{equation*}
Suppose $\mu^{(n)}\to\mu^\infty$ and $\sigma^{(n)}\to\sigma^\infty$
locally. For a fixed finite nonempty $A$, assume
$\dist_1(A,X_n)\ge R\ge0$ for all sufficiently large $n$,
$\sup_n\varepsilon_nJ_0(W_n)\le1$, and
$E_{\mathrm{ex},n}\le\Eex\le1$. Then, for
$0<\chi<\vartheta/(2(D+d_g+1))$,
\begin{equation}\label{eq:local-limit}
 \|\sigma^\infty_A-\mu^\infty_A\|_1
 \le C_{\diam(A),\chi}\left((1+R)^{-\chi}
       +\bigl(\sup_n\varepsilon_nJ_0(W_n)\bigr)^{\vartheta/(2(B+\vartheta))}
       +\Eex^{\vartheta/(2(\vartheta+d_g))}\right).
\end{equation}
Here $B,\vartheta$ are defined in \eqref{eq:main-exponents}, and the
constant has the dependencies stated in Theorem~\ref{thm:main-general}.
If $V_n=0$ for every $n$, omit the distance term.
In particular, the limits coincide on all local
observables if $\dist_1(A,X_n)\to\infty$ for every finite $A$,
$\varepsilon_nJ_0(W_n)\to0$, and $E_{\mathrm{ex},n}\to0$.
For this conclusion, the distance condition can be replaced by $\|V_n\|\to0$.
\end{corollary}
\begin{proof}
Fix $x_0\in A$ and $\ell\coloneqq\diam(A)$. For all sufficiently large $n$,
$A\subseteq\Lambda_n$ and $A\subseteq B_\ell(x_0)$, with the ball
restricted to $\Lambda_n$ as before.

First apply Theorem~\ref{thm:main-general} on this ball and use
trace-norm contractivity under partial trace to $A$.
Since $\dist_1(x_0,X_n)\ge\dist_1(A,X_n)\ge R$, the assumed error
bounds give \eqref{eq:local-limit} with $\sigma_A^{(n)},\mu_A^{(n)}$ and constant independent of $n$ on the right.

Next pass to the local limits. The triangle inequality gives
\begin{equation*}
 \|\sigma_A^\infty-\mu_A^\infty\|_1
 \le \|\sigma_A^\infty-\sigma_A^{(n)}\|_1
    +\|\sigma_A^{(n)}-\mu_A^{(n)}\|_1
    +\|\mu_A^{(n)}-\mu_A^\infty\|_1.
\end{equation*}
The first and last terms tend to zero by local convergence.
The bound just proved for the middle term therefore yields
\eqref{eq:local-limit}.

For the final claim, use the same finite-volume estimate with
$\dist_1(A,X_n)$, $\varepsilon_nJ_0(W_n)$ and $E_{\mathrm{ex},n}$
instead of their uniform bounds. Its right-hand side tends to zero,
so $\sigma^\infty_A=\mu^\infty_A$ for every finite $A$.
For this alternative, set $\widetilde K_n\coloneqq H_n+\varepsilon_nW_n$.
The variational principle gives
\begin{equation*}
 \Tr[\widetilde K_n\sigma^{(n)}]
 \le E_0(\widetilde K_n)+E_{\mathrm{ex},n}+2\|V_n\|.
\end{equation*}
Apply the $V=0$ case of Theorem~\ref{thm:main-general} with excess energy
$E_{\mathrm{ex},n}+2\|V_n\|\to0$ to obtain the same conclusion.
\end{proof}

\subsection{Proof of Theorem II}
\label{ex:circuit-criterion}

In this section, we prove Theorem~\ref{thm:product-circuit}.
Let $\sigma$ be a state with excess energy at most $\Eex$ for the
perturbed Hamiltonian $K=H+V_X+\varepsilon W$, as in \eqref{eq:excess-energy}.
In the proof of
Theorem~\ref{thm:main-general}, we bounded the local trace distance by
the energy of the original state $\sigma$ with respect to the
unperturbed Hamiltonian restricted to a neighbourhood of the observation
region, then estimated that energy by state replacement.
The finite-depth circuit $U$ satisfies $U^*\mu U=\Pi_\Lambda$ and
$U^*HU=H_0$ with $H_0$ as in \eqref{eq:product-reference}
(stronger than Assump.~\ref{ass:inverse}).
We therefore set $\tau\coloneqq U^*\sigma U$ and estimate its energy
with respect to local restrictions of $H_0$.
Let $a\ge0$ bound the causal radii of $U$
and $U^*$. We fix $a$ for the circuit and choose $r$ later to balance the
errors in the energy estimate. Using the enlargement $A_a$ defined in
Section~\ref{sec:setting}, the following Lemma~\ref{lem:circuit-transfer} gives
\begin{equation*}
 \|\sigma_A-\mu_A\|_1
 \le\|\tau_{A_a}-\Pi_{A_a}\|_1,
\end{equation*}
and controls the transformed perturbations. It is also used in
Corollary~\ref{cor:weak-circuit}.

\begin{lemma}[Transfer under a local circuit]\label{lem:circuit-transfer}
Let $\Lambda$ be a finite set of sites equipped with a metric $\dist$.
For $a\ge0$, write
$S_a\coloneqq\{i\in\Lambda:\dist(i,S)\le a\}$ and
$B_a(i)\coloneqq\{i\}_a$. Choose $v_a\ge\max_{i\in\Lambda}|B_a(i)|$.
On subsets of $\mathbb Z^D$ with the $\ell^1$ distance, one may take
$v_a=|B_a^{\mathbb Z^D}(0)|$, the volume of the full lattice ball.
For a unitary $U$, assume $a$ bounds the causal radii of both $U$ and $U^*$, meaning
$UO_SU^*,U^*O_SU\in\mathcal A_{S_a}$ for every $O_S\in\mathcal A_S$.
Given a Hamiltonian $H_0$ and a reference state $\mu_0$, put
$H\coloneqq UH_0U^*$ and $\mu\coloneqq U\mu_0U^*$. Let $V_X=V_X^*\in\mathcal A_X$
and let $W\coloneqq\sum_Sw_S$ be a self-adjoint interaction with $J_0(W)<\infty$.
For $\varepsilon\ge0$, set
\begin{equation*}
 K\coloneqq H+V_X+\varepsilon W,\qquad
 K_0\coloneqq U^*KU=H_0+U^*V_XU+\varepsilon U^*WU.
\end{equation*}
A direct consequence of the assumptions on $U$ and $U^*$ is that
$U^*w_SU$ is supported in $S_a$ and $U^*V_XU$ in $X_a$, with
$\|U^*V_XU\|=\|V_X\|$ and $J_0(U^*WU)\le v_aJ_0(W)$.
For every state $\sigma$, define $\tau\coloneqq U^*\sigma U$. Then, for every observation region $A$,
\begin{equation}\label{eq:circuit-transfer-state}
 \|\sigma_A-\mu_A\|_1
 \le\|\tau_{A_a}-(\mu_0)_{A_a}\|_1.
\end{equation}
\end{lemma}
\begin{proof}
Before bounding the trace distance, we prove
$J_0(U^*WU)\le v_aJ_0(W)$.
Define $\widehat w_T\coloneqq\sum_{S:\,S_a=T}U^*w_SU$.
For a fixed site $i$, the condition $i\in S_a$ implies
$S\cap B_a(i)\ne\varnothing$. The triangle inequality and
unitary invariance of the operator norm therefore give
\begin{equation*}
 \begin{aligned}
 \sum_{T\ni i}\|\widehat w_T\|\le\sum_{S:\,i\in S_a}\|w_S\|\le\sum_{j\in B_a(i)}\sum_{S\ni j}\|w_S\|\smproofby{\eqref{eq:interaction}}{\le} |B_a(i)|J_0(W)\le v_aJ_0(W).
 \end{aligned}
\end{equation*}
Taking the supremum over $i$ proves the local-strength bound.

To bound the trace distance, take $O_A\in\mathcal A_A$ with
$\|O_A\|\le1$. Cyclicity of the trace gives
\begin{equation*}
 \Tr\bigl[(\sigma-\mu)O_A\bigr]
 =\Tr\bigl[(\tau-\mu_0)U^*O_AU\bigr].
\end{equation*}
Since $U^*O_AU$ is supported in $A_a$ and has norm at most one,
trace-norm duality implies
\begin{equation*}
 \left|\Tr\bigl[(\sigma-\mu)O_A\bigr]\right|
 \le\|\tau_{A_a}-(\mu_0)_{A_a}\|_1.
\end{equation*}
Taking the supremum over $O_A$ proves \eqref{eq:circuit-transfer-state}.
\end{proof}

In the next step, we bound the trace distance to the product state by local energy
using Lemma~\ref{lem:energy-response}. Exact resetting preserves the
distant perturbation and bounds the boundary cost with a coefficient
independent of the enlargement radius. Theorem~\ref{core:theorem} then
bounds the local energy, and choosing the radius gives the stated powers.

\begin{proof}[Proof of Theorem~\ref{thm:product-circuit}]
\emph{Reduction to local energy.}
Apply Lemma~\ref{lem:circuit-transfer} with $\mu_0=\Pi_\Lambda$,
and set $Y\coloneqq A_a$ and $\tau\coloneqq U^*\sigma U$.
Recall that $E_0(K)=\min\operatorname{spec}K$ is the ground-state energy of $K$.
Since $K_0=U^*KU$, invariance of the trace and spectrum under unitary conjugation gives
\begin{equation*}
 \Tr[K_0\tau]=\Tr[U^*K\sigma U]=\Tr[K\sigma],\qquad
 E_0(K_0)=E_0(K).
\end{equation*}
Thus $\tau$ has excess energy at most $\Eex$ for
$K_0=H_0+U^*V_XU+\varepsilon U^*WU$.
Throughout this proof, local energies refer to $H_0$,
$E(\Omega,\rho)\coloneqq\Tr[(H_0)_\Omega\rho]$. Put $Q_i\coloneqq I-\ketbra{0_i}{0_i}$.
For every region $\Omega$, the on-site projections $Q_i$ commute and
$\Pi_\Omega=\prod_{i\in\Omega}(I-Q_i)$. In their joint eigenbasis, the first
inequality below is Boole's inequality (the union bound)
\cite[Sec.~6.2.1, Eq.~(6.2)]{PishroNik2014}.
The second follows from $k_S\ge0$ in \eqref{eq:product-reference}:
\begin{equation}\label{eq:product-projection-energy}
 I-\Pi_\Omega\le\sum_{i\in\Omega}Q_i
                  \smproofby{\eqref{eq:product-reference}}{\le}\Delta^{-1}(H_0)_\Omega.
\end{equation}
For $r\in8\mathbb N$, $r\ge8$, set $\Omega\coloneqq Y_{r+1}$, the neighbourhood
obtained by enlarging $Y=A_a$ by distance $r+1$.
Every state in the range of $\Pi_\Omega$ has marginal $\Pi_Y$ on $Y$.
Lemma~\ref{lem:energy-response} therefore applies with $P=\Pi_\Omega$,
$G=\Delta^{-1}$ and $\omega=0$. Together with
\eqref{eq:circuit-transfer-state}, it gives
\begin{equation}\label{eq:product-energy-response}
 \|\sigma_A-\mu_A\|_1
 \smproofby{\eqref{eq:circuit-transfer-state}}{\le}\|\tau_Y-\Pi_Y\|_1
 \smproofby{\eqref{core:good-response}}{\le}2\sqrt{E(Y_{r+1},\tau)/\Delta}.
\end{equation}
It remains to bound the energy of $\tau$ with respect to $H_0$
restricted to $Y_{r+1}$.

\emph{Exact replacement and the boundary energy.}
For an integer $L\ge r$, take $Z\coloneqq Z_L(Y)$ and $F_t\coloneqq F_{L,t}(Y)$
from \eqref{core:cube-collar}. By the decay assumption on $H_0$, we take $f_H(n)\coloneqq g_{H_0}(1+n)^{-\alpha}$
in \eqref{core:pair}. Write $k\coloneqq(k_S)_S$ for the interaction terms in
\eqref{eq:product-reference} with local strength $J_0(k)=\sup_{i\in\Lambda}\sum_{S\ni i}\|k_S\|$
as in \eqref{eq:interaction}.
To apply the iteration in the proof of Theorem~\ref{core:theorem}, we first
prove the following bound on the energy change under the reset
$\Sigma_Z\rho\coloneqq\Pi_Z\otimes\Tr_Z[\rho]$. For every state $\rho$, if $V_X=0$
or $Z\cap X_a=\varnothing$, we claim that
\begin{equation}\label{eq:product-cut-comparison}
 \begin{split}
 \Tr\bigl[K_0(\Sigma_Z\rho-\rho)\bigr]
 \le {}&-E(Z,\rho)+\frac{J_0(k)}{\Delta}E(F_r,\rho)\\
 &+C|Y|(1+L)^{D-1}\Phi_{f_H}(r)+2\varepsilon J_0(U^*WU)|Z|.
 \end{split}
\end{equation}

The first term on the right-hand side of \eqref{eq:product-cut-comparison}
is $-E(Z,\rho)$ because $(H_0)_Z$ has expectation $E(Z,\rho)$ before the
reset and zero afterwards by \eqref{eq:product-reference}. Terms
supported in $Z^{\mathrm c}$ retain their expectations. This accounts for
$\mathcal A,\mathcal B$ and the one-sided terms in $\mathcal C,\mathcal D$
of \eqref{core:complete-partition}.

For the second term, consider the short crossing supports in $\mathcal C$.
For each such $S$, the triangle inequality gives $S\subset F_{r/4}\subset F_r$.
Since $k_S\Pi_S=0$ and $k_S\ge0$, \eqref{eq:product-projection-energy} gives
$k_S\le\|k_S\|(I-\Pi_S)\le\|k_S\|\sum_{j\in S}Q_j$. Only sites $j\notin Z$
contribute after resetting. Dropping the nonnegative input energies and
summing first over supports containing $j$ yields
\begin{equation*}
 \sum_{\substack{S\cap Z\ne\varnothing,\ S\cap Z^{\mathrm c}\ne\varnothing\\
                  \diam S<r/4}}\Tr\bigl[k_S(\Sigma_Z\rho-\rho)\bigr]
 \le J_0(k)\sum_{j\in F_r}\Tr[Q_j\rho]
 \,\smproofby{\eqref{eq:product-projection-energy}}{\le}\,\frac{J_0(k)}{\Delta}E(F_r,\rho).
\end{equation*}
For the third term, each long crossing support $S$ in $\mathcal D\cup\mathcal E$
has energy increase at most $\|k_S\|$. Summing these norms as in
\eqref{core:long-layer-energy}--\eqref{core:crossing-energy} gives
$C|Y|(1+L)^{D-1}\Phi_{f_H}(r)$.

For the fourth term, only interaction terms of $U^*WU$ whose supports
intersect $Z$ can change in expectation, each by at most twice its norm.
Summing over sites in $Z$ and multiplying by $\varepsilon$ gives
$2\varepsilon J_0(U^*WU)|Z|$. When $V_X\ne0$, its transform
$U^*V_XU$ is supported in $X_a\subseteq Z^{\mathrm c}$, so its expectation
is unchanged. This proves \eqref{eq:product-cut-comparison}.

\emph{The local energy bound.}
Put $R_a\coloneqq\dist_1(Y,X_a)$ when $V_X\ne0$. For $r\in8\mathbb N$ with
$R_a\ge8D(1+r)$, applying \eqref{eq:product-cut-comparison} to $\rho=\tau$ on the nested
regions and summing as in \eqref{core:iterated-energy} gives
\begin{equation}\label{eq:product-local-energy}
 E(Y_{r+1},\tau)\le C|Y|\left((1\!+\!R_a)^D e^{-cR_a/(1+r)}
 \!+(\!1+r)^{2D-\alpha}\!+\!\varepsilon J_0(U^*WU)(1\!+\!r)^D\right)+\Eex .
\end{equation}
By positivity, $E(Z,\rho)\ge E(Z\setminus F_r,\rho)$, so
\eqref{eq:product-cut-comparison} gives the bound \eqref{core:total-cut} with
$A(r)\coloneqq\max\{1,J_0(k)/\Delta\}$, $q\coloneqq\Phi_{f_H}$ and $d_R\coloneqq 0$.
Since $A(r)$ is independent of $r$, \eqref{eq:power-law-tails} and
\eqref{core:accumulated} give $U_q(r)\le C(1+r)^{2D-\alpha}$ and
$V_0(r)\le C(1+r)^D$. For $V_X=0$ the iteration continues
through $Z=\Lambda$, where the reset removes all reference energy.
Then \eqref{eq:product-local-energy} holds at every allowed $r$ with
the exponential term omitted.

\emph{Choice of radius and conclusion.}
Write $\beta\coloneqq\alpha-2D>0$. Substitution into \eqref{eq:product-energy-response}
will give
\begin{equation}\label{eq:product-radius-bound}
 \|\sigma_A-\mu_A\|_1\le C_\chi\sqrt{|Y|}\left((1+R_a)^{-\chi}
 +\bigl(\varepsilon J_0(U^*WU)\bigr)^{\beta/(2(\alpha-D))}\right)
 +2\sqrt{\Eex/\Delta},
\end{equation}
with the distance term omitted for $V_X=0$. As in \eqref{eq:balance-radius},
balance the tail against the weak error and impose the distance constraint by setting
\begin{equation*}
 t_*\coloneqq\min\left\{\frac{(1+R_a)^{2\chi/\beta}}{16D},
             \bigl(\varepsilon J_0(U^*WU)\bigr)^{-1/(\alpha-D)}\right\}.
\end{equation*}
If $V_X=0$, set $t_*\coloneqq\bigl(\varepsilon J_0(U^*WU)\bigr)^{-1/(\alpha-D)}$.
In both cases we use $0^{-1/(\alpha-D)}\coloneqq\infty$.
As in the proof following \eqref{eq:balance-radius}, use the trace-distance
bound $2$ for $t_*<16$ and set $r\coloneqq 8\lfloor t_*/8\rfloor$ for $16\le t_*<\infty$.
In the latter case, $\varepsilon J_0(U^*WU)t_*^{\alpha-D}\le1$ bounds the
two algebraic terms in \eqref{eq:product-local-energy} by $Ct_*^{-\beta}$.
For $V_X\ne0$, $8D(1+r)+1\le16Dt_*\le1+R_a$ gives the required separation.
Since $2\chi/\beta<1$, the same exponential estimate gives
$(1+R_a)^D e^{-cR_a/(1+r)}\le C_\chi(1+R_a)^{-2\chi}$.
Inserting these bounds into \eqref{eq:product-energy-response} gives
\eqref{eq:product-radius-bound}. For $t_*=\infty$, letting $r\to\infty$ in
\eqref{eq:product-local-energy} gives $E(\Lambda,\tau)\le\Eex$.

Finally, $Y=A_a$ gives $|Y|\le v_a|A|$, Lemma~\ref{lem:circuit-transfer}
gives $J_0(U^*WU)\le v_aJ_0(W)$, and the triangle inequality gives
$1+R\le(1+2a)(1+R_a)$ for $V_X\ne0$. Inserting these bounds into
\eqref{eq:product-radius-bound} proves \eqref{ex:circuit-size}.
\end{proof}

\section{\texorpdfstring{Proof of the weak-coupling refinement (Thm.~\ref{thm:weak-parent})}{Proof of the weak-coupling refinement (Thm. III)}}
\label{sec:weak-parent}

Under the row-sum and decay bounds \eqref{eq:weak-parent-inputs}, we prove
\eqref{eq:weak-parent-fixed} on any finite metric space. For fixed $X$ the
distance term is proportional to $(1+\dist(A,X))^{-\alpha}$, independently of
$\|V_X\|$. The bound is linear in $\varepsilon J_0(W)/\Delta$ and grows as
$\sqrt{\Eex/\Delta}$ with the excess energy. Section~\ref{sec:weak-consequences}
derives the bound uniform in $|X|$ on lattices and extends the estimates
to local circuit transforms.

Put $Q_i\coloneqq I-\Pi_{\{i\}}$ and $a_i\coloneqq\sqrt{\Tr[Q_i\sigma]}$. Since $\Pi_A$
has rank one on $A$, Lemma~\ref{lem:energy-response} with $P=\Pi_A$
and $\omega=0$, followed by \eqref{eq:product-projection-energy}, gives
\begin{equation}\label{eq:weak-trace-amplitudes}
 \|\sigma_A-\Pi_A\|_1\smproofby{\eqref{eq:projection-response}}{\le} 2\sqrt{1-\Tr[\Pi_A\sigma_A]}
 \quad\smproofby{\eqref{eq:product-projection-energy}}{\le}\quad 2\left(\sum_{i\in A}a_i^2\right)^{1/2}.
\end{equation}
We therefore estimate $a_i$ directly for each $i\notin X$.

\subsection{Three estimates for the weak-interaction proof}\label{sec:weak-tools}

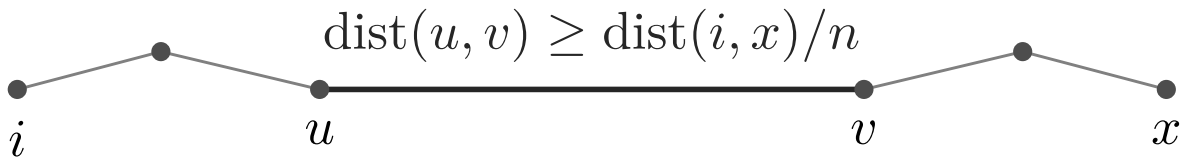
\begin{figure}[!htbp]
\centering
\begin{tikzpicture}[paperfigure]
 \coordinate (i) at (0,0);
 \coordinate (left) at (.95,.25);
 \coordinate (u) at (2,0);
 \coordinate (v) at (5.6,0);
 \coordinate (right) at (6.65,.25);
 \coordinate (x) at (7.6,0);
 \draw[black!50] (i)--(left)--(u) (v)--(right)--(x);
 \draw[black!85,line width=1.05pt] (u)--(v)
   node[midway,above=1pt] {$\dist(u,v)\ge\dist(i,x)/n$};
 \foreach \site in {i,left,u,v,right,x}
   \fill[black!70] (\site) circle (1.8pt);
 \foreach \site in {i,u,v,x}
   \node[below=2pt] at (\site) {$\site$};
\end{tikzpicture}
\vspace*{-2ex}
\caption{A long step on an $n$-step path from $i$ to $x$ in the proof of \eqref{eq:weak-parent-path}.}
\label{fig:weak-block}
\end{figure}

In this section, we start introducing the main three tools needed for the weak-interaction proof.
Lemma~\ref{lem:weak-deletion} compares energies after replacing the state at
$i\notin X$ by its on-site ground state, then uses this comparison with site
$i$ deleted to bound $Q_i(K-E_0(K))Q_i$ from below.
Where this lower bound is positive on the range of $Q_i$,
Lemma~\ref{lem:weak-amplitude} combines it with an estimate on
$Q_iK(I-Q_i)$ to bound $a_i=\sqrt{\Tr[Q_i\sigma]}$.
With $T\coloneqq\mathbf{C}/\Delta$ and $\mathbf{C}$ defined just before \eqref{eq:weak-parent-inputs},
Lemma~\ref{lem:weak-series} shows that the off-diagonal entries of $(I-T)^{-2}$
retain the decay exponent $\alpha$ of the interaction (Fig.~\ref{fig:weak-block}).

\begin{lemma}\label{lem:weak-deletion}
Under the Hamiltonian and state assumptions of Theorem~\ref{thm:weak-parent},
let $\mathbf{C}$ be the coupling matrix defined just before
\eqref{eq:weak-parent-inputs}, and set
$T\coloneqq\mathbf{C}/\Delta$ and $\mathbf q\coloneqq(\Tr[Q_i\sigma])_{i\in\Lambda}$.
Write $\mathbf1_X\coloneqq(\mathbf1_{\{i\in X\}})_{i\in\Lambda}$ for the
indicator vector of $X$ and $\mathbf1\coloneqq\mathbf1_\Lambda$. Then, componentwise,
\begin{equation}\label{eq:weak-parent-resolvent}
 \mathbf q\le (I-T)^{-1}\mathbf1_X
                +\frac{2\varepsilon J_0(W)+\Eex}{\Delta(1-\kappa)}\mathbf1.
\end{equation}
For every $i\notin X$,
\begin{equation}\label{eq:weak-parent-block}
 Q_i(K-E_0(K))Q_i\ge
       \left(\Delta\left(1-\bigl((I-T)^{-1}\mathbf1_X\bigr)_i\right)
       -\frac{2\varepsilon J_0(W)}{1-\kappa}\right)Q_i.
\end{equation}
\end{lemma}
\begin{proof}
Fix $i\notin X$ and let $\eta$ be any state on $\Lambda\setminus\{i\}$.
Since $k_S\ge0$ and $k_S\Pi_S=0$, \eqref{eq:product-projection-energy}
gives $k_S\le\|k_S\|\sum_{j\in S}Q_j$. Summing over $S\ni i$ and using
$C_{ij}=\sum_{S\supseteq\{i,j\}}\|k_S\|$ for $j\ne i$ gives
\begin{equation*}
 \sum_{S\ni i}\Tr\!\left[k_S(\Pi_{\{i\}}\otimes\eta)\right]
 \le\sum_{j\ne i}C_{ij}\Tr[Q_j\eta].
\end{equation*}

To prove \eqref{eq:weak-parent-resolvent}, take $\eta\coloneqq\Tr_i[\sigma]$.
Replacing $\sigma$ by $\Pi_{\{i\}}\otimes\eta$ sets the expectation of
$\Delta Q_i$ to zero and preserves the marginal outside $i$, hence also
the expectation of $V_X$.
Each $w_S$ with $i\in S$ changes in expectation by at most
$2\|w_S\|$. The preceding estimate, positivity of the input $k_S$ energies
and \eqref{eq:excess-energy} therefore give
\begin{equation*}
 -\Eex\smproofby{\eqref{eq:excess-energy}}{\le}\Tr\!\left[K(\Pi_{\{i\}}\otimes\eta-\sigma)\right]
 \le-\Delta q_i+\sum_j C_{ij}q_j+2\varepsilon J_0(W).
\end{equation*}
Rearranging and dividing by $\Delta$ gives
$\bigl((I-T)\mathbf q\bigr)_i\le(2\varepsilon J_0(W)+\Eex)/\Delta$ for $i\notin X$.
For $i\in X$, we have $\bigl((I-T)\mathbf q\bigr)_i\le q_i\le1$ since $T\mathbf q\ge0$.
Combining the two bounds gives
\[
 (I-T)\mathbf q\le\mathbf1_X+
 \frac{2\varepsilon J_0(W)+\Eex}{\Delta}\mathbf1.
\]
Applying $(I-T)^{-1}=\sum_{n\ge0}T^n$ gives \eqref{eq:weak-parent-resolvent},
since by \eqref{eq:weak-parent-inputs} this inverse is entrywise nonnegative
with row sums at most $(1-\kappa)^{-1}$.

To prove \eqref{eq:weak-parent-block},  take $\eta$ to be a ground state of the Hamiltonian with site $i$ deleted,
\begin{equation*}
 L_i\coloneqq\Delta\sum_{j\ne i}Q_j+\sum_{S\not\ni i}k_S+V_X
       +\varepsilon\sum_{S\not\ni i}w_S,\qquad E_i\coloneqq E_0(L_i).
\end{equation*}
Apply \eqref{eq:weak-parent-resolvent} to $\eta$ with $\Eex=0$.
Deleting site $i$ can only decrease $J_0(W)$ and the entries of $T$.
Each entry of $T^n$ is a sum of products of nonnegative entries, so
deletion can only decrease the sum $\sum_{n\ge0}T^n=(I-T)^{-1}$ on
$\Lambda\setminus\{i\}$. Thus the original right-hand side of
\eqref{eq:weak-parent-resolvent} with $\Eex=0$ bounds $\Tr[Q_j\eta]$
for every $j\ne i$. Since $K\ge E_0(K)I$, taking the expectation in
$\Pi_{\{i\}}\otimes\eta$ gives $E_0(K)\le\Tr[K(\Pi_{\{i\}}\otimes\eta)]$
(variational principle, see \cite[Sec.~5, Eq.~(5.13)]{Zwiebach2013Wave}).
The bound above on the
$k_S$ terms and $\varepsilon\sum_{S\ni i}\|w_S\|\le\varepsilon J_0(W)$
give the first inequality below.
\begin{equation*}
 \begin{aligned}
 E_0(K)-E_i
 &\le \sum_{j\ne i}C_{ij}\Tr[Q_j\eta]+\varepsilon J_0(W)\smproofby{\eqref{eq:weak-parent-resolvent}}{\le}\Delta\bigl((I-T)^{-1}\mathbf1_X\bigr)_i
       +\frac{2\kappa\varepsilon J_0(W)}{1-\kappa}+\varepsilon J_0(W).
 \end{aligned}
\end{equation*}
The second inequality uses $T(I-T)^{-1}=(I-T)^{-1}-I$,
$(\mathbf1_X)_i=0$ and $\sum_j C_{ij}\le\kappa\Delta$.
Since $L_i\ge E_i I$, $k_S\ge0$ and
$\|\varepsilon\sum_{S\ni i}w_S\|\le\varepsilon J_0(W)$, we have
\begin{equation*}
 Q_i(K-E_0(K))Q_i
 \ge\bigl(\Delta-(E_0(K)-E_i)-\varepsilon J_0(W)\bigr)Q_i.
\end{equation*}
Inserting the upper bound on $E_0(K)-E_i$ proves \eqref{eq:weak-parent-block}.
\end{proof}

For any density matrix $\sigma$, the next lemma bounds $\sqrt{\Tr[Q\sigma]}$
using the off-diagonal operator $QB(I-Q)$ and a lower bound on $QBQ$.

\begin{lemma}[Excitation amplitudes from block positivity]
\label{lem:weak-amplitude}
Let $B\ge0$ be a matrix acting on a finite-dimensional Hilbert space, and let $Q$
be an orthogonal projection such that $QBQ\ge dQ$ for some $d>0$.
Suppose a state $\sigma$ satisfies $\Tr[B\sigma]\le \Eex$ for $\Eex\ge0$.
For any unit purification $\Psi$ of $\sigma$, with system operators acting
trivially on the purifying space, we have
\begin{equation}\label{eq:weak-parent-amplitude}
 \|Q\Psi\|\le\frac{\|QB(I-Q)\Psi\|}{d}+\sqrt{\frac{\Eex}{d}}.
\end{equation}
\end{lemma}
\begin{proof}
Set $x\coloneqq\langle Q\Psi,BQ\Psi\rangle\ge d\|Q\Psi\|^2$.
We have
$x=\langle Q\Psi,B\Psi\rangle-\langle Q\Psi,QB(I-Q)\Psi\rangle$, since $Q^2=Q=Q^*$.
Cauchy--Schwarz gives
$|\langle Q\Psi,B\Psi\rangle|=|\langle B^{1/2}Q\Psi,B^{1/2}\Psi\rangle|\le\sqrt{x\Tr[B\sigma]}\le\sqrt{x\Eex}$. Thus
\begin{equation*}
 x\le\sqrt{x\Eex}+\|Q\Psi\|\,\|QB(I-Q)\Psi\|\le\sqrt{x}\left(\sqrt{\Eex}+\frac{\|QB(I-Q)\Psi\|}{\sqrt d}\right).
\end{equation*}
If $x=0$, then $Q\Psi=0$. Otherwise divide by $\sqrt{x}$ and use
$\sqrt d\,\|Q\Psi\|\le\sqrt{x}$ to obtain \eqref{eq:weak-parent-amplitude}.
\end{proof}

The following lemma bounds the off-diagonal entries of $(I-T)^{-2}$ with the
same spatial decay exponent $\alpha$ as the entries of $T$.

\begin{lemma}\label{lem:weak-series}
Let $(\Lambda,\dist)$ be a finite metric space and let
$T\coloneqq(T_{ix})_{i,x\in\Lambda}$ be a symmetric matrix with nonnegative entries.
Suppose its row sums are at most $\kappa$, where
$0\le\kappa<1$, and
$T_{ix}\le\gamma(1+\dist(i,x))^{-\alpha}$ for $i\ne x$, where
$\alpha>0$ and $\gamma\ge0$. If $\kappa>0$, then for $n\ge1$ and
$i\ne x$,
\begin{equation}\label{eq:weak-parent-path}
 (T^n)_{ix}\le\gamma n^{\alpha+1}\kappa^{n-1}
                              (1+\dist(i,x))^{-\alpha}.
\end{equation}
Consequently, for distinct $i,x$,
\begin{equation}\label{eq:weak-series-decay}
 \bigl((I-T)^{-2}\bigr)_{ix}
 \le C_{\alpha,\kappa}\gamma(1+\dist(i,x))^{-\alpha}.
\end{equation}
For $\kappa=0$, $T=0$ and \eqref{eq:weak-series-decay} also holds.
\end{lemma}
\begin{proof}
Fix $i\ne x$, $n\ge1$ and $0<\kappa<1$. By the triangle inequality, every
path of $n$ steps from $i$ to $x$ has a step $u\to v$ of length at least
$\dist(i,x)/n$ (Fig.~\ref{fig:weak-block}).
For this step, $T_{uv}\le\gamma n^\alpha(1+\dist(i,x))^{-\alpha}$.
All path weights are nonnegative, so summing over its possible positions $m$ gives
\begin{equation*}
 (T^n)_{ix}
 \le \gamma n^\alpha(1\!+\!\dist(i,x))^{-\alpha}\!\!\sum_{m=1}^n\!
 \Bigl(\sum_u(T^{m-1})_{iu}\Bigr)\!\Bigl(\sum_v(T^{n-m})_{vx}\Bigr)
 \le \gamma n^{\alpha+1}\kappa^{n-1}(1\!+\!\dist(i,x))^{-\alpha}.
\end{equation*}
The last inequality uses the row and column sums of $T^k$, both bounded by
$\kappa^k$ since $T\mathbf1\le\kappa\mathbf1$ and $T$ is symmetric.
This proves \eqref{eq:weak-parent-path}.

For \eqref{eq:weak-series-decay}, square the convergent Neumann series to
obtain $(I-T)^{-2}=\sum_{n\ge0}(n+1)T^n$. Since $i\ne x$, the $n=0$
term vanishes in the $ix$ entry. Applying \eqref{eq:weak-parent-path}
termwise gives the claim with
$C_{\alpha,\kappa}\coloneqq\sum_{n\ge1}(n+1)n^{\alpha+1}\kappa^{n-1}<\infty$.
If $\kappa=0$, then $T=0$.
\end{proof}

\subsection{\texorpdfstring{Completion of the proof}{Completion of the proof}}\label{sec:weak-proof}
\begin{proof}[Proof of Theorem~\ref{thm:weak-parent}]
By \eqref{eq:weak-trace-amplitudes}, we bound
$a_i=\sqrt{\Tr[Q_i\sigma]}$ for $i\in A$. Choose a purification $\Psi$
of $\sigma$, so $a_i=\|Q_i\Psi\|$. Set $P_i\coloneqq I-Q_i$ and
$B\coloneqq K-E_0(K)I\ge0$. By \eqref{eq:excess-energy}, $\Tr[B\sigma]\le\Eex$.

We start with a first bound in $a_i$: Let $T\coloneqq\mathbf{C}/\Delta$ as in Lemma~\ref{lem:weak-deletion}. For $i\notin X$,
let $d_i\coloneqq\Delta(1-\bigl((I-T)^{-1}\mathbf1_X\bigr)_i)-2\varepsilon J_0(W)/(1-\kappa)$ be the coefficient of $Q_i$ in \eqref{eq:weak-parent-block},
so that $Q_iBQ_i\ge d_iQ_i$ and $d_i\le\Delta$. If $d_i>0$, apply
Lemma~\ref{lem:weak-amplitude} with $Q=Q_i$ and multiply
\eqref{eq:weak-parent-amplitude} by $d_i$ to obtain
$d_i a_i\le\|Q_iBP_i\Psi\|+\sqrt{\Delta\Eex}$.
This also holds for $d_i\le0$, since then $d_i a_i\le0$.
Using $a_i\le1$, add $(\Delta-d_i)a_i\le\Delta-d_i$ to this inequality.
Dividing by $\Delta$ and substituting $d_i$ from \eqref{eq:weak-parent-block} gives
\begin{equation*}
 a_i\le\frac{\|Q_iBP_i\Psi\|}{\Delta}
      +\bigl((I-T)^{-1}\mathbf1_X\bigr)_i
      +\frac{2\varepsilon J_0(W)}{(1-\kappa)\Delta}
      +\sqrt{\frac{\Eex}{\Delta}}.
\end{equation*}

We next bound the first term, $\|Q_iBP_i\Psi\|/\Delta$.
For $i\notin X$, the terms supported away from $i$, including $V_X$,
commute with $P_i$, as does $\Delta\sum_jQ_j$. Since $Q_iP_i=0$,
only $k_S$ and $\varepsilon w_S$ with $i\in S$ can contribute.
Since each $k_S$ in \eqref{eq:product-reference} satisfies $k_S\Pi_S=0$,
we have $k_{\{i\}}P_i=0$ for the on-site term and
$k_SP_i\Pi_{S\setminus\{i\}}=0$ for every larger support $S$ containing $i$.
Thus \eqref{eq:product-projection-energy} gives
\begin{equation*}
 \|Q_ik_SP_i\Psi\|
 \le\|k_S\|\,\|(I-\Pi_{S\setminus\{i\}})\Psi\|
 \smproofby{\eqref{eq:product-projection-energy}}{\le}\|k_S\|\Bigl(\sum_{j\in S\setminus\{i\}}a_j^2\Bigr)^{1/2}.
\end{equation*}
Bound the square root by $\sum_{j\in S\setminus\{i\}}a_j$ and sum over $S\ni i$.
The coefficient of $a_j$ is $C_{ij}=\sum_{S\supseteq\{i,j\}}\|k_S\|$ for $j\ne i$.
Writing $\mathbf a\coloneqq(a_i)_{i\in\Lambda}$, we obtain
\begin{equation*}
 \frac{\|Q_iBP_i\Psi\|}{\Delta}
 \le\frac{1}{\Delta}\sum_{j\ne i}C_{ij}a_j
     +\frac{\varepsilon}{\Delta}\sum_{S\ni i}\|w_S\|
 \smproofby{\eqref{eq:interaction}}{\le} (T\mathbf a)_i+\frac{\varepsilon J_0(W)}{\Delta}.
\end{equation*}

The second term in the bound for $a_i$, $\bigl((I-T)^{-1}\mathbf1_X\bigr)_i$,
becomes $\bigl((I-T)^{-2}\mathbf1_X\bigr)_i$ when we solve for $\mathbf a$.
Lemma~\ref{lem:weak-series} then gives the distance dependence of
$\|\sigma_A-\Pi_A\|_1$. Substituting the estimate for the first term
and moving $(T\mathbf a)_i$ to the left gives, for $i\notin X$,
\begin{equation*}
 \bigl((I-T)\mathbf a\bigr)_i\le\bigl((I-T)^{-1}\mathbf1_X\bigr)_i
 +\frac{3-\kappa}{1-\kappa}\frac{\varepsilon J_0(W)}{\Delta}
 +\sqrt{\frac{\Eex}{\Delta}}.
\end{equation*}
On $X$ the displayed bound follows from
$\bigl((I-T)\mathbf a\bigr)_i\le a_i\le1\le\bigl((I-T)^{-1}\mathbf1_X\bigr)_i$.
By \eqref{eq:weak-parent-inputs}, $(I-T)^{-1}=\sum_{n\ge0}T^n$ has
nonnegative entries and row sums at most $(1-\kappa)^{-1}$.
Multiplying the componentwise bound by this inverse yields
\begin{equation}\label{eq:weak-parent-amplitude-resolvent}
 \mathbf a\le (I-T)^{-2}\mathbf1_X+
 \biggl(\frac{3-\kappa}{(1-\kappa)^2}\frac{\varepsilon J_0(W)}{\Delta}
       +\frac{1}{1-\kappa}\sqrt{\frac{\Eex}{\Delta}}\biggr)\mathbf1.
\end{equation}

For $i\notin X$, each entry in the sum
$\bigl((I-T)^{-2}\mathbf1_X\bigr)_i=\sum_{x\in X}\bigl((I-T)^{-2}\bigr)_{ix}$ is off-diagonal.
By \eqref{eq:weak-parent-inputs}, Lemma~\ref{lem:weak-series} applies with
$\gamma=g/\Delta$. Inserting its bound \eqref{eq:weak-series-decay}
into \eqref{eq:weak-parent-amplitude-resolvent} gives
\begin{equation}\label{eq:weak-parent-pointwise}
 a_i\ \smproofby{(\ref{eq:weak-parent-amplitude-resolvent}, \ref{eq:weak-series-decay})}{\le}\  C_{\alpha,\kappa}\biggl(
       \frac g\Delta\sum_{x\in X}(1+\dist(i,x))^{-\alpha}
       +\frac{\varepsilon J_0(W)}\Delta+\sqrt{\frac{\Eex}{\Delta}}\biggr).
\end{equation}
By substituting \eqref{eq:weak-parent-pointwise} into \eqref{eq:weak-trace-amplitudes} and applying the Euclidean triangle inequality over $A$,
\begin{equation}\label{eq:weak-parent-pair}
 \|\sigma_A-\Pi_A\|_1\smproofby{(\ref{eq:weak-trace-amplitudes}, \ref{eq:weak-parent-pointwise})}{\le} C_{\alpha,\kappa}\biggl(
 \frac g\Delta\Bigl(\sum_{i\in A}
 \Bigl(\sum_{x\in X}(1+\dist(i,x))^{-\alpha}\Bigr)^2\Bigr)^{1/2}
 \!\!+\sqrt{|A|}\Bigl(\frac{\varepsilon J_0(W)}{\Delta}
 +\sqrt{\frac{\Eex}{\Delta}}\Bigr)\biggr),
\end{equation}
where $C_{\alpha,\kappa}$ depends only on $\alpha$ and $\kappa$.
For $X\ne\varnothing$, each $\dist(i,x)\ge R=\dist(A,X)$, so the inner
sum is at most $|X|(1+R)^{-\alpha}$ for every $i\in A$.
This proves \eqref{eq:weak-parent-fixed} with a constant depending only on
$\alpha$, $\kappa$ and $g/\Delta$. For $X=\varnothing$, the sum is zero.
Proposition~\ref{prop:weak-sharpness}(i), (iii) and (iv) gives the matching
lower bounds for distance, weak errors and excess energy, respectively.
\end{proof}

\subsection{Lattice bounds and circuit images}\label{sec:weak-consequences}

The perturbation region $X$ can fill the lattice outside a neighbourhood of
$A$. In that case the factor $|X|$ in \eqref{eq:weak-parent-fixed} can grow
with the volume. To obtain a bound uniform in $|X|$, we return to
\eqref{eq:weak-parent-pair} and sum over lattice shells about each $i\in A$.

\begin{corollary}[A bound uniform in perturbation size]\label{cor:weak-lattice}
Under the assumptions of Theorem~\ref{thm:weak-parent}, let $\Lambda$
be a finite subset of $\mathbb Z^D$ with the lattice distance $\dist_1$,
and suppose $\alpha>D$. For nonempty disjoint sets $A,X$ and
$R\coloneqq\dist_1(A,X)$,
\begin{equation}\label{eq:weak-parent-uniform}
 \|\sigma_A-\Pi_A\|_1
 \le C\sqrt{|A|}\left((1+R)^{-(\alpha-D)}
                         +\frac{\varepsilon J_0(W)}\Delta
                         +\sqrt{\frac{\Eex}{\Delta}}\right).
\end{equation}
The constant depends only on $D,\alpha,g/\Delta,\kappa$ and is
independent of $|X|$ and $\|V_X\|$. The distance exponent $\alpha-D$
is optimal for bounds uniform in $|X|$. For $V_X=0$, take
$X\coloneqq\varnothing$ and omit the distance term.
\end{corollary}
\begin{proof}
Fix $i\in A$. Every $x\in X$ has $\dist_1(i,x)\ge R$.
Summing the shells in \eqref{eq:lattice-counts} as in \eqref{eq:F}
gives, for $\alpha>D$,
\begin{equation*}
 \sum_{x\in X}(1+\dist_1(i,x))^{-\alpha}
 \smproofby{\eqref{eq:lattice-counts}}{\le} 2^D\sum_{n=R}^{\infty}(1+n)^{D-1-\alpha}
 \le C_{D,\alpha}(1+R)^{-(\alpha-D)}.
\end{equation*}
This bound is uniform in $i$. Squaring it, summing over $i\in A$ and
taking the square root in \eqref{eq:weak-parent-pair} gives the factor
$\sqrt{|A|}$ and proves \eqref{eq:weak-parent-uniform}.
Proposition~\ref{prop:weak-sharpness}(ii) gives the matching lower bound.
\end{proof}

A finite-depth local circuit can turn the product ground state of $H_0$
into an entangled state. To estimate a local measurement after the circuit,
we conjugate its observable and the perturbations back to the product
system, where $H_0$ satisfies \eqref{eq:weak-parent-inputs}.

\begin{corollary}[Stability for local circuit transforms]\label{cor:weak-circuit}
Take $H_0,V_X,\varepsilon W$ and $A$ as in Theorem~\ref{thm:weak-parent}.
For a finite-depth local circuit $U$ of fixed gate range, put
\begin{equation*}
 K\coloneqq UH_0U^*+V_X+\varepsilon W,\qquad \mu\coloneqq U\Pi_\Lambda U^*.
\end{equation*}
Choose a common bound $a$ on the causal radii of $U$ and $U^*$ and a ball
volume bound $v_a$ as in Lemma~\ref{lem:circuit-transfer}, both independent
of the volume.
Suppose $A_a\cap X_a=\varnothing$ and put $R_a\coloneqq\dist(A_a,X_a)$ when
$X\ne\varnothing$. Every state $\sigma$ with excess energy at most
$\Eex$ for $K$ satisfies the circuit version of \eqref{eq:weak-parent-fixed},
\begin{equation*}
 \|\sigma_A-\mu_A\|_1
 \le C\sqrt{|A_a|}\left(
 |X_a|(1+R_a)^{-\alpha}
 +\frac{\varepsilon v_a J_0(W)}{\Delta}
 +\sqrt{\frac{\Eex}{\Delta}}\right),
\end{equation*}
where $C$ depends only on $\alpha,g/\Delta,\kappa$.
If $\Lambda\subseteq\mathbb Z^D$ has the lattice distance and $\alpha>D$,
Corollary~\ref{cor:weak-lattice} replaces $|X_a|(1+R_a)^{-\alpha}$ by
$(1+R_a)^{-(\alpha-D)}$ uniformly in $|X|$, with $C$ also depending on $D$.
For $V_X=0$, omit the distance term.
The finer estimate \eqref{eq:weak-parent-pair} also bounds
$\|\sigma_A-\mu_A\|_1$ with $A,X$ replaced by $A_a,X_a$ and
$J_0(W)$ by $v_aJ_0(W)$ on its right-hand side.
\end{corollary}
\begin{proof}
Put $\tau\coloneqq U^*\sigma U$. By \eqref{eq:circuit-transfer-state},
$\|\sigma_A-\mu_A\|_1\le\|\tau_{A_a}-\Pi_{A_a}\|_1$.
The excess energy of $\tau$ for $U^*KU$ equals that of $\sigma$ for $K$.
Lemma~\ref{lem:circuit-transfer} gives $U^*V_XU\in\mathcal A_{X_a}$ and
$J_0(U^*WU)\le v_aJ_0(W)$. Since $A_a$ and $X_a$ are disjoint,
apply \eqref{eq:weak-parent-pair} and \eqref{eq:weak-parent-fixed} to
$\tau$ on $A_a$, and \eqref{eq:weak-parent-uniform} in the lattice case.
\end{proof}

\addtocontents{toc}{\protect\setcounter{tocdepth}{2}}
\section{Applications to long-range spin systems}\label{ex:section}

We study the single-spin magnetization $Z_y$ in a polarized XXZ ferromagnet
with power-law exchange (see \cite[Eq.~(1)]{MLPLB2021} for the chain).
Our second observable is the stabilizer $K_i=Z_{i-1}X_iZ_{i+1}$ of the one-dimensional cluster
state \cite{BR2001,RBB2003}, which is the ground state of the long-range
Hamiltonian in \eqref{ex:cluster-parent}.
In both models, $\alpha$ is the exponent in the spatial decay bound on the interaction strengths.
Both reference Hamiltonians satisfy Assumptions~\ref{ass:reference}--\ref{ass:inverse}.
Thus, for $\alpha>D(D+1)$, Theorem~\ref{thm:main-general} allows terms of
an anchored perturbation to reach the measured spins. For $V_X\in\mathcal A_X$,
the bound in Theorem~\ref{thm:product-circuit} is uniform in $|X|$ and $\|V_X\|$.
Theorem~\ref{thm:weak-parent} and its corollaries improve the distance
and weak-error powers when $\sup_i\sum_j C_{ij}\le\kappa\Delta$ with
$\kappa<1$, as in \eqref{eq:weak-parent-inputs}.

\subsection{Verifying the local assumptions}\label{sec:circuit-assumptions}

Both models have the form $H=UH_0U^*$ in Theorem~\ref{thm:product-circuit}.
To apply Theorem~\ref{thm:main-general}, we verify its local energy
and boundary estimates \eqref{eq:coercivity} and \eqref{eq:obc} for
the restriction $H_\Omega$ to each $\Omega\subseteq\Lambda$.
Throughout this subsection, $U$ is a circuit whose depth and gate
support diameters are bounded independently of $\Lambda$. Let $a\in\mathbb N_0$
be a volume-independent bound on the distance by which conjugation by $U$
or $U^*$ enlarges supports, as in Lemma~\ref{lem:circuit-transfer}.

\begin{proposition}\label{prop:circuit-parents}
On a finite $\Lambda\subseteq\mathbb Z^D$, write $H_0=\sum_\nu h_\nu$
as in \eqref{eq:product-reference} and assume
$J_{xy}(H_0)\le g_{H_0}(1+\dist_1(x,y))^{-\alpha}$ for some $\alpha>D$.
Assume volume-independent bounds on $J_0(H_0)$, $g_{H_0}$ and $\Delta^{-1}$.
For $\Omega\subseteq\Lambda$, set
\begin{equation*}
 \begin{gathered}
 H_\Omega\coloneqq\sum_{\nu:\,Uh_\nu U^*\in\mathcal A_\Omega}Uh_\nu U^*,\qquad
 \mathcal I_\Omega\coloneqq\{i\in\Lambda:B_a(i)\subseteq\Omega\},\qquad
 G_\Omega\coloneqq U\bigl(\Pi_{\mathcal I_\Omega}\otimes I_{\Lambda\setminus\mathcal I_\Omega}\bigr)U^*.
 \end{gathered}
\end{equation*}
The projection $G_\Omega$ selects the subspace in which, after applying $U^*$,
each spin $i\in\mathcal I_\Omega$ is in its reference state $\ket{0_i}$.
Then $H\coloneqq UH_0U^*$ has decay exponent $\alpha$, a unique ground state
$\mu\coloneqq U\Pi_\Lambda U^*$ and gap at least $\Delta$. For every $\Omega$,
\begin{equation}\label{ex:good-space}
 I-G_\Omega\le\sum_{i\in\mathcal I_\Omega}UQ_iU^*\le\Delta^{-1}H_\Omega.
\end{equation}
Every state with $G_\Omega\rho G_\Omega=\rho$ satisfies $\rho_A=\mu_A$
on each $A\subseteq\Omega$ with $\dist_1(A,\Omega^{\mathrm c})>2a$.
Assumptions~\ref{ass:reference}--\ref{ass:inverse} hold with $d_g=d_o=0$.

If $H_\Omega G_\Omega=0$, then $\ker H_\Omega=\operatorname{im}G_\Omega$,
and $H_\Omega$ has a spectral gap of at least $\Delta$.
\end{proposition}

\begin{proof}
The first inequality in \eqref{ex:good-space} follows by conjugating the
commuting projection bound \eqref{eq:product-projection-energy} on
$\mathcal I_\Omega$ by $U$. On a joint eigenvector for which exactly $k$ of the
projections $UQ_iU^*$, $i\in\mathcal I_\Omega$, have eigenvalue one, the two sides
have eigenvalues $\mathbf 1_{\{k\ge1\}}$ and $k$, respectively. The inequality
is therefore strict on that eigenvector precisely when $k\ge2$.
For the second inequality in \eqref{ex:good-space},
observe that each $\Delta UQ_iU^*$ with $i\in\mathcal I_\Omega$ is supported in
$B_a(i)\subseteq\Omega$, so it occurs in $H_\Omega$. All remaining terms
are positive by \eqref{eq:product-reference}. Thus
$\ker H_\Omega\subseteq\operatorname{im}G_\Omega$. If $H_\Omega G_\Omega=0$, the reverse inclusion holds, and \eqref{ex:good-space} gives
$H_\Omega\ge\Delta I$ on $(\ker H_\Omega)^\perp$, proving the gap bound.

Since $h_\nu\Pi_\Lambda=0$ by
\eqref{eq:product-reference}, each positive term satisfies
$(Uh_\nu U^*)\mu=U(h_\nu\Pi_\Lambda)U^*=0$, proving Assumption~\ref{ass:reference}. By unitary invariance of the spectrum, the unique ground state of $H=UH_0U^*$ is $\mu=U\Pi_\Lambda U^*$,
and its spectral gap equals that of $H_0$, which is at least $\Delta$.

Let $\rho$ be any density matrix on $\Lambda$ satisfying $G_\Omega\rho G_\Omega=\rho$.
We show that $\rho_A=\mu_A$ whenever $\dist_1(A,\Omega^{\mathrm c})>2a$. By definition,
\begin{equation*}
 U^*G_\Omega U=\Pi_{\mathcal I_\Omega}\otimes I_{\Lambda\setminus\mathcal I_\Omega}.
\end{equation*}
Conjugating $G_\Omega\rho G_\Omega=\rho$ by $U^*$ and tracing out
$\Lambda\setminus\mathcal I_\Omega$ gives
$\eta=\Pi_{\mathcal I_\Omega}\eta\Pi_{\mathcal I_\Omega}$ for the reduced state
$\eta=\Tr_{\Lambda\setminus\mathcal I_\Omega}[U^*\rho U]$.
Since $\Pi_{\mathcal I_\Omega}$ has rank one and $\Tr[\eta]=1$, we obtain
$\eta=\Pi_{\mathcal I_\Omega}$.
For every $i\in A_a$, the triangle inequality gives $B_a(i)\subseteq A_{2a}$.
Since $\dist_1(A,\Omega^{\mathrm c})>2a$, we have $A_{2a}\subseteq\Omega$,
hence $i\in\mathcal I_\Omega$.
For every $O_A\in\mathcal A_A$, the observable $U^*O_AU$ is supported on
$A_a$ and therefore has the same expectation in $U^*\rho U$ and $\Pi_\Lambda$.
Then, $\Tr[\rho O_A]=\Tr[\Pi_\Lambda U^*O_AU]=\Tr[\mu O_A]$  for all $O_A\in\mathcal A_A$ implies $\rho_A=\mu_A$.
For Assumption~\ref{ass:local}, take $P_{x,r}=G_{B_r(x)}$. Then
\eqref{ex:good-space} gives \eqref{eq:coercivity} with $C_g=\Delta^{-1}$
and $d_g=0$. The trace distance in \eqref{eq:obc} is zero for $k>2a$
and at most $2$ otherwise, so $C_o=2(1+2a)^\alpha$ and $d_o=0$ suffice.

For the interaction strength, the site count in the proof of
Lemma~\ref{lem:circuit-transfer} gives $J_0(H)\le v_aJ_0(H_0)$, where
we take $v_a=|B_a^{\mathbb Z^D}(0)|\le(2a+1)^D$. For $d=\dist_1(x,y)>2a$, each transformed
term containing $x,y$ comes from a term containing sites $i\in B_a(x)$ and
$j\in B_a(y)$. By the triangle inequality, $\dist_1(i,j)\ge d-2a$.
Summing $J_{ij}(H_0)$ over at most $v_a^2$ such pairs gives
$J_{xy}(H)\le v_a^2g_{H_0}(1+d-2a)^{-\alpha}$. For $0<d\le2a$, use
$J_{xy}(H)\le J_0(H)$. Since $a$ is fixed, $H$ has decay exponent $\alpha$
uniformly in the volume.

For Assumption~\ref{ass:inverse}, take $\mathcal K_x=\mathbb C$ since
$U\Pi_\Lambda U^*=\mu$. Let $m$ be the number of layers of $U$
and $s$ an upper bound on the diameter of each gate's support. Implement the layers on successive intervals
of length $1/m$ \cite[App.]{CGW2010}.
Each gate $u=e^{-iL_u}$, with
$L_u=L_u^*$ on its support and $\|L_u\|\le\pi$, then contributes $mL_u$
to the generator. Since the active gates have disjoint supports of diameter
at most $s$, for $x\ne y$ we have
\begin{equation*}
 \sum_{S\supseteq\{x,y\}}\|q_S(t)\|
 \le m\pi\,\mathbf1_{\{\dist_1(x,y)\le s\}}.
\end{equation*}
This gives \eqref{eq:generator} with $g(t)=m\pi(1+s)^\alpha$,
uniformly in the volume.

For Corollary~\ref{cor:region-polynomial}, take $P_{Y,r}=G_{Y_{r+1}}$.
Equation~\eqref{ex:good-space} gives $G_Y(r)=\Delta^{-1}$.
If $r>4a$, the triangle inequality gives
$\dist_1(Y_{\lfloor r/2\rfloor},(Y_{r+1})^{\mathrm c})>r/2>2a$,
so every state satisfying $P_{Y,r}\rho P_{Y,r}=\rho$ agrees with $\mu$ on
$Y_{\lfloor r/2\rfloor}$. Thus we may take $\omega_Y(r)=0$ for $r>4a$
and use the trace-distance bound $\omega_Y(r)=2$ otherwise.
Both estimates are uniform in $Y$, so $h_g=h_o=1$.
\end{proof}

\subsection{Polarized long-range ferromagnets}\label{ex:xxz}

We study how the local magnetization at a site $y$ responds to a possibly
strong perturbation of the long-range XXZ Hamiltonian \eqref{ex:xxz-hamiltonian}.
For a state $\sigma$, this magnetization is given by $\Tr[Z_y\sigma]$, the expectation
of the Pauli operator $Z_y$. Measuring $Z_y$ gives $+1$ for spin up and
$-1$ for spin down. In the fully polarized ground state, every spin points
up, so the local magnetization is $+1$.
A perturbation $V$ anchored on a distant region $X$ may have
terms that act directly on $y$. Theorem~\ref{thm:main-general} bounds
the propagated error in magnetization in terms of the distance from $y$ to $X$,
with a constant depending on the strength and decay bounds of $V$.
For a perturbation $V_X$ supported entirely in $X$,
Theorem~\ref{thm:product-circuit} gives a bound independent of $\|V_X\|$
and $|X|$, even when a field in $X$ changes the global ground state
(Rem.~\ref{ex:xxz-crossing}).
Under the weak-exchange condition \eqref{ex:xxz-row},
the proof of Theorem~\ref{thm:weak-parent} gives a stronger bound on the
magnetization by estimating the probability of finding spin $y$ down.

On a finite nonempty $\Lambda\subset\mathbb Z^D$, let $X_i,Y_i,Z_i$
be the Pauli matrices at site $i$ and let $Q_i\coloneqq(I-Z_i)/2$.
Fix a field energy $\Delta>0$, an anisotropy parameter $\eta\ge1$,
and symmetric couplings $0\le J_{ij}\le J_*(1+\dist_1(i,j))^{-\alpha}$
with $\alpha>D$ and $J_*$ independent of the volume. The Hamiltonian is
\begin{equation}\label{ex:xxz-hamiltonian}
 H\coloneqq\Delta\sum_iQ_i+\sum_{i<j}k_{ij},\qquad
 k_{ij}\coloneqq\frac{J_{ij}}4\bigl(\eta(I-Z_iZ_j)-X_iX_j-Y_iY_j\bigr).
\end{equation}
Here $k_{ij}$ is the exchange interaction between sites $i$ and $j$.
Its term $-J_{ij}(X_iX_j+Y_iY_j)/4$ describes the hopping of a spin excitation between them.
For example, $J_{ij}=J_*(1+\dist_1(i,j))^{-\alpha}$ with $J_*>0$ on growing boxes
gives power-law exchange beyond the rapid-decay setting of \cite{BDRDF2022}
and the finite-range setting of \cite{HTW2022}.
At $\eta=1$ this is the isotropic Heisenberg ferromagnet in a field.
Long-range XXZ chains also arise in studies of spin-excitation dynamics
and proposed trapped-ion simulations \cite{MLPLB2021}.

\begin{proposition}\label{prop:xxz}
For every nonempty $\Omega\subseteq\Lambda$, the fully polarized state
$\Pi_\Omega\coloneqq|0_\Omega\rangle\langle0_\Omega|$, with
$Z_i|0_i\rangle=|0_i\rangle$, is the unique ground state of $H_\Omega$.
Its gap is at least $\Delta$, with equality for $\eta=1$.
For distinct $i,j,k$ with $J_{ij}J_{jk}>0$, the exchange interactions satisfy
$[k_{ij},k_{jk}]\ne0$.

For every fixed $J_*$, $H$ and $\Pi_\Lambda$ satisfy
Assumptions~\ref{ass:reference}--\ref{ass:inverse} with $d_g=d_o=0$, and $H$ has the product form \eqref{eq:product-reference}
with $J_0(H)$ bounded uniformly in $\Lambda$.
Thus $H$ satisfies the reference hypotheses of Theorem~\ref{thm:main-general}
for $\alpha>D(D+1)$ and of Theorem~\ref{thm:product-circuit} for $\alpha>2D$.
Theorem~\ref{thm:weak-parent} applies if the exchange couplings additionally satisfy
\begin{equation}\label{ex:xxz-row}
 \frac{\eta+1}{2\Delta}\sup_{\Lambda}\sup_{i\in\Lambda}
 \sum_{j\in\Lambda\setminus\{i\}}J_{ij}\le\kappa<1 .
\end{equation}
One may then take $g=g_H=(\eta+1)J_*/2$.
\end{proposition}

Let $P^-_{ij}$ project onto the singlet
$(|0_i1_j\rangle-|1_i0_j\rangle)/\sqrt2$. The exchange interaction satisfies
\begin{equation}\label{ex:xxz-positive}
 k_{ij}=J_{ij}P^-_{ij}+\frac{(\eta-1)J_{ij}}4(I-Z_iZ_j),
 \qquad \|k_{ij}\|=\frac{\eta+1}{2}J_{ij}.
\end{equation}
Both summands annihilate the polarized state, and their positivity gives
the product form \eqref{eq:product-reference}. Since $C_{ij}=\|k_{ij}\|$,
the weak-coupling condition is exactly \eqref{ex:xxz-row}.
Appendix~\ref{app:xxz-proof} proves Proposition~\ref{prop:xxz} using
Proposition~\ref{prop:circuit-parents} with $U=I$.

\paragraph{Stability of the local magnetization.}
Proposition~\ref{prop:xxz} identifies $\Pi_\Lambda$ as the ground state of $H$
and verifies the assumptions on $H$ in each of the regimes below.
Fix $y\notin X$ and put $R\coloneqq\dist_1(y,X)$, taking $X=\varnothing$
when $V=0$. Let $\sigma$ satisfy \eqref{eq:excess-energy} for
$K=H+V+\varepsilon W$. The change in
magnetization is twice the probability of measuring spin down at $y$.
Since $\Tr[Z_y\Pi_\Lambda]=1$ and $\|Z_y\|=1$,
\begin{equation*}
 2\Tr[Q_y\sigma]=1-\Tr[Z_y\sigma]\le\|\sigma_{\{y\}}-\Pi_{\{y\}}\|_1 .
\end{equation*}
If $V$ is anchored on $X$ (cf. Thm~\ref{thm:main-general}), then
for $\alpha>D(D+1)$ and $0\le\varepsilon J_0(W),\Eex\le1$, the bound
\eqref{eq:main} on $B_0(y)=\{y\}$ controls the error with a constant
depending on $J_0(V)$ and $g_V$.

If $V=V_X$ is supported entirely in $X$, Theorem~\ref{thm:product-circuit} with
$A=\{y\}$ gives
\begin{equation}\label{ex:xxz-strong}
 1-\Tr[Z_y\sigma]\le C_\chi\left((1+R)^{-\chi}
 +\bigl(\varepsilon J_0(W)\bigr)^{(\alpha-2D)/(2(\alpha-D))}\right)
 +2\sqrt{\Eex/\Delta}
\end{equation}
for $\alpha>2D$, $0<\chi<(\alpha-2D)/2$ and
$0\le\varepsilon J_0(W),\Eex\le1$. Here $C_\chi$ depends only on
$D,\alpha,\chi,\Delta,\eta,J_*$, so the estimate is uniform in $\|V_X\|$ and $|X|$.

Under \eqref{ex:xxz-row}, \eqref{eq:weak-parent-pointwise} bounds
$a_y=\sqrt{\Tr[Q_y\sigma]}$. The magnetization loss equals $2a_y^2$,
so for $\alpha>D$ and $\varepsilon=\Eex=0$ it is
$O((1+R)^{-2\alpha})$ for fixed $X$ and $O((1+R)^{-2(\alpha-D)})$
uniformly in $|X|$ by the shell estimate in Corollary~\ref{cor:weak-lattice}.
These distance powers are sharp for the models in Appendix~\ref{sec:weak-sharpness}.

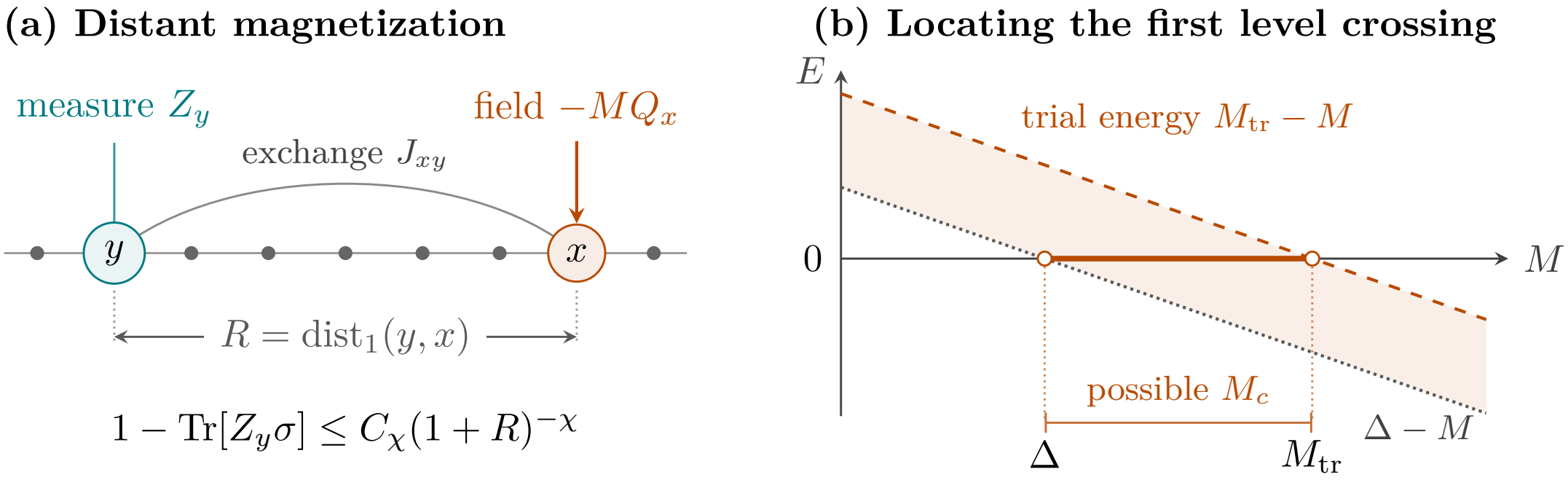
\begin{figure}[!htbp]
\centering
\begin{tikzpicture}[paperfigure]
 \node[figureheading] at (0,3.78) {(a) Distant magnetization};
 \node[figureheading] at (7.35,3.78) {(b) Locating the first level crossing};
 \draw[black!46] (1.15,1.72) .. controls (2.15,2.56) and (4.35,2.56) .. (5.35,1.72);
 \node[font=\footnotesize,text=black!75] at (3.25,2.61) {exchange $J_{xy}$};
 \draw[black!40] (.15,1.72)--(6.35,1.72);
 \foreach \x in {.45,1.85,2.55,3.25,3.95,4.65,6.05}
   \fill[black!60] (\x,1.72) circle[radius=1.8pt];
 \node[circle,draw=WeakError,fill=WeakError!8,inner sep=2.7pt] (measured) at (1.15,1.72) {$y$};
 \node[circle,draw=DistantError,fill=DistantError!10,inner sep=2.7pt] (perturbed) at (5.35,1.72) {$x$};
 \node[text=WeakError] (measurement) at (1.15,3.03) {measure $Z_y$};
 \node[text=DistantError] (field) at (5.35,3.03) {field $-M Q_x$};
 \draw[WeakError!80] (measurement.south)--(measured.north);
 \draw[->,DistantError,thick] (field.south)--(perturbed.north);
 \foreach \x in {1.15,5.35} \draw[black!40,densely dotted] (\x,1.38)--(\x,.91);
 \draw[<->,black!65] (1.15,.96)--(5.35,.96)
    node[midway,fill=white,inner xsep=4pt] {$R=\dist_1(y,x)$};
 \node at (3.25,.11) {$1-\Tr[Z_y\sigma]\le C_\chi(1+R)^{-\chi}$};
 \begin{scope}[shift={(7.35,0)}]
  \coordinate (lowerzero) at (2.25,1.67);
  \coordinate (upperzero) at (4.68,1.67);
  \fill[DistantError!9] (.40,3.168)--(6.26,1.117)--(6.26,.266)--(.40,2.3175)--cycle;
  \draw[->,black!72] (.40,.24)--(.40,3.38) node[left] {$E$};
  \draw[black!65,densely dotted,thick] (.40,2.3175)--(6.26,.266);
  \node[font=\footnotesize,text=black!75] at (5.65,.13) {$\Delta-M$};
  \draw[DistantError,dashed,thick] (.40,3.168)--(6.26,1.117);
  \node[font=\footnotesize,text=DistantError] at (3.55,2.94) {trial energy $M_{\rm tr}-M$};
  \draw[black!75,->] (.40,1.67)--(6.46,1.67) node[right] {$M$};
  \node[anchor=east] at (.37,1.67) {$0$};
  \draw[DistantError,line width=1.45pt] (lowerzero)--(upperzero);
  \foreach \x in {2.25,4.68}{
    \filldraw[fill=white,draw=DistantError] (\x,1.67) circle[radius=1.8pt];
    \draw[DistantError!65,densely dotted] (\x,1.60)--(\x,.20);
  }
  \draw[DistantError!80,|-|] (2.25,.18)--(4.68,.18);
  \node[anchor=north] at (2.25,.16) {$\Delta$};
  \node[anchor=north] at (4.68,.16) {$M_{\rm tr}$};
  \node[font=\footnotesize,anchor=south,text=DistantError] at (3.465,.19) {possible $M_c$};
 \end{scope}
\end{tikzpicture}
\caption{The magnetization bound \eqref{ex:xxz-strong} holds even at $M_c$.
In (b), $E=\langle\psi|(H-MQ_x)|\psi\rangle$.
The shaded band \eqref{ex:xxz-field-trial} contains the lowest energy on $\ker\Pi_\Lambda$
and intersects the polarized energy $E=0$ for $\Delta\le M\le M_{\rm tr}$.}
\label{fig:xxz-field}
\end{figure}

\begin{remark}[A distant field can close the interpolation gap]\label{ex:xxz-crossing}
Take $V_X\coloneqq-M Q_x$ at a single site $x$, with $M\ge0$ (Fig.~\ref{fig:xxz-field}a).
The polarized state $|0_\Lambda\rangle$ has energy zero for every $M$.
On its orthogonal complement, $H\ge\Delta I$ by \eqref{eq:product-projection-energy}
and $Q_x\le I$, so the energy of $H-MQ_x$ is at least $\Delta-M$.
The trial state $|x\rangle=X_x|0_\Lambda\rangle$ has spin down at $x$ and
spin up at every other site. Since it is a unit vector orthogonal to
$|0_\Lambda\rangle$, the variational principle gives
\begin{equation}\label{ex:xxz-field-trial}
 \Delta-M\smproofby{\eqref{eq:product-projection-energy}}{\le}\min_{\substack{\psi\in\ker\Pi_\Lambda\\ \|\psi\|=1}}
 \langle\psi|(H-MQ_x)|\psi\rangle
 \le \langle x|(H-MQ_x)|x\rangle\smproofby{\eqref{ex:xxz-hamiltonian}}{=}\Delta+\frac\eta2\sum_{j\ne x}J_{xj}-M.
\end{equation}
The minimum is continuous in $M$, and the trial energy vanishes at
$M_{\rm tr}\coloneqq\Delta+\frac\eta2\sum_{j\ne x}J_{xj}$. Thus the minimum first reaches zero at
some $M_c\in[\Delta,M_{\rm tr}]$ (Fig.~\ref{fig:xxz-field}b).
For $M$ above this interval, $H-sMQ_x$ has a degenerate ground space at
$s=M_c/M$. For the corresponding transition in a nearest-neighbour chain with
boundary fields, see \cite[Prop.~II.4]{CNS2002}. For $\alpha>2D$ and
$\varepsilon=\Eex=0$, \eqref{ex:xxz-strong} still bounds $1-\Tr[Z_y\sigma]$
for every ground state $\sigma$ along the path, uniformly in $sM$.
\end{remark}

\subsection{A long-range chain with a cluster ground state}\label{ex:cluster-section}

We study how a distant perturbation changes a local spin correlation in an
entangled ground state. On the qubit chain $\Lambda=\{1,\ldots,n\}$, $n\ge4$,
we measure the stabilizer $K_i=Z_{i-1}X_iZ_{i+1}$, where $X_i,Z_i$ are
Pauli matrices and $Z_0=Z_{n+1}=I$. This measurement has outcomes $\pm1$
and gives $+1$ with certainty in the cluster state. We bound the probability
of obtaining $-1$ after adding $V+\varepsilon W$ to the Hamiltonian.
Each nonzero term of $V$ intersects a distant region $X$ and may extend
to the measured spins. If $V$ acts entirely within $X$, the bound is
independent of $\|V\|$. In both cases the weak error $\varepsilon W$ may
act anywhere, including on $B_1(i)$. At weak reference coupling we estimate
the probability of measuring $-1$ by undoing the preparation circuit and
applying the single-spin argument from Section~\ref{ex:xxz}.

Put $Q_i\coloneqq(I-Z_i)/2$, $P_i\coloneqq(I-K_i)/2$ and choose $\Delta,J>0$, $\alpha>1$.
Consider the product-state Hamiltonian
\begin{equation}\label{ex:product-parent}
 H_0\coloneqq\Delta\sum_i Q_i+\sum_{i<j}\frac{J}{(1+j-i)^\alpha}Q_i(I-X_j).
\end{equation}
Let $U$ apply a Hadamard gate at each site followed by controlled-$Z$ gates
on all neighbouring pairs. This circuit prepares the cluster state
$|C_n\rangle=U|0_\Lambda\rangle$ and satisfies $UZ_iU^*=K_i$ and
$UX_iU^*=Z_i$ \cite[Eqs.~(8)--(11)]{RBB2003}. In particular,
$K_i|C_n\rangle=UZ_i|0_\Lambda\rangle=|C_n\rangle$. Conjugating $H_0$ gives
\begin{equation}\label{ex:cluster-parent}
 H\coloneqq UH_0U^*=\Delta\sum_i P_i+\sum_{i<j}\frac{J}{(1+j-i)^\alpha}P_i(I-Z_j).
\end{equation}

\begin{proposition}[Cluster-state Hamiltonians]\label{ex:cluster}
Let $H_0$ and $H$ be as in \eqref{ex:product-parent} and \eqref{ex:cluster-parent},
with $n\ge4$, $\Delta,J>0$ and $\alpha>1$. Grouped by support, the terms of $H$ are positive, include a noncommuting
pair and satisfy the decay bound with exponent $\alpha$ uniformly in $n$.
The unique ground state of $H$ is $\mu=|C_n\rangle\langle C_n|$, which is entangled
across the cut between the two blocks $\{1,\ldots,i\}$ and $\{i+1,\ldots,n\}$ for every $1\le i<n$.
For every $\Omega\subseteq\Lambda$, each positive eigenvalue of $H_\Omega$ is at least $\Delta$.
If a density matrix $\rho$ on $\Omega$ satisfies
$\Tr[H_\Omega\rho]=0$, then $\rho_A=\mu_A$ for every
$A\subseteq\Omega$ with $\dist_1(A,\Omega^{\mathrm c})>2$.

For $\alpha>2$ and any fixed $J>0$, the unperturbed Hamiltonian $H$ in
\eqref{eq:perturbed} satisfies the assumptions on $H$ in Theorem~\ref{thm:main-general} (with $d_g=d_o=0$)
and in Theorem~\ref{thm:product-circuit}.
For any $\alpha>1$, if $\kappa\coloneqq(4J/\Delta)\sum_{r\ge1}(1+r)^{-\alpha}<1$,
then $H_0=U^*HU$ satisfies the assumptions on the product-state Hamiltonian
in Theorem~\ref{thm:weak-parent}.
\end{proposition}
The circuit enlarges supports by at most one lattice spacing in either
direction, so Proposition~\ref{prop:circuit-parents} applies with $a=1$.
In the product representation, $C_{ij}=2J(1+|i-j|)^{-\alpha}$ for $i\ne j$.
Counting at most two sites at each distance from $i$ gives
$\sum_{j\ne i}C_{ij}\le\kappa\Delta$. Appendix~\ref{app:cluster-proof}
gives the full proof of Proposition~\ref{ex:cluster}.

\paragraph{Stability of the local stabilizer measurement.}
Fix a site $i$ and let $A=B_1(i)$ be the support of the stabilizer $K_i$.
Let $\sigma$ satisfy the excess-energy bound \eqref{eq:excess-energy} for
$K=H+V+\varepsilon W$. When $V\ne0$, write $R=\dist_1(A,X)$.
Measuring $K_i$ in $\sigma$ gives $-1$ with probability $\Tr[P_i\sigma]$,
where $P_i=(I-K_i)/2$. Since $K_i$ has
expectation $1$ in $\mu$ and norm $1$,
\begin{equation*}
 2\Tr[P_i\sigma]=1-\Tr[K_i\sigma]\le\|\sigma_A-\mu_A\|_1 .
\end{equation*}
For $\alpha>2$ and $0\le\varepsilon J_0(W),\Eex\le1$, Proposition~\ref{ex:cluster}
allows us to apply Theorem~\ref{thm:main-general} to a perturbation anchored
on $X$ with the bounds on $J_0(V)$ and $g_V$ in that theorem. Its estimate
\eqref{eq:main} applies directly on $B_1(i)$, even if a term of $V$ acts there.
For $V=V_X$ supported entirely in $X$ disjoint from $A$, Theorem~\ref{thm:product-circuit}
gives \eqref{ex:circuit-size} with $D=1$ and $0<\chi<(\alpha-2)/2$.
This estimate is uniform in $|X|$ and $\|V_X\|$ at every fixed $J$.

Under the additional condition $\kappa<1$, Corollary~\ref{cor:weak-circuit}
bounds the trace distance on any region $Y$ with $\dist_1(Y,X)>2$.
Indeed, $|Y_1|\le3|Y|$, $v_1\le3$ and
$\dist_1(Y_1,X_1)\ge\dist_1(Y,X)-2$ preserve the distance powers $\alpha$
for fixed $X$ and $\alpha-1$ uniformly in $|X|$. At smaller separations
the trace distance is at most $2$.

For $\kappa<1$, \eqref{eq:weak-parent-pointwise} gives a sharper bound on the
probability of measuring $K_i=-1$ when $V_X$ is supported in $X$ disjoint
from $A=B_1(i)$. Set $\tau=U^*\sigma U$. Since $U^*K_iU=Z_i$,
the probability $\Tr[P_i\sigma]$ equals $\Tr[Q_i\tau]$ exactly.
By Lemma~\ref{lem:circuit-transfer}, $U^*V_XU$ is supported on $X_1$,
$J_0(U^*WU)\le3J_0(W)$ and the excess energy is unchanged.
Since $B_1(i)\cap X=\varnothing$ implies $i\notin X_1$, we can apply
\eqref{eq:weak-parent-pointwise} at $i$ with $g=2J$ and square the bound
to obtain, for all $\varepsilon,\Eex\ge0$,
\begin{equation*}
 1-\Tr[K_i\sigma]\le 2C_{\alpha,\kappa}^2\left(
   \frac{2J}{\Delta}\sum_{x\in X_1}(1+|i-x|)^{-\alpha}
   +\frac{3\varepsilon J_0(W)}{\Delta}+\sqrt{\frac{\Eex}{\Delta}}\right)^2 .
\end{equation*}
For $V_X\ne0$, $\dist_1(i,X_1)=R$ on the chain and $|X_1|\le3|X|$.
When $\varepsilon=\Eex=0$, the shell estimate in Corollary~\ref{cor:weak-lattice}
thus gives stabilizer loss $O((1+R)^{-2\alpha})$ for fixed $X$ and
$O((1+R)^{-2(\alpha-1)})$ uniformly in $|X|$. If $V_X=0$, omit the sum over $X_1$.

\subsection{Scope of the assumptions}\label{sec:assumption-examples}

The first two examples illustrate the assumptions on the reference Hamiltonian,
and the third shows why a bound on $J_0(V)$ alone cannot ensure decay of the
local error with distance from the anchor.

\begin{example}[Local energy control with a vanishing local gap]\label{ex:soft}
Assumption~\ref{ass:local} allows the gap of $H_{B_1(x)}$ to tend to zero
as the centre $x$ varies. In contrast, the local-gap condition in
\cite[Assump.~3]{BDRDF2022} requires a positive lower bound on this gap,
uniform in $x$.
Consider a chain of $3n$ qubits, organized by triplets $(a_i,b_i,c_i)$ as $a_1,b_1,c_1,\ldots,a_n,b_n,c_n$. Fix $\Delta>0$ and a coupling strength 
$0<J_i\le1$ for each triplet $i$, with $J_i\to0$ as $i\to\infty$.
Write $Q_z\coloneqq(I-Z_z)/2$, with $Z_z$ the Pauli matrix at $z$.
In the computational basis of $(a_i,b_i,c_i)$, define $U_i$ by
\[
 \begin{aligned}
U_i|ab0\rangle &= |ab0\rangle &\qquad U_i|001\rangle &= |011\rangle, &\qquad U_i|011\rangle &= |101\rangle,\\
 \text{f.a.~}a,b&\in\{0,1\} &\qquad U_i|101\rangle &= |001\rangle, &\qquad U_i|111\rangle &= |111\rangle.
 \end{aligned}
\]
With $U\coloneqq\prod_{i=1}^n U_i$ and $P_z\coloneqq UQ_zU^*$, define
\begin{equation*}
 H\coloneqq\sum_{i=1}^n\bigl(\Delta(P_{a_i}+P_{b_i}+P_{c_i})
                 +J_iP_{a_i}P_{b_i}\bigr).
\end{equation*}
Thus $H=UH_0U^*$, where $H_0$ is obtained from the displayed sum by
replacing each $P_z$ with $Q_z$.
When $c_i$ is in state $|1\rangle$, $P_{a_i}$ projects onto
$\operatorname{span}\{|00\rangle,|11\rangle\}$ of the pair $(a_i,b_i)$,
and $P_{b_i}$ acts as $Q_{a_i}$.
Thus $P_{a_i}$ and $P_{b_i}$ each have support $\{a_i,b_i,c_i\}$, the entire triplet, while $P_{c_i}=Q_{c_i}$ and
$P_{a_i}P_{b_i}=Q_{a_i}Q_{b_i}$ since $U_i$ fixes $|11\rangle$ on the pair.
For $2\le i\le n$ the ball $\Omega\coloneqq B_1(a_i)=\{c_{i-1},a_i,b_i\}$ therefore
has $H_\Omega=\Delta Q_{c_{i-1}}+J_iQ_{a_i}Q_{b_i}$, with gap
$\min\{\Delta,J_i\}$. In particular, the gap on $B_1(a_n)$ tends to zero
as $n\to\infty$.

To verify Assumption~\ref{ass:local}, apply Proposition~\ref{prop:circuit-parents}
with $a=2$ and $U|0_\Lambda\rangle=|0_\Lambda\rangle$. It gives
the unique ground state $\Pi_\Lambda$, $I-G_\Omega\le H_\Omega/\Delta$
and $\rho_A=\Pi_A$ whenever
$G_\Omega\rho G_\Omega=\rho$ and $\dist_1(A,\Omega^{\mathrm c})>4$.
On the radius-one ball above, $\mathcal I_\Omega=\varnothing$, so
$G_\Omega=I$ includes the states of energy $J_i$. Taking each triplet
as one site gives a reference Hamiltonian that is a sum of independent
on-site terms with gap at least $\Delta$, as covered by
\cite{HTW2022,BDRDF2022} under their respective perturbation assumptions.
\end{example}

\begin{example}[Frustration within a pair of spins]\label{ex:dimers}
In this example, no state minimizes all three terms within a pair of spins
separately, yet grouping them into one term per pair gives a frustration-free
decomposition (see \cite[Sec.~2.3]{BDRDF2022} for the dependence on the decomposition).
Number the spins consecutively and group them into the fixed, disjoint pairs
$(a_i,b_i)=(2i-1,2i)$. On pair $i$, let
$h_i\coloneqq Q_{a_i}+Q_{b_i}-tX_{a_i}X_{b_i}$ with $t>0$.
The state $|00\rangle$ uniquely minimizes $Q_{a_i}+Q_{b_i}$, but
$X_{a_i}X_{b_i}|00\rangle=|11\rangle$. The even and odd parity blocks
have eigenvalues $1\pm\sqrt{1+t^2}$ and $1\pm t$, respectively, so
$h_i$ has a unique ground state with projection $\Pi_{\{i\}}$.
Its ground energy is $E_t=1-\sqrt{1+t^2}$ and its gap is $\delta_t=\sqrt{1+t^2}-t$.
Taking each pair as one site, set $Q_i=I-\Pi_{\{i\}}$ and, for $J>0$, define
\begin{equation*}
 H_0\coloneqq\sum_i(h_i-E_tI)+
 \sum_{i<j}J(1+j-i)^{-\alpha}Q_i(I-X_{a_j}),\qquad \alpha>1.
\end{equation*}
Each term is positive and annihilates $\bigotimes_i\Pi_{\{i\}}$. Since
$h_i-E_tI\ge\delta_t Q_i$, \eqref{eq:product-reference} holds with
$\Delta=\delta_t$, and Theorem~\ref{thm:product-circuit} applies for
$\alpha>2$. Since $\|Q_i(I-X_{a_j})\|=2$, we obtain
$C_{ij}=2J(1+|i-j|)^{-\alpha}$ for $i\ne j$. Thus for $\alpha>1$
the weak-coupling bound of Corollary~\ref{cor:weak-lattice} applies if
$4J\sum_{r\ge1}(1+r)^{-\alpha}<\delta_t$.

For a set of spins $S$, let $\widehat S=\{i:\{a_i,b_i\}\cap S\ne\varnothing\}$
be the set of pair indices. For example, $S=\{2,3\}$ gives
$\widehat S=\{1,2\}$ because it intersects the first two pairs,
whose union is $\{1,2,3,4\}$. Thus $|\widehat S|$ counts pairs.
Since each counted pair contains a distinct spin from $S$, $|\widehat S|\le |S|$.
Apply \eqref{ex:circuit-size} or \eqref{eq:weak-parent-uniform} to the pairs
indexed by $\widehat A$ and trace out the spins outside $A$. This can only
decrease the trace distance, and the size factor satisfies
$\sqrt{|\widehat A|}\le\sqrt{|A|}$. The ordering of the spins gives
$1+\dist_1(A,X)\le2(1+\dist_1(\widehat A,\widehat X))$ for $X\ne\varnothing$.
Grouping $w_S$ by $\widehat S$ gives $J_0(W_{\mathrm{pair}})\le2J_0(W)$.
Thus the powers of the distance and weak-error strength in both bounds
also hold for the original spins, with only a change of constants.

If $\widehat A$ and $\widehat X$ share a pair, then $\dist_1(A,X)\le1$,
so the distance term is bounded below by a positive constant.
For \eqref{ex:circuit-size}, if $\varepsilon J_0(W_{\mathrm{pair}})>1$,
then $\varepsilon J_0(W)>1/2$, so the weak-error term is likewise bounded
below. In either case, increasing the constant makes the bound at least
$2$, the maximum trace distance between states.
\end{example}

\begin{example}[Why anchored perturbations need a tail bound]\label{rem:impurity-uniformity}
A uniform bound on $J_0(V)$ alone gives no decay with distance from the
anchor. Take $H=\sum_zQ_z$ on qubits and let
$V_R=-2Q_x-b_RQ_xX_y$ for $R=\dist_1(x,y)>0$ and $0<b_R\le1$.
Then $V_R$ is anchored at $x$, has support $\{x,y\}$ and satisfies
$J_0(V_R)=2+b_R\le3$. The Hamiltonian $H+V_R$ commutes with $Q_x$.
When the spin at $x$ is in $|0_x\rangle$, the minimum energy is zero.
When it is in $|1_x\rangle$, $Q_x$ acts as the identity, so the terms at
$x$ and $y$ sum to $Q_y-b_RX_y-I$. Taking all spins other than $x$ in
$|0\rangle$ then gives energy $-1$. Thus every ground state $\sigma_R$
has spin $x$ in $|1_x\rangle$. In the unperturbed ground state $\Pi_\Lambda$,
the expectation of $X_y$ is zero. The one-qubit calculation in
Appendix~\ref{sec:weak-sharpness} therefore gives
\begin{equation*}
 \Tr[X_y\sigma_R]-\Tr[X_y\Pi_\Lambda]=\frac{2b_R}{\sqrt{1+4b_R^2}} .
\end{equation*}
For $b_R=1$, the expectation of $X_y$ increases by $2/\sqrt5$ for every
$R>0$, even though $J_0(V_R)\le3$. Since $J_{xy}(V_R)=b_R$, this choice
forces $g_{V_R}\ge(1+R)^\alpha$. Taking
$b_R=(1+R)^{-\alpha}$ instead gives $g_{V_R}=1$ as an admissible bound
in Theorem~\ref{thm:main-general} for $\alpha>D(D+1)$.
For the weighted norm used in \cite[Sec.~2.1.2 and Lem.~4]{BDRDF2022},
the pair term alone gives $\|V_R\|_{m_j}\ge b_R/m_j(1+R)$.
For $b_R=1$ and fixed $m_j$, this norm also grows with $R$.
\end{example}

\addtocontents{toc}{\protect\setcounter{tocdepth}{1}}
\section{\texorpdfstring{Limitations and further questions}{Limitations and further questions}}~\vspace*{-4ex}
\label{sec:scope}

\emph{Can the bound be uniform in the strength of a distant perturbation?}
For the reference Hamiltonians of Theorem~\ref{thm:main-general},
the bound for a perturbation supported entirely in $X$ contains the factor
$\sqrt{\|V_X\|\,|X|}$ (Cor.~\ref{cor:strict}). In
Theorem~\ref{thm:product-circuit}, the replacement preserves the expectation
of $V_X$ exactly at sufficient separation, giving a bound uniform in both
$\|V_X\|$ and $|X|$. Can one remove the dependence on $\|V_X\|$ for the
general reference class, even for fixed $|X|$? Example~\ref{rem:impurity-uniformity}
leaves this question open because its anchored perturbation acts at the
observation site.

\emph{Which assumptions on the reference Hamiltonian can be weakened?}
Example~\ref{ex:dimers} treats frustration within a pair of spins by taking
each pair as one site. For a fixed frustrated reference beyond this case,
subtracting $E_0(H_\Omega)I$ from each restriction can spoil the comparison
of local energies on nested regions used in \eqref{core:recursion}. What
local energy estimate could replace it? For frustration-free references,
under what weaker preparation assumptions than Assumption~\ref{ass:inverse}
can one construct replacement
maps fixing $\mu$ that satisfy the locality and energy estimates
\eqref{core:channels}--\eqref{core:seam}?

\emph{Which decay and error powers are optimal?}
The optimal decay thresholds, distance powers and weak-error powers in
Theorems~\ref{thm:main-general} and~\ref{thm:product-circuit} remain open.
For $\kappa<1$, Proposition~\ref{prop:weak-sharpness} gives matching lower bounds
for the distance and error powers of Theorem~\ref{thm:weak-parent} and
Corollary~\ref{cor:weak-lattice} over the weak-coupling class.
In the ferromagnet and cluster chain, the magnetization and stabilizer losses
are proportional to squared excitation amplitudes. Whether those models
attain the resulting distance powers remains open
(Secs.~\ref{ex:xxz} and~\ref{ex:cluster-section}). Can the sharp trace-distance
rates persist when the total coupling $\sup_i\sum_j C_{ij}$ reaches or exceeds
the on-site gap $\Delta$?

\vspace{2ex}
\noindent\emph{Acknowledgments.} We thank Sven Bachmann and Stefan Teufel for discussions and feedback
on this topic. Kai Schmidt-Brauns obtained the original long-range far-stability
result in his master's thesis \cite{SchmidtBrauns2026},
under the supervision of Tim M\"obus and \'Angela Capel, in the
Mathematical Physics group at the University of T\"ubingen and at
the University of Cambridge. The thesis was submitted on 20 July 2026.
The thesis result was developed independently of the preprints
\cite{Teufel2026,TeufelGap2026}, which appeared on 29 October 2026
during the preparation of this article. K.S. acknowledges support by the Deutsche Forschungsgemeinschaft (DFG, German Research Foundation) under Germany’s Excellence Strategy -- EXC-2111 -- 390814868. \'A.C. and T. M. would like to thank the Isaac Newton Institute for Mathematical Sciences, Cambridge, for support and hospitality during the programme Mathematics of Many-Body Entanglement, where work on this paper was undertaken. \'A.C.~and T.M.~acknowledge support from the Deutsche
Forschungsgemeinschaft (DFG, German Research Foundation), Project-ID
470903074, TRR 352, and from the Federal Ministry of Education and
Research (BMBF) and the Baden-W\"urttemberg Ministry of Science under
the Excellence Strategy of the German Federal and State Governments.
T.M.~also acknowledges DFG support under Project-ID 575156903.
This work received support through the QuantERA II Programme, which
received funding from the European Union's Horizon 2020 research and
innovation programme under Grant Agreement No.~101017733.\\[2ex]
\noindent\emph{Use of AI.}
The thesis findings were
obtained by Kai Schmidt-Brauns and developed in discussions among
the authors. No AI tools were used in the thesis. OpenAI's ChatGPT
(Astra) and Codex were subsequently used when adapting the thesis to a journal article,
identifying minor errors, and for assistance with writing, proofreading, and
extending the results.\\[2ex]
\noindent\emph{Competing interests.}
The authors declare that they have no competing interests.\\[2ex]
\noindent\emph{Data availability.}
All results are analytical. No external datasets were used.

\bibliographystyle{plainurl}
\begingroup
\raggedright
\bibliography{references_v4}
\endgroup

\appendix
\phantomsection
\addtocontents{toc}{\protect\setcounter{tocdepth}{1}}
\addcontentsline{toc}{section}{Appendix}
\addtocontents{toc}{\protect\setcounter{tocdepth}{0}}
\section{Matching lower bounds at weak coupling}\label{sec:weak-sharpness}

The distance and error exponents in Theorem~\ref{thm:weak-parent} and
Corollary~\ref{cor:weak-lattice} are already optimal for one observed spin.
In the distance examples, the field at that spin is the sum of its couplings
to the perturbed sites. Comparing a single perturbed site with a growing
box explains why a bound uniform in $|X|$ loses $D$ in the distance exponent.
Two single-spin examples attain the weak-error and excess-energy powers separately.

\begin{proposition}[Sharpness for one observed spin]\label{prop:weak-sharpness}
Fix $\Delta,g,\alpha>0$ and $0<\kappa<1$. Each bound below is attained by
a family of examples satisfying the hypotheses of Theorem~\ref{thm:weak-parent} with these
parameters and one observed spin, $A=\{0\}$. Parts \textup{(i)} and \textup{(ii)}
use the reference Hamiltonian \eqref{ex:weak-sharp-star} on two spins and on
a lattice box, respectively. Parts \textup{(iii)} and \textup{(iv)} use a single
spin with $H_0=\Delta Q$, where $Q=|1\rangle\langle1|$.
In each bound, $c>0$ is independent of the volume,
the distance $R$ and the error parameters.
\begin{enumerate}[label=\textup{(\roman*)},nosep]
\item For $|X|=1$ and fixed $\|V_X\|$, the perturbed ground state $\sigma$
satisfies $\|\sigma_A-\Pi_A\|_1\ge c(1+R)^{-\alpha}$ at arbitrarily large
distances $R=\dist(A,X)$, with $W=0$.
\item On lattice boxes in $\mathbb Z^D$ with $\alpha>D$, there are sets $X$
at arbitrarily large distances $R$ for which
$\|\sigma_A-\Pi_A\|_1\ge c(1+R)^{-(\alpha-D)}$, again for a ground state
with $W=0$. Here $J_0(V_X)$ is fixed and $|X|=(R+1)^D$.
\item With $V_X=0$ and $W=-X_0$ (so $J_0(W)=1$), the ground state $\sigma$ of $H_0-\varepsilon X_0$
satisfies $\|\sigma_A-\Pi_A\|_1\ge c\varepsilon/\Delta$ for sufficiently small $\varepsilon>0$.
\item For the unperturbed $H_0$, every $0\le\Eex\le\Delta$ is attained by a state
$\sigma$ of excess energy $\Eex$ with $\|\sigma_A-\Pi_A\|_1=2\sqrt{\Eex/\Delta}$.
\end{enumerate}
\end{proposition}

\begin{proof}
\emph{Ground-state change of one spin in a transverse field.}
Let $X_0,Z_0$ denote the Pauli matrices at the observed site $0$ and set
$Q=(I-Z_0)/2=|1\rangle\langle1|$. The Hamiltonian $\Delta Q$ has
ground state $|0\rangle$ and gap $\Delta$. Adding a field $-bX_0$,
$b\ge0$, gives a ground state $\rho_b$ with Bloch vector
$(2b,0,\Delta)/\sqrt{\Delta^2+4b^2}$. The change in the ground state has trace norm
\begin{equation}\label{ex:weak-sharp-response}
 \|\rho_b-|0\rangle\langle0|\|_1
 =\sqrt{2\left(1-\frac{\Delta}{\sqrt{\Delta^2+4b^2}}\right)}
 =2b/\Delta+O((b/\Delta)^3)\qquad(b\to0).
\end{equation}
The magnetization loss is $1-\Tr[Z_0\rho_b]=\tfrac12\|\rho_b-|0\rangle\langle0|\|_1^2$.
In \textup{(i)} and \textup{(ii)} we use \eqref{ex:weak-sharp-response} with
the field generated by distant spins. In \textup{(iii)} the weak error
applies the field directly, with $b=\varepsilon$.

\emph{Distance lower bounds.}
Place one qubit at each site of a finite metric space $\Lambda$ and label the observed site $0$. Set
$J_x=j(1+\dist(0,x))^{-\alpha}$ for $x\ne0$. Choose $0<2j\le g$ with
$2\sum_{x\ne0}J_x\le\kappa\Delta$, and take
\begin{equation}\label{ex:weak-sharp-star}
 H_0=\Delta\sum_{x\in\Lambda}Q_x+
       \sum_{x\ne0}J_xQ_x(I-X_0).
\end{equation}
All terms are positive and annihilate the product state $\Pi_\Lambda$.
The only nonzero coupling entries are $C_{0x}=C_{x0}=2J_x$, so
\eqref{eq:weak-parent-inputs} holds.

Fix $M>\Delta+2j$ and set $V_X=-M\sum_{x\in X}Q_x$ for $X\subseteq\Lambda\setminus\{0\}$.
All $Q_x$ with $x\ne0$ commute with $H_0+V_X$. Changing only the eigenvalue
of $Q_x$ from $0$ to $1$ adds
$(\Delta-M\mathbf1_X(x))I+J_x(I-X_0)$ to the Hamiltonian on spin $0$.
Since $0\le J_x(I-X_0)\le2jI$, this change is strictly negative for
$x\in X$ and strictly positive for $x\notin X$. Thus precisely the spins in
$X$ have eigenvalue one in the ground state. Up to a scalar, the Hamiltonian
on spin $0$ is then $\Delta Q_0-B_X X_0$ with $B_X=\sum_{x\in X}J_x$,
so $\sigma_{\{0\}}=\rho_{B_X}$.

For \textup{(i)}, take $\Lambda=\{0,x\}$, $\dist(0,x)=R\ge1$, $X=\{x\}$ and
$2j\le\kappa\Delta$. Then $\|V_X\|=M$ and $B_X=j(1+R)^{-\alpha}$.
For \textup{(ii)}, choose $j>0$ small enough that
$2j\sum_{x\in\mathbb Z^D\setminus\{0\}}(1+\dist_1(0,x))^{-\alpha}\le\kappa\Delta$,
which is possible for $\alpha>D$ by \eqref{eq:lattice-counts}. In a box
containing $0$ and $X=\{R,\ldots,2R\}\times\{0,\ldots,R\}^{D-1}$, the
$(R+1)^D$ sites of $X$ have distances between $R$ and $(D+1)R$ from $0$. Hence
\begin{equation}\label{ex:weak-sharp-box-field}
 \frac{j(R+1)^D}{(1+(D+1)R)^\alpha}
 \le B_X\le\frac{j(R+1)^D}{(1+R)^\alpha}.
\end{equation}
Here $J_0(V_X)=M$ and $\|V_X\|=M|X|$. Inserting the two fields into
\eqref{ex:weak-sharp-response} proves \textup{(i)} and \textup{(ii)}.
A singleton at distance $R$ gives \textup{(i)} on the same lattice boxes.

\emph{Weak errors and excess energy.}
For \textup{(iii)}, take $H_0=\Delta Q$ and $W=-X_0$ on one qubit.
Then $J_0(W)=1$ and \eqref{ex:weak-sharp-response} applies with $b=\varepsilon$.
For \textup{(iv)}, the state
$|\psi\rangle=\sqrt{1-\Eex/\Delta}\,|0\rangle+\sqrt{\Eex/\Delta}\,|1\rangle$
has energy $\Eex$ for $H_0$ and satisfies
\begin{equation}\label{ex:weak-sharp-excess}
 \bigl\||\psi\rangle\langle\psi|-|0\rangle\langle0|\bigr\|_1
 =2\sqrt{1-|\langle0|\psi\rangle|^2}=2\sqrt{\Eex/\Delta}.
\end{equation}
The projection $I-Q$ gives exact interior agreement, $Q=H_0/\Delta$ gives
\eqref{eq:coercivity} with $d_g=0$, and the identity prepares the reference state.
Thus \textup{(iv)} also attains the excess-energy power in
Theorem~\ref{thm:main-general} for $d_g=0$ and in
Theorem~\ref{thm:product-circuit} with $U=I$.
\end{proof}

\section{Proofs for the one-step energy comparison}
\label{app:energy-comparison}

We prove Lemma~\ref{lem:cut-geometry} and Proposition~\ref{core:comparison}
using the setup of Section~\ref{sec:cut-comparison}.

\subsection{Geometry and pair sums}\label{app:cut-geometry}

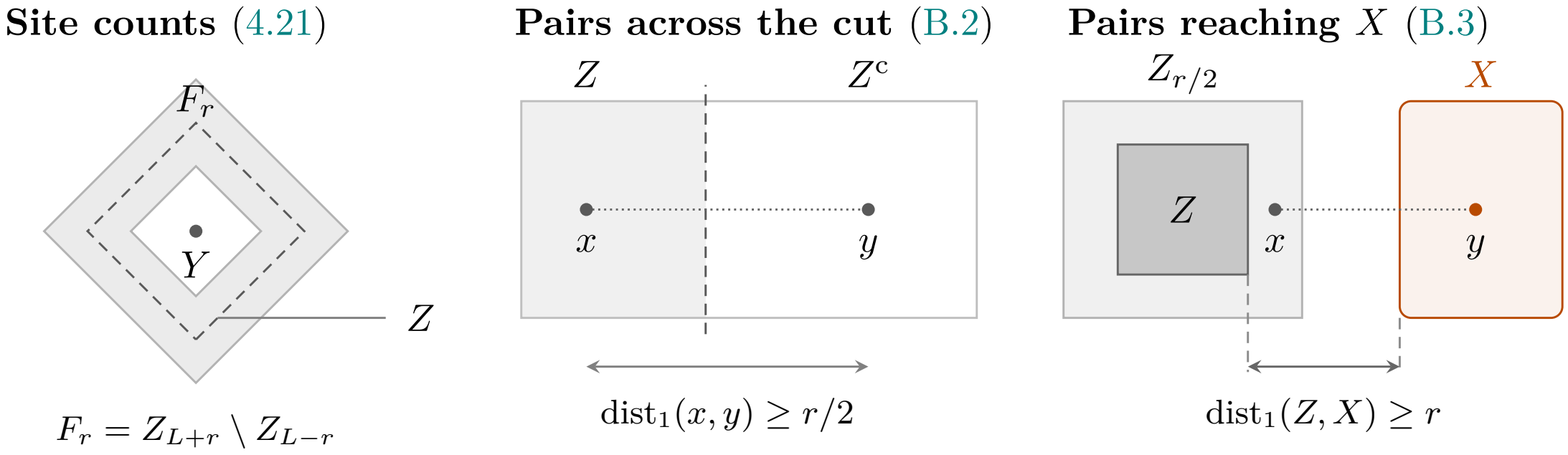
\begin{figure}[!htbp]
\centering
\begin{tikzpicture}[paperfigure]
 \node[figureheading] at (0,3.8) {Site counts \eqref{core:collar}};
 \node[figureheading] at (4.7,3.8) {Pairs across the cut \eqref{core:cross-pairs}};
 \node[figureheading] at (9.8,3.8) {Pairs reaching $X$ \eqref{core:anchored-pairs}};
 \fill[black!8] (1.9,.5)--(3.3,1.9)--(1.9,3.3)--(.5,1.9)--cycle;
 \fill[white] (1.9,1.3)--(2.5,1.9)--(1.9,2.5)--(1.3,1.9)--cycle;
 \draw[black!30] (1.9,.5)--(3.3,1.9)--(1.9,3.3)--(.5,1.9)--cycle;
 \draw[black!30] (1.9,1.3)--(2.5,1.9)--(1.9,2.5)--(1.3,1.9)--cycle;
 \draw[black!65,densely dashed] (1.9,.9)--(2.9,1.9)--(1.9,2.9)--(.9,1.9)--cycle;
 \fill[black!65] (1.9,1.9) circle (1.7pt);
 \node[anchor=north] at (1.9,1.85) {$Y$};
 \node at (1.9,3.1) {$F_r$};
 \draw[black!50] (2.1,1.1)--(3.65,1.1);
 \node[anchor=west] at (3.7,1.1) {$Z$};
 \node[font=\footnotesize] at (1.9,.05) {$F_r=Z_{L+r}\setminus Z_{L-r}$};
 \fill[black!6] (4.9,1.1) rectangle (6.6,3.1);
 \draw[black!25] (4.9,1.1) rectangle (9.1,3.1);
 \draw[black!65,densely dashed] (6.6,.95)--(6.6,3.25);
 \node at (5.5,3.35) {$Z$};
 \node at (8.1,3.35) {$Z^{\mathrm c}$};
 \draw[black!60,densely dotted] (5.5,2.1)--(8.1,2.1);
 \fill[black!65] (5.5,2.1) circle (1.7pt);
 \fill[black!65] (8.1,2.1) circle (1.7pt);
 \node[anchor=north] at (5.5,2) {$x$};
 \node[anchor=north] at (8.1,2) {$y$};
 \draw[black!50,<->] (5.5,.65)--(8.1,.65);
 \node[font=\footnotesize,anchor=north] at (6.8,.5)
  {$\dist_1(x,y)\ge r/2$};
 \draw[draw=black!30,fill=black!6] (9.9,1.1) rectangle (12.1,3.1);
 \draw[draw=black!60,fill=black!22] (10.4,1.5) rectangle (11.6,2.7);
 \node at (11,2.1) {$Z$};
 \node at (11,3.35) {$Z_{r/2}$};
 \draw[draw=DistantError,fill=DistantError!7,rounded corners=3pt]
  (13,1.1) rectangle (14.5,3.1);
 \node[text=DistantError] at (13.75,3.35) {$X$};
 \draw[black!60,densely dotted] (11.85,2.1)--(13.7,2.1);
 \fill[black!65] (11.85,2.1) circle (1.7pt);
 \fill[DistantError] (13.7,2.1) circle (1.7pt);
 \node[anchor=north] at (11.85,2) {$x$};
 \node[anchor=north] at (13.7,2) {$y$};
 \draw[black!45,densely dashed] (11.6,1.5)--(11.6,.6) (13,1.1)--(13,.6);
 \draw[black!60,<->] (11.6,.65)--(13,.65);
 \node[font=\footnotesize,anchor=north] at (12.3,.5)
  {$\dist_1(Z,X)\ge r$};
\end{tikzpicture}
\caption{Regions in Lemma~\ref{lem:cut-geometry} and representative pairs in Lemma~\ref{lem:cut-pair-sums}.}
\label{fig:cut-geometry}
\end{figure}

We use the neighbourhoods and boundary layers in \eqref{core:cube-collar}
and the tail sums in \eqref{core:tails}. Figure~\ref{fig:cut-geometry}
illustrates the geometric estimates.

\begin{proof}[Proof of Lemma~\ref{lem:cut-geometry}]
For every $m\in\mathbb N_0$, each site at distance $m$ from $Y$
belongs to $\mathsf S_m(y)$ for some $y\in Y$.
The lattice-shell bound \eqref{eq:lattice-counts} therefore gives
\begin{equation}\label{eq:cut-layer-count}
 |\{x\in\Lambda:\dist_1(x,Y)=m\}|
 \le\sum_{y\in Y}|\mathsf S_m(y)|
 \smproofby{\eqref{eq:lattice-counts}}{\le} 2^D|Y|(1+m)^{D-1}.
\end{equation}
Summing over $0\le m\le L$ or $L-r<m\le L+r$ proves
\eqref{core:collar}.

For the tail bounds, interchanging the nonnegative sums gives
$\sum_{k\ge1}T_f(k)=2^D\sum_{n\ge1}n(1+n)^{D-1}f(n)$,
which proves the finiteness criterion. For the power-law function,
comparison with an integral bounds $T_f(u)$ by
$Cg(1+u)^{D-\alpha}$. Summing this bound over depths in
\eqref{core:tails} proves \eqref{eq:power-law-tails}
(see \cite[Sec.~8.1.1 and Eqs.~(8.52)--(8.54)]{NSY2019} for background).
\end{proof}

\begin{lemma}[Pair sums at a cut]\label{lem:cut-pair-sums}
Let $Y$ be a nonempty subset of a finite region $\Lambda\subset\mathbb Z^D$,
$r\in8\mathbb N$, $L\in\mathbb N$ with $L\ge r\ge8$, and $Z=Z_L(Y)\ne\Lambda$.
For every nonnegative function $f$ with $\Phi_f(r)<\infty$,
\begin{equation}\label{core:cross-pairs}
 \sum_{\substack{x\in Z,\,y\in Z^{\mathrm c}\\ \dist_1(x,y)\ge r/2}}f(\dist_1(x,y))
 \le C_D|Y|(1+L)^{D-1}\Phi_f(r).
\end{equation}
If $X\subseteq\Lambda$ and $\dist_1(X,Z)\ge r$, then
\begin{equation}\label{core:anchored-pairs}
 \sum_{x\in (Z_L(Y))_{r/2},\,y\in X}f(\dist_1(x,y))
 \le C_D|Y|(1+L)^{D-1}\Phi_f(r).
\end{equation}
Here $(Z_L(Y))_{r/2}=\{x\in\Lambda:\dist_1(x,Z)\le r/2\}$, and $C_D$ depends only on $D$.
\end{lemma}
\begin{proof}
For $x\in Z$, define its inward layer index $k(x)\coloneqq L-\dist_1(x,Y)+1$.
By \eqref{eq:cut-layer-count}, each layer
$\{x\in Z:k(x)=k\}$ contains at most $C_D|Y|(1+L)^{D-1}$ sites.
For $y\in Z^{\mathrm c}$ we have $\dist_1(y,Y)\ge L+1$, so the triangle inequality gives
$\dist_1(x,y)\ge\dist_1(y,Y)-\dist_1(x,Y)\ge k(x)$.
Thus each site contributes at most $T_f(\max\{r/2,k(x)\})$ to
\eqref{core:cross-pairs}. Summing over depths bounds its left-hand side by
\begin{equation*}
 C_D|Y|(1+L)^{D-1}
 \biggl(rT_f(r/2)+\sum_{k\ge\max\{1,\lfloor r/2\rfloor\}}T_f(k)\biggr),
\end{equation*}
which is bounded by the claimed right-hand side.

For \eqref{core:anchored-pairs}, the part $x\in Z$ follows from
\eqref{core:cross-pairs}. The remaining sites satisfy
$L<\dist_1(x,Y)\le L+r/2$, so their number is at most
$C_D|Y|(1+L)^{D-1}(1+r)$. Each is at distance at least $r/2$
from $X$ and contributes at most $T_f(r/2)$. Adding these contributions
and using \eqref{core:tails} proves \eqref{core:anchored-pairs}.
\end{proof}

\FloatBarrier
\subsection{Energy change at one cut}\label{app:cut-comparison}

\begin{proof}[Proof of Proposition~\ref{core:comparison}]
First recall that
\begin{equation*}
 K=H+V+\varepsilon W\qquad\text{with}\qquad H=\sum_{\varnothing\ne S\subseteq\Lambda}h_S.
\end{equation*}
We first estimate the change in the reference energy,
\begin{equation*}
 \Tr\bigl[H(\Sigma_Z\rho-\rho)\bigr]
 =\sum_{\varnothing\ne S\subseteq\Lambda}
       \Tr\bigl[h_S(\Sigma_Z\rho-\rho)\bigr],
\end{equation*}
and add the perturbation costs afterwards. To bound this sum, partition
the supports $S$ according to their position relative to the boundary
layer and their diameter. With $Z\coloneqq Z_L(Y)$ and $F_t\coloneqq F_{L,t}(Y)$,
define the five classes
\begin{equation}\label{core:complete-partition}
\begin{array}{ll}
 \mathcal A&\coloneqq\{S\colon S\subset Z\setminus F_{r/2}\},\\
 \mathcal B&\coloneqq\{S\colon S\subset Z^{\mathrm c}\setminus F_{r/2}\},\\
 \mathcal C&\coloneqq\{S\colon S\cap F_{r/2}\ne\varnothing,\quad\diam S<r/4\},\\
 \mathcal D&\coloneqq\{S\colon S\cap F_{r/2}\ne\varnothing,\quad\diam S\ge r/4\},\\
 \mathcal E&\coloneqq\{S\colon S\cap F_{r/2}=\varnothing,\quad
                          S\cap Z\ne\varnothing,\quad S\cap Z^{\mathrm c}\ne\varnothing\}.
\end{array}
\end{equation}
We bound each part using the estimate indicated in
Figure~\ref{fig:energy-partition}. In particular, a term may cross
the cut without a support site in the boundary layer.

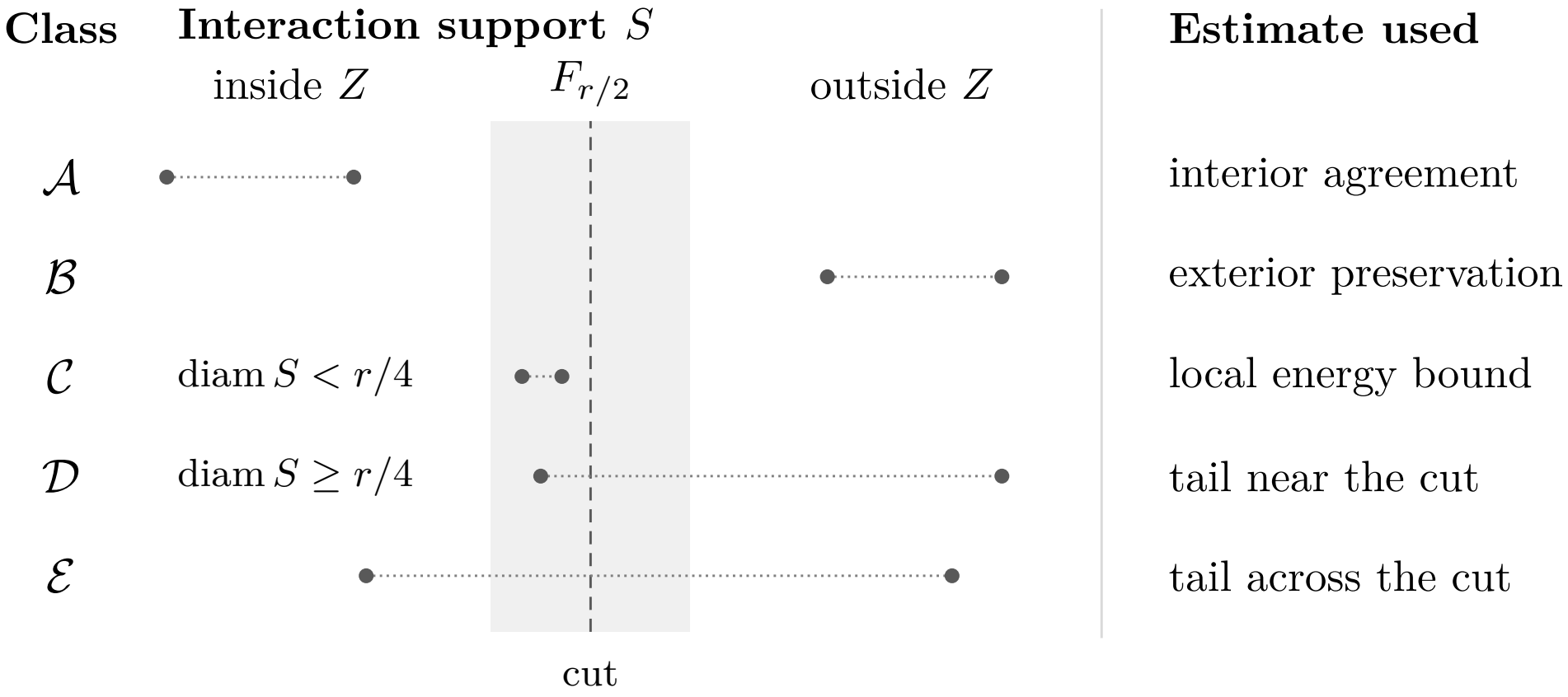
\begin{figure}[tb]
\centering
\begin{tikzpicture}[paperfigure]
 \node[figureheading,anchor=center] at (.25,5) {Class};
 \node[figureheading] at (1.05,5) {Interaction support $S$};
 \node[figureheading] at (9,5) {Estimate used};
 \fill[black!6] (3.7,.15) rectangle (5.3,4.25);
 \draw[black!65,densely dashed] (4.5,.15)--(4.5,4.25);
 \draw[black!15] (8.6,.1)--(8.6,5.15);
 \node at (2.1,4.55) {inside $Z$};
 \node at (4.5,4.55) {$F_{r/2}$};
 \node at (7,4.55) {outside $Z$};
 \node[font=\footnotesize,anchor=north] at (4.5,.05) {cut};
 \foreach \label/\y in {\mathcal A/3.8,\mathcal B/3,\mathcal C/2.2,\mathcal D/1.4,\mathcal E/.6}{
  \node[font=\normalsize] at (.25,\y) {$\label$};
 }
 \foreach \a/\b/\y in {1.1/2.6/3.8,6.4/7.8/3,3.95/4.27/2.2,4.1/7.8/1.4,2.7/7.4/.6}{
  \draw[black!50,densely dotted] (\a,\y)--(\b,\y);
  \fill[black!65] (\a,\y) circle (1.7pt);
  \fill[black!65] (\b,\y) circle (1.7pt);
 }
 \node[anchor=west,font=\footnotesize] at (1.05,2.2) {$\diam S<r/4$};
 \node[anchor=west,font=\footnotesize] at (1.05,1.4) {$\diam S\ge r/4$};
 \node[anchor=west] at (9,3.8) {interior agreement};
 \node[anchor=west] at (9,3) {exterior preservation};
 \node[anchor=west] at (9,2.2) {local energy bound};
 \node[anchor=west] at (9,1.4) {tail near the cut};
 \node[anchor=west] at (9,.6) {tail across the cut};
\end{tikzpicture}
\caption{Two-site representatives of the classes in \eqref{core:complete-partition}.
Only the dots belong to the interaction support.}
\label{fig:energy-partition}
\end{figure}

\emph{Class $\mathcal A$: Interior terms away from the cut.}
Since $Z\setminus F_r\subseteq Z\setminus F_{r/2}$, every nonempty support
$S\subseteq Z\setminus F_r$ belongs to $\mathcal A$. Positivity of
$h_S$ gives
\begin{equation*}
 \sum_{S\in\mathcal A}\Tr[h_S\rho]
 \ge\sum_{\varnothing\ne S\subseteq Z\setminus F_r}\Tr[h_S\rho]
 =E(Z\setminus F_r,\rho).
\end{equation*}
For the output energy, subtract the zero reference expectation
$\Tr[h_S\mu]=0$ and apply the first bound in \eqref{core:channels}.
Using $\sum_{S\ni x}\|h_S\|\le J_0(H)$ gives
\begin{equation*}
 \sum_{S\in\mathcal A}\Tr[h_S\Sigma_Z\rho]
 \ \smproofby{\eqref{core:energy}}{=}\ \sum_{S\in\mathcal A}\Tr\bigl[h_S(\Sigma_Z\rho-\mu)\bigr]\ \smproofby{\eqref{core:channels}}{\le}\  C J_0(H)\sum_{\substack{x\in Z\setminus F_{r/2}\\y\in Z^{\mathrm c}}}
          f_q(\dist_1(x,y)).
\end{equation*}
For every pair in this sum, $\dist_1(x,Y)\le L-r/2$ and $\dist_1(y,Y)>L$.
By the triangle inequality, $\dist_1(x,y)\ge\dist_1(y,Y)-\dist_1(x,Y)>r/2$.
Equation~\eqref{core:cross-pairs} therefore
bounds the output energy by $C|Y|(1+L)^{D-1}\Phi_{f_q}(r)$.
Subtracting the input energy gives the class $\mathcal A$ contribution
to \eqref{core:away-energy} below.

\emph{Class $\mathcal B$: Exterior terms away from the cut.}
The second bound in \eqref{core:channels} directly controls the energy
change. Summing as above gives
\begin{equation*}
 \sum_{S\in\mathcal B}\bigl|\Tr\bigl[h_S(\Sigma_Z\rho-\rho)\bigr]\bigr|
 \le C J_0(H)\sum_{\substack{x\in Z^{\mathrm c}\setminus F_{r/2}\\y\in Z}}
          f_q(\dist_1(x,y)).
\end{equation*}
These pairs also have distance greater than $r/2$, so
\eqref{core:cross-pairs} gives the same bound.
Combining both classes and absorbing $J_0(H)$ into $C$, we obtain
\begin{equation}\label{core:away-energy}
 \sum_{S\in\mathcal A\cup\mathcal B}\Tr\bigl[h_S(\Sigma_Z\rho-\rho)\bigr]
 \le -E(Z\setminus F_r,\rho)+C|Y|(1+L)^{D-1}\Phi_{f_q}(r).
\end{equation}

\emph{Class $\mathcal C$: Short supports intersecting the boundary layer.}
For each $S\in\mathcal C$, choose a site $x(S)\in S\cap F_{r/2}$.
Since $\Tr[h_S\rho]\ge 0$ due to positivity, Lemma~\ref{lem:short-term} gives
\begin{equation*}
 \Tr\bigl[h_S(\Sigma_Z\rho-\rho)\bigr]
 \ \smproofby{\eqref{core:term}}{\le}\ 2\|h_S\|\Bigl(G_{\mathrm{cut}}(r)E(B_{r/2}(x(S)),\rho)
       +|S|a_{\mathrm{cut}}(r)+b_{\mathrm{cut}}(r)\Bigr).
\end{equation*}
For the energy term, group supports by $x(S)$ and use
$\sum_{S\ni x}\|h_S\|\le J_0(H)$. Its total contribution is at most
\begin{equation*}
 2J_0(H)G_{\mathrm{cut}}(r)\sum_{x\in F_{r/2}}E(B_{r/2}(x),\rho)
 \le C J_0(H)G_{\mathrm{cut}}(r)(1+r)^D E(F_r,\rho).
\end{equation*}
For $x\in F_{r/2}$ and $y\in B_{r/2}(x)$, the triangle inequality
gives $\left|\dist_1(y,Y)-\dist_1(x,Y)\right|\le r/2$. Hence $B_{r/2}(x)\subset F_r$.
Each interaction term $h_T$ is counted at most $C_D(1+r)^D$ times:
for any fixed $y\in T$, every ball containing $T$ has its centre in
$B_{r/2}(y)$. Since $\Tr[h_T\rho]\ge0$, this gives the stated energy bound.

Since $|S|\ge1$, the two errors sum to at most
$2(a_{\mathrm{cut}}(r)+b_{\mathrm{cut}}(r))\sum_{S\in\mathcal C}|S|\|h_S\|$.
Every site of $S$ is less than $r/4$ from $x(S)\in F_{r/2}$, so the
triangle inequality gives $S\subset F_{3r/4}$. Counting each support once per site gives
\begin{equation*}
 \sum_{S\in\mathcal C}|S|\|h_S\|
 =\sum_{x\in F_{3r/4}}\sum_{\substack{S\in\mathcal C\colon x\in S}}
                      \|h_S\|
 \smproofby{\eqref{eq:interaction}}{\le} J_0(H)|F_{3r/4}|.
\end{equation*}
Combining these bounds with \eqref{core:collar} and the definition
of $A(r)$ in \eqref{core:profiles} proves
\begin{equation}\label{core:short-energy}
 \sum_{S\in\mathcal C}\Tr\bigl[h_S(\Sigma_Z\rho-\rho)\bigr]
 \le A(r)E(F_r,\rho)
      +C|Y|(1+L)^{D-1}(1+r)(a_{\mathrm{cut}}(r)+b_{\mathrm{cut}}(r)).
\end{equation}

\emph{Class $\mathcal D$: Long supports intersecting the boundary layer.}
Since $0\le h_S\le\|h_S\|I$, each term satisfies
\begin{equation*}
 \Tr\bigl[h_S(\Sigma_Z\rho-\rho)\bigr]
 =\Tr[h_S\Sigma_Z\rho]-\Tr[h_S\rho]
 \le\Tr[h_S\Sigma_Z\rho]\le\|h_S\|.
\end{equation*}
For each $S\in\mathcal D$, choose a site
$x\in S\cap F_{r/2}$. Two sites of $S$ are at least $r/4$ apart, so
at least one of them lies at distance $r/8$ or more from $x$ by the
triangle inequality. Thus every such support is counted in the pair sum
below. Using \eqref{core:pair} and the shell bound \eqref{eq:lattice-counts}, we obtain
\begin{equation*}
 \sum_{S\in\mathcal D}\|h_S\|
 \le \sum_{x\in F_{r/2}}\sum_{y:\,\dist_1(x,y)\ge r/8}
       \sum_{S\supseteq\{x,y\}}\|h_S\|
 \ \smproofby{(\ref{core:pair}, \ref{eq:lattice-counts})}{\le}\  |F_{r/2}|T_{f_H}(r/8).
\end{equation*}
The layer-size estimate \eqref{core:collar} now gives
\begin{equation}\label{core:long-layer-energy}
 \sum_{S\in\mathcal D}\Tr\bigl[h_S(\Sigma_Z\rho-\rho)\bigr]
 \le C|Y|(1+L)^{D-1}(1+r)T_{f_H}(r/8).
\end{equation}

\emph{Class $\mathcal E$: Supports crossing the cut and disjoint from the boundary layer.}
Each $S\in\mathcal E$ contains sites $x\in Z$ and $y\in Z^{\mathrm c}$, but no
site in $F_{r/2}$. Hence $\dist_1(x,Y)\le L-r/2$ and $\dist_1(y,Y)>L$.
By the triangle inequality, $\dist_1(x,y)\ge\dist_1(y,Y)-\dist_1(x,Y)>r/2$.
As in class $\mathcal D$, the energy increase is at most $\|h_S\|$.
Summing over all such pairs counts each support at least once.
The pair bound \eqref{core:pair} and the sum estimate \eqref{core:cross-pairs}
therefore give
\begin{equation}\label{core:crossing-energy}
 \sum_{S\in\mathcal E}\Tr\bigl[h_S(\Sigma_Z\rho-\rho)\bigr]
 \ \smproofby{\eqref{core:pair}}{\le} \sum_{\substack{x\in Z,\,y\in Z^{\mathrm c}\\\dist_1(x,y)\ge r/2}}
          f_H(\dist_1(x,y))
 \,\smproofby{\eqref{core:cross-pairs}}{\le}\, C|Y|(1+L)^{D-1}\Phi_{f_H}(r).
\end{equation}

By \eqref{core:tails}, $(1+r)T_{f_H}(r/8)\le\Phi_{f_H}(r)$,
so the same tail bounds the contributions of classes $\mathcal D$ and
$\mathcal E$. Adding \eqref{core:away-energy}--\eqref{core:crossing-energy}
and using the definition of $q_H$ in \eqref{core:profiles} gives
\begin{equation}
 \Tr[H(\Sigma_Z\rho-\rho)]
 \le{}-E(Z\setminus F_r,\rho)+A(r)E(F_r,\rho)
      +C|Y|(1+L)^{D-1}q_H(r).
 \label{core:cut-energy}
\end{equation}

\emph{Perturbation terms far from $Z$.}
We use the exterior estimate in \eqref{core:channels} for both types of
distant perturbation (strictly supported $V_X$ and anchored $V=\sum_S v_S$).
In the first case, $\dist_1(X,Z)\ge R/2>0$. For each $x\in X$, the sum
over $y\in Z$ is therefore bounded by $T_{f_q}(R/2)$, giving
\begin{equation*}
 \bigl|\Tr[V_X(\Sigma_Z\rho-\rho)]\bigr|
 \ \smproofby{\eqref{core:channels}}{\le}\  C\|V_X\|\sum_{x\in X,\,y\in Z}f_q(\dist_1(x,y))
 \,\smproofby{\eqref{core:tails}}{\le}\, C\|V_X\|\,|X|T_{f_q}(R/2)=d_R
\end{equation*}
as in \eqref{core:strict}. For anchored $V$, apply the same estimate to each $v_S$ with
$\dist_1(S,Z)>r/2$. Group terms by $x\in S$ and use
$\sum_{S\ni x}\|v_S\|\le J_0(V)$. The remaining pairs lie on
opposite sides of the cut at distance greater than $r/2$, so
\eqref{core:cross-pairs} gives
\begin{equation*}
 \sum_{S:\,\dist_1(S,Z)>r/2}\bigl|\Tr[v_S(\Sigma_Z\rho-\rho)]\bigr|
 \le C J_0(V)|Y|(1+L)^{D-1}\Phi_{f_q}(r).
\end{equation*}

\emph{Anchored perturbation terms close to $Z$.}
Each remaining nonzero term has a site $x\in S$ within $r/2$ of $Z$
and, by anchoring, a site $y\in S\cap X$. The triangle inequality gives
$\dist_1(x,y)\ge\dist_1(X,Z)-\dist_1(x,Z)\ge r/2$.
The absolute change in the expectation of $v_S$ is at most $2\|v_S\|$.
Counting each support by at least one such pair and applying
\eqref{core:anchored} gives
\begin{equation*}
 \sum_{S:\,\dist_1(S,Z)\le r/2}\bigl|\Tr[v_S(\Sigma_Z\rho-\rho)]\bigr|
 \le 2\sum_{\substack{x:\,\dist_1(x,Z)\le r/2\\y\in X}} f_V(\dist_1(x,y)).
\end{equation*}
By \eqref{core:anchored-pairs}, this is at most
$C|Y|(1+L)^{D-1}\Phi_{f_V}(r)$. Adding the far and close
contributions proves the anchored bound
\begin{equation}
 \bigl|\Tr[V(\Sigma_Z\rho-\rho)]\bigr|
 \le C|Y|(1+L)^{D-1}(\Phi_{f_V}(r)+J_0(V)\Phi_{f_q}(r)).
 \label{core:anchored-cost}
\end{equation}
\emph{Weak error.} For $S\cap Z\ne\varnothing$, the expectation of $w_S$ changes
by at most $2\|w_S\|$. Counting each such support at least once bounds
their total contribution by $2\sum_{x\in Z}\sum_{S\ni x}\|w_S\|\le2J_0(W)|Z|$.
For exterior supports, apply \eqref{core:channels} to $w_S$ and sum
first over $S\ni x$, using $\sum_{S\ni x}\|w_S\|\le J_0(W)$.
For each $y\in Z$, the sum over exterior sites is bounded by the
full tail $T_{f_q}(0)$ in \eqref{core:tails}. Hence
\begin{equation*}
 \sum_{S\subseteq Z^{\mathrm c}}\bigl|\Tr[w_S(\Sigma_Z\rho-\rho)]\bigr|
 \ \smproofby{\eqref{core:channels}}{\le}\  C J_0(W)\sum_{y\in Z,\,x\in Z^{\mathrm c}}f_q(\dist_1(x,y))
 \,\smproofby{\eqref{core:tails}}{\le}\, C J_0(W)|Z|T_{f_q}(0).
\end{equation*}
Adding the two bounds and multiplying by $\varepsilon$ gives
\begin{equation}\label{core:weak-error-cost}
 \bigl|\Tr[\varepsilon W(\Sigma_Z\rho-\rho)]\bigr|\le C\varepsilon J_0(W)|Z|.
\end{equation}
Adding \eqref{core:weak-error-cost} and the bound for $V$ to the
reference-energy estimate \eqref{core:cut-energy} proves \eqref{core:total-cut}.

If $V=0$ and $Z=\Lambda$, then $\Sigma_\Lambda\rho=\mu$ and $\Tr[H\mu]=0$,
so the reference energy changes by $-E(\Lambda,\rho)$. The remaining
change is bounded by $|\varepsilon\Tr[W(\mu-\rho)]|\le2\varepsilon\|W\|
\le2\varepsilon J_0(W)|\Lambda|$.
\end{proof}

\FloatBarrier

\section{Proofs for the spin models}\label{app:spin-models}

\subsection{Polarized long-range ferromagnets}\label{app:xxz-proof}

\begin{proof}[Proof of Proposition~\ref{prop:xxz}]
The singlet projection satisfies $4P^-_{ij}=I-X_iX_j-Y_iY_j-Z_iZ_j$.
Substitution into \eqref{ex:xxz-hamiltonian} gives the decomposition
in \eqref{ex:xxz-positive}.
Both summands are positive and annihilate $|0_i0_j\rangle$.
Since $\Delta Q_i\ge0$ and $Q_i|0_i\rangle=0$, every term of $H$
annihilates the polarized state, proving Assumption~\ref{ass:reference}.
On the singlet, the operators $P^-_{ij}$ and $I-Z_iZ_j$ attain their
largest eigenvalues, $1$ and $2$, respectively, which gives the norm in \eqref{ex:xxz-positive}.
Since $k_{ij}$ is the only term acting on both $i$ and $j$,
$C_{ij}=J_{ij}(H)=\|k_{ij}\|=(\eta+1)J_{ij}/2$ for $i\ne j$.
This gives the stated decay constant and reduces the row-sum bound
in \eqref{eq:weak-parent-inputs} to \eqref{ex:xxz-row}.
Since $\alpha>D$, the lattice sum below is finite by \eqref{eq:lattice-counts}.
For the power-law exchange above, summing over displacements $z=j-i$ shows
that \eqref{ex:xxz-row} holds whenever
\begin{equation*}
 J_*\sum_{z\in\mathbb Z^D\setminus\{0\}}(1+\|z\|_1)^{-\alpha}
 <\frac{2\Delta}{\eta+1}.
\end{equation*}
For any fixed $J_*$, the same sum bounds $\sup_i\sum_{j\ne i}J_{ij}$ uniformly
in $\Lambda$, so $J_0(H)\le\Delta+(\eta+1)\sup_i\sum_{j\ne i}J_{ij}/2$
is uniform as well.

Taking $U=I$ and $a=0$ in
Proposition~\ref{prop:circuit-parents} gives $G_\Omega=\Pi_\Omega$ and
$H_\Omega\ge\Delta(I-\Pi_\Omega)$. Since $H_\Omega\Pi_\Omega=0$,
$|0_\Omega\rangle$ spans $\ker H_\Omega$.
For $\eta=1$, the symmetric superposition of states with one spin
reversed in $\Omega$ is annihilated by every singlet projection and
has field energy $\Delta$.
For Assumption~\ref{ass:local}, take $\Omega=B_r(x)$ and $P_{x,r}=\Pi_\Omega$.
Then $I-P_{x,r}\le\Delta^{-1}H_\Omega$ gives \eqref{eq:coercivity} with $d_g=0$.
The only state on $\Omega$ supported in $\Pi_\Omega$ is $\Pi_\Omega$ itself,
so the trace distance in \eqref{eq:obc} vanishes for every $k$ and we may take $d_o=0$.
For Assumption~\ref{ass:inverse}, $\Pi_\Lambda$ is already a product state,
so we take one-dimensional auxiliary spaces, $U(t)=I$ and $Q(t)=0$.

Writing $|i\rangle\coloneqq X_i|0_\Lambda\rangle$ for the state with only spin $i$ reversed, one finds
$\langle k|[k_{ij},k_{jk}]|i\rangle=-J_{ij}J_{jk}/4$ for distinct
$i,j,k$, which proves the noncommutation claim.
\end{proof}

\subsection{The chain with a cluster ground state}\label{app:cluster-proof}

\begin{proof}[Proof of Proposition~\ref{ex:cluster}]
For $i<j$, the factors of $Q_i(I-X_j)$ act on different sites.
Their product is positive, annihilates $|0_\Lambda\rangle$ and has norm $2$.
Thus $H_0$ has the form \eqref{eq:product-reference}. Unitary conjugation
and grouping preserve positivity. Counting at most two sites at each
distance from $i$ gives
\begin{equation}\label{ex:cluster-interaction-bounds}
 J_0(H_0)\le\Delta+4J\sum_{r\ge1}(1+r)^{-\alpha},\qquad
 C_{ij}=J_{ij}(H_0)=2J(1+|i-j|)^{-\alpha}\quad(i\ne j).
\end{equation}
Since $\alpha>1$, $J_0(H_0)$ is uniformly bounded in $n$. Summing $C_{ij}$
over $j\ne i$ gives at most $\kappa\Delta$, proving \eqref{eq:weak-parent-inputs}
with $g=2J$ whenever $\kappa<1$.

To apply Proposition~\ref{prop:circuit-parents}, we verify that $U$ has
depth three and that $a=1$ suffices for both $U$ and $U^*$.
The Hadamard layer acts on single sites. The diagonal controlled-$Z$ gates
commute \cite[Eq.~(6)]{RBB2003}, so the odd and even edges give two layers.
By commutativity, only gates on edges intersecting the original support
can enlarge it, by at most one lattice spacing under either conjugation.
Together with \eqref{ex:cluster-interaction-bounds}, the proposition gives the unique ground state $\mu$,
the decay bound for $H$ and Assumptions~\ref{ass:reference}--\ref{ass:inverse}
with $d_g=d_o=0$. In $D=1$, Theorems~\ref{thm:main-general}
and~\ref{thm:product-circuit} therefore apply for $\alpha>2$.
Across the cut after $i$, we may apply the controlled-$Z$ gate on $(i,i+1)$
first. It prepares an entangled two-qubit state from $|+\rangle|+\rangle$
\cite[Eq.~(3)]{RBB2003}. All remaining gates act within the individual
blocks and preserve entanglement across the cut.

For the restriction to $\Omega$, expand $2P_i(I-Z_j)=I-Z_j-K_i+K_iZ_j$.
Since each $K_kZ_\ell$ with $k<\ell$ has $X$ at $k$ and differs from $K_k$
at $\ell$, neither $Z_j$ nor $K_i$ receives a positive contribution, so both
remain present after grouping. Together they have support
$B_1(i)\cup\{j\}$. Thus each term retained in $H_\Omega$ has
$B_1(i)\subseteq\Omega$ for its centre $i$. For
$G_\Omega=\prod_{i:B_1(i)\subseteq\Omega}(I-P_i)$, we have $P_iG_\Omega=0$
at each such centre. Since $[P_i,Z_j]=0$ for $j>i$, this gives
$H_\Omega G_\Omega=0$. Proposition~\ref{prop:circuit-parents} now gives
\begin{equation}\label{ex:obc}
 \ker H_\Omega=\operatorname{im}G_\Omega,\qquad
 H_\Omega\smproofby{\eqref{ex:good-space}}{\ge}\Delta(I-G_\Omega).
\end{equation}
If $\Tr[H_\Omega\rho]=0$, then $\rho$ is supported in $\ker H_\Omega$.
Applying Proposition~\ref{prop:circuit-parents} to $\rho\otimes\tau$,
where $\tau$ is any state on $\Omega^{\mathrm c}$, gives
$\rho_A=\mu_A$ whenever $\dist_1(A,\Omega^{\mathrm c})>2a=2$.
It remains to show that the interaction in \eqref{ex:cluster-parent}
contains a noncommuting pair after grouping terms with equal supports.
We compute the commutator of the two terms at the right endpoint,
$h_{B_1(n)}=\Delta P_n$ and
$h_{B_1(n-1)}=\Delta P_{n-1}+2^{-\alpha}JP_{n-1}(I-Z_n)$.
The projections $P_n$ and $P_{n-1}$ commute since $P_i=UQ_iU^*$,
while $K_nZ_n=-Z_nK_n$ gives $[P_n,I-Z_n]=K_nZ_n$. Hence
\[
 [h_{B_1(n)},h_{B_1(n-1)}]=2^{-\alpha}\Delta J P_{n-1}K_nZ_n .
\]
This has norm $2^{-\alpha}\Delta J>0$ since $P_{n-1}$ is a nonzero
projection and $K_nZ_n$ is unitary.
\end{proof}

\section{Lieb--Robinson bound for the preparation}\label{app:preparation-lr}

We prove the disjoint-support estimate \eqref{eq:preparation-lr-explicit}
used in Lemma~\ref{lem:preparation-locality} for the generator of
Assumption~\ref{ass:inverse}. First suppose its terms $q_S(t)$ are
norm-continuous. With $F,S_F,c_F$ as in Section~\ref{sec:channels},
\eqref{eq:F} gives $S_F<\infty$, and the convolution estimate
\cite[Sec.~3.1.1]{NSY2019} gives
\[
 \sum_z F(\dist_1(x,z))F(\dist_1(z,y))\le c_F F(\dist_1(x,y)).
\]
Both bounds are uniform over finite lattice regions.

The generator acting on observables is
$\Phi(S,t)(T)\coloneqq i[q_S(t),T]$. Its induced operator norm satisfies
$\|\Phi(S,t)\|\le2\|q_S(t)\|$.
The interaction norm in \cite[Eq.~(15), Thm.~3.3]{RWW2026} discards
on-site terms and terms contained in either observable support.
It is therefore bounded by
\begin{equation*}
 \sup_{x,y\in\Lambda}
 \frac{1}{F(\dist_1(x,y))}
 \sum_{\substack{S\supseteq\{x,y\}\\|S|\ge2}}\|\Phi(S,t)\|.
\end{equation*}
For $x\ne y$, \eqref{eq:generator} bounds this quotient by $2g(t)$.
For $x=y$, use $F(0)=1$ and
\begin{equation}\label{eq:generator-site-bound}
 \sum_{\substack{S\ni x\\|S|\ge2}}\|q_S(t)\|
 \le\sum_{y\ne x}\sum_{S\supseteq\{x,y\}}\|q_S(t)\|
 \smproofby{\eqref{eq:generator}}{\le} S_F g(t).
\end{equation}
Since $S_F\ge1$, the supremum above is at most $2S_Fg(t)$.
For disjoint $A,B$, apply \cite[Thm.~3.3]{RWW2026} to the commutator
map $T\mapsto[T,O_B]$, whose norm is at most $2\|O_B\|$.
Inserting the bound $2S_Fg(t)$ above gives \eqref{eq:preparation-lr-explicit}.

For norm-integrable coefficients, extend $q_S$ and $g$ by zero and
convolve them with the same nonnegative smooth approximate identity.
The smoothed terms satisfy \eqref{eq:generator} with the smoothed $g$,
whose integral over $[0,1]$ remains at most $G$.
The Lieb--Robinson constants are therefore uniform in the approximation.
In each fixed finite volume, $L^1$ convergence of the generators and
Duhamel's formula give norm convergence of the propagators
\cite[App.~A, Cor.~6]{BFGY2022}. The smoothed $g$ also converges in $L^1$, so its integral on $[s,t]$
converges to $\int_s^t g(u)\,\mathrm du$. Passing to the limit gives
\eqref{eq:preparation-lr-explicit} for the generators of Assumption~\ref{ass:inverse}.

\end{document}